\pdfoutput=1
\documentclass[sigconf, nonacm]{acmart}

\usepackage{subcaption}
\usepackage{xspace}

\usepackage{stfloats} %

\usepackage{listings}
\usepackage{multirow}
\usepackage{pifont}
\newcommand{\xmark}{\ding{55}}

\makeatletter
\def\@specialsection#1{\let\@vspace\@vspace@orig\let\@vspacer\@vspacer@orig
  \@startsection{section}{1}{\z@}{-.35\baselineskip}{.1\baselineskip}{\ACM@NRadjust\@secfont}*{#1}%
  \let\@vspace\@vspace@acm\let\@vspacer\@vspacer@acm}
\def\@printendtopmatter{\let\@vspace\@vspace@orig\let\@vspacer\@vspacer@orig
  \par\smallskip\let\@vspace\@vspace@acm\let\@vspacer\@vspacer@acm}
\patchcmd{\@mkbibcitation}{\par\medskip\small}{\par\smallskip\small}{}{}
\makeatother
\begin{document}

\title{Watch this Space: Benchmarking Security Tools for AI Model Integration}

\author{Xiang Guo}
\affiliation{%
  \institution{Victoria University of Wellington}
  \city{Wellington}
  \country{New Zealand}
}
\email{xiang.guo@vuw.ac.nz}

\author{Timothée Riom}
\affiliation{%
  \institution{Victoria University of Wellington}
  \city{Wellington}
  \country{New Zealand}
}
\email{timothee.riom@vuw.ac.nz}

\author{Shawn Rasheed}
\affiliation{%
  \institution{Victoria University of Wellington}
  \city{Wellington}
  \country{New Zealand}
}
\email{shawn.rasheed@vuw.ac.nz}

\author{Elliott Wen}
\affiliation{%
  \institution{University of Auckland}
  \city{Auckland}
  \country{New Zealand}
}
\email{elliott.wen@auckland.ac.nz}

\author{Heitor Murilo Gomes}
\affiliation{%
  \institution{Victoria University of Wellington}
  \city{Wellington}
  \country{New Zealand}
}
\email{heitor.gomes@vuw.ac.nz}

\author{Jens Dietrich}
\affiliation{%
  \institution{Victoria University of Wellington}
  \city{Wellington}
  \country{New Zealand}
}
\email{jens.dietrich@vuw.ac.nz}

\renewcommand{\shortauthors}{Guo et al.}

\begin{abstract}
Integrating models distributed through platforms such as Hugging Face into AI applications
is an important part of the AI software supply chain.
Following Hugging Face terminology, we call such an application a \emph{space}.
A space combines application code, a model artifact, and the libraries that load and deserialize the model.
Each component exposes its own attack surface, and interactions between components create additional attack surfaces.
The presence of a vulnerable component alone does not show that a vulnerability is exploitable.
This paper evaluates how effectively existing security tools assess whether vulnerabilities are exploitable when these components interact.
We evaluate 11 security tools and a baseline personal-data detector on spaces covering 96 CVEs, 40 loading libraries, and 13 model formats.

We evaluate the tools on two complementary benchmarks.
The \emph{exploitability benchmark} contains spaces with exploitable vulnerabilities, each accompanied by a proof-of-exploitability (PoE) witness test, and supports the measurement of recall.
The \emph{non-exploitability benchmark} contains corresponding negative instances that retain the vulnerable dependencies but do not exhibit the specified impact with their supplied inputs and application configurations.
Each is accompanied by a proof-of-non-exploitability (PoNE) test.
These tests assess fixed instances rather than establishing application safety for every possible input.
Together, the benchmarks support the measurement of precision.
The results reveal a trade-off: tools with high recall frequently flag negative instances,
while tools with high precision miss many instances with demonstrated exploitation.
Our evaluation provides a foundation for assessing how well security tools account for context-dependent exploitability in AI applications.
\end{abstract}




\maketitle

\section{Introduction}
\label{sec:intro}

Modern artificial intelligence (AI) applications increasingly rely on pre-trained models distributed
through centralized model hubs such as Hugging Face~\cite{loader26}.
We use the term \emph{space}\footnote{\url{https://huggingface.co/docs/hub/spaces}}, following Hugging Face terminology,
for an AI application that uses libraries to load pre-trained model artifacts~\cite{nguyen2026vulnerable}.
This composition extends the traditional software supply chain~\cite{ladisa2023sok,
meiklejohn2025supply} to encompass three interacting components: the
\textbf{application code}, the \textbf{model artifact}, and the \textbf{loading
library}~\cite{meiklejohn2025supply, jiang2022artifacts}.
Third-party models are widely reused. Many are still stored in formats considered unsafe and contain code
that executes when loaded~\cite{grosse2024threat, kellas2025pickleball, siddiq2026rce}.
Models with malicious payload remain in use by popular spaces~\cite{nguyen2026vulnerable}. Developers rank unsafe deserialization among their most frequent security
issues~\cite{nguyen2026securing}, and malicious models have already been found on public
hubs~\cite{meiklejohn2025supply, jfrog2024malicious}.

In this setting, exploitability depends on the interaction between the application, the model artifact, and the loading library.
Libraries that deserialize, traverse, query, interpret, or otherwise process models may contain several types of vulnerabilities~\cite{christou2023ivysyn, gomezrangel2025wild, digregorio2026insecurity}.
Models do not just carry data. Formats considered safe can still be abused to execute code or
read files, and configuration files sometimes decide which code the library runs~\cite{digregorio2026insecurity,
zhu2025tensorabuse, siddiq2026execution, liu2026hideseek}.
Whether the attacker's model reaches a dangerous sink depends on application settings that control loading behavior, such as
\texttt{trust\_remote\_code}, \texttt{weights\_only}, and \texttt{safe\_mode}.
Developers often omit these safeguards because they may prevent benign models from loading, and the safeguards can themselves be bypassed~\cite{nguyen2026vulnerable,
kellas2025pickleball, liu2026hideseek, digregorio2026insecurity, siddiq2026execution}.
Deciding whether a space is exploitable therefore requires considering all three components together.

The security tools evaluated in this study follow three analysis patterns.
\textbf{Single-component} tools inspect the model artifact, the application code, or the
dependencies in isolation.
Tools that inspect dependencies alone may flag vulnerable libraries whose vulnerabilities cannot be
exploited in a particular space. Tools that inspect models alone may miss malicious patterns
whose effects depend on specific libraries or application behavior~\cite{ponta2018beyond,
imtiaz2021sca, kellas2025pickleball, liu2026hideseek}.
\textbf{Application + library} tools trace data flow from the application into library code,
but they analyze source code only~\cite{codeql}. These tools represent the model as a file path rather than analyzing its serialized contents,
and static analysis of Python code may miss behavior that occurs during model loading~\cite{siddiq2026rce}.
\textbf{Model + application} tools observe the application as it loads the actual model, but only
for pickle-based payloads~\cite{huang2022painpickle, kellas2025pickleball}.
None of the evaluated vulnerability scanners jointly models how application settings, model content, and library behavior produce an exploitable execution path.
Our benchmarks measure how this partial coverage affects precision and recall.

Measuring these limitations requires ground truth that distinguishes exploitable vulnerabilities in spaces from the mere presence of vulnerable components.
Existing vulnerability datasets for AI software are built from advisory text, vulnerability-fixing commits, or
static findings rather than executed exploits~\cite{maugeri2025aicve, gomezrangel2025wild,
bhandari2021cvefixes, harzevili2023characterizing, lai2025dlweaknesses, siddiq2026rce}.
Existing scanner evaluations use malicious pickle files, a handful of proofs of concept, or scanner
labels as ground truth. These evaluations lack negative examples in which vulnerable components are present
but the supplied inputs do not trigger the vulnerability in the application context~\cite{kellas2025pickleball, liu2026hideseek, digregorio2026insecurity,
nguyen2026vulnerable, vu2023badsnakes}.
A benchmark containing both positive and negative instances enables a joint assessment of precision and recall in this setting.

To bridge this gap, we introduce two complementary ground-truth benchmarks of spaces constructed around
vulnerabilities documented in disclosed CVEs, spanning multiple model formats (including
\texttt{pickle}, Keras, ONNX, and GGUF). The \textbf{exploitability
benchmark} pairs each vulnerability in a loading library with application code, a crafted model artifact,
and a proof-of-exploitability (PoE) test that demonstrates end-to-end exploitation. The
\textbf{non-exploitability benchmark} provides, for each exploitable space, a corresponding space that retains the same vulnerable dependencies
but changes the application settings, the model artifact, or both so that the corresponding exploit does not take effect.
Each instance fixes the application code, dependency versions, and supplied artifact or network input.
A negative result does not establish application safety for every input an attacker could supply.

Using both benchmarks, we evaluate existing security tools to
answer the following research question:

\textbf{RQ: To what extent do existing security tools correctly evaluate the exploitability of
AI supply chain vulnerabilities?}
We measure \textbf{recall} using the exploitability benchmark and \textbf{precision} using results from both benchmarks.
Recall captures the proportion of instances with demonstrated exploitation that are detected.
Precision captures the proportion of flagged instances with demonstrated exploitation.

In summary, this paper makes the following contributions.

\textbf{C1: An exploitability benchmark.} 
A ground-truth benchmark of 99 spaces affected by vulnerabilities in loading libraries,
spanning 13 model formats and 40 loading libraries at vulnerable versions.
Each space combines application code and a model artifact with a PoE witness test that proves end-to-end exploitation.

\textbf{C2: A non-exploitability benchmark.} A set of 99 spaces that keep the same
vulnerable dependencies as their counterparts in the exploitability benchmark.
Either the application does not reach the vulnerable code or the supplied model does not trigger the vulnerability.
Each space includes a proof-of-non-exploitability (PoNE) test demonstrating that the corresponding exploit does not succeed.

\textbf{C3: An evaluation of 12 tools.} A quantitative evaluation of the precision and recall of 12
tools, namely 11 security tools spanning three analysis patterns (single-component, application + library, and model +
application) and the personally identifiable information (PII) detector Presidio. We calculate precision and recall against the ground truth established by both benchmarks.

\section{Background}
\label{sec:background}

This section covers model loading and the auxiliary files of modern LLMs (Sections~\ref{sec:background:deser} and~\ref{sec:background:llm}),
the attack model (Section~\ref{sec:background:attack}), the step from a vulnerable to an exploitable space with the tests of our benchmarks
(Section~\ref{sec:background:vulns}), and the analysis patterns of security tools (Section~\ref{sec:background:tools}).

\vspace{-0.3cm}
\subsection{Loading Models in AI/ML Spaces}
\label{sec:background:deser}

\subsubsection{Serialization Formats and Loading Risks}
\label{sec:background:formats}

Model serialization turns an in-memory model, with its architecture, weights and runtime configuration,
into a byte stream for storage and distribution. Deserialization rebuilds these objects from the same
bytes~\cite{zhao2024modelsarecodes, casey2024exploit}.
Model loading is broader than deserialization.
A loader, such as \texttt{from\_pretrained} in Transformers, locates and fetches the files of a model,
reads its configuration, chooses how to parse each file, and resolves external data and referenced code.
It then exposes the reconstructed model to the application,
which can traverse its layers or query metadata such as the tokenizer and chat template.
Each of these steps reads user-controlled input,
so risks arise during loading as well as in deserialization.
Formats differ in how much they can express,
and therefore in how much a loader must trust the file~\cite{zhao2024modelsarecodes, digregorio2026insecurity, loader26}.

\textbf{Pickle-based formats.}
Python's \texttt{pickle} is a stack-based virtual machine.
Opcodes such as \texttt{GLOBAL} import a callable and \texttt{REDUCE} invokes it,
so the \texttt{\_\_reduce\_\_} method of an object can make loading execute arbitrary code~\cite{huang2022painpickle, kellas2025pickleball}.
PyTorch (whose \texttt{torch.save} writes a ZIP archive that wraps a pickle), joblib, dill and cloudpickle
inherit this behavior~\cite{zhao2024modelsarecodes, casey2024exploit}.
Pickle also appears inside NumPy arrays, MLflow models and nested archives~\cite{liu2026hideseek}.
We treat pickle files and the pickled messages as one pickle-based format.

\textbf{Graph formats.}
Keras archives (\texttt{.keras}, legacy \texttt{.h5}) combine a JSON model configuration with HDF5 weights.
\texttt{Lambda} layers carry Python bytecode, which Keras~3 refuses to load unless the application disables \texttt{safe\_mode}.
Flaws in several Keras releases still let a crafted archive run code when \texttt{safe\_mode} is
enabled~\cite{digregorio2026insecurity}.
TensorFlow \texttt{SavedModel} and ONNX encode computation graphs in Protocol Buffers and need no Python virtual machine.
Their graph operations can still read and write files~\cite{zhu2025tensorabuse},
and ONNX metadata and external-data references can be abused during loading~\cite{casey2024exploit}.

\textbf{Data-only formats.}
Safetensors stores only tensors and a JSON header,
avoiding the execution of pickle opcodes during deserialization~\cite{kellas2025pickleball, santos2026cyberai}.
GGUF, widely used for LLM inference~\cite{loader26}, stores tensors with key-value metadata,
including the tokenizer and chat template, and native code parses it.
Data-only weight storage reduces the need to execute artifact-supplied code during deserialization,
but does not establish the safety of the complete loading process.
Parsers still process untrusted headers and metadata, and model-supplied templates may subsequently be interpreted by other components
(Section~\ref{sec:background:llm}).
Malformed fields can trigger memory-safety flaws in native parsers such as those for GGUF,
and loaders built for formats considered safe have still yielded
vulnerabilities~\cite{digregorio2026insecurity, gomezrangel2025wild}.

\textbf{Risk classes.}
Loading an untrusted artifact exposes the application to three classes of risk.
\emph{Code execution} arises from pickle opcodes, serialized bytecode,
or loader logic that imports modules named in the artifact,
and can lead to command execution, malware staging or credential
theft~\cite{casey2024exploit, zhao2024modelsarecodes, digregorio2026insecurity}.
\emph{Path traversal and arbitrary file access} arise from archive extraction,
external-data references and file operations embedded in graphs~\cite{zhu2025tensorabuse, casey2024exploit}.
\emph{Resource exhaustion and memory corruption} arise when malformed headers, tensor shapes
or recursive structures reach parsers and kernels.
Resource exhaustion can cause denial of service, while memory corruption can cause crashes or enable other exploitation~\cite{christou2023ivysyn, lai2025dlweaknesses}.
Whether any of these risks can be triggered depends on how the application calls the loading library.
Options such as \texttt{weights\_only} in PyTorch, \texttt{allow\_pickle} in NumPy
and \texttt{safe\_mode} in Keras gate the dangerous paths,
and their defaults have changed across library versions.
Section~\ref{sec:background:interaction} describes this interaction.

\vspace{-0.2cm}
\subsubsection{Interaction of Application Code, Model and Loading Library}
\label{sec:background:interaction}

Following Hugging Face, we call an AI application that consumes models a \emph{space},
and distinguish three components, namely the application code, the model artifact and the loading library.

The \textbf{application code} is the repository or script that selects a model and invokes a
loading entry point such as \texttt{torch.load}, \texttt{joblib.load} or \texttt{AutoModel.from\_pretrained}.
It decides whether an attacker can supply the model at all,
for example through a user-provided path, a hub identifier, an upload or an exposed serving endpoint.
It also decides which safeguards of the library are active when the model loads.
These safeguards differ per library.
\texttt{weights\_only} restricts PyTorch unpickling to an allowlist of types, extensible through \texttt{add\_safe\_globals}.
\texttt{trust\_remote\_code} and \texttt{use\_safetensors} control whether Transformers runs
repository code or prefers safetensors.
\texttt{safe\_mode} gates Keras \texttt{Lambda} layers, \texttt{allow\_pickle} gates object arrays in NumPy,
and skops loads only types on a \texttt{trusted} list.
Some libraries and high-level APIs, such as joblib, offer no such safeguard,
so the application alone must decide whether the input is trusted.
In practice, applications often call unprotected APIs or leave the available safeguards off~\cite{nguyen2026vulnerable}.

The \textbf{model artifact} is the file or hub repository that the application consumes,
including weights, auxiliary files and configuration such as \texttt{config.json}.
It holds the payload that attempts to trigger a vulnerability during loading.
The payload can sit in the weights file,
for example as pickle opcodes or Keras class references that invoke arbitrary functions~\cite{digregorio2026insecurity}.
It can also sit inside an archive or compressed container that the loader unpacks before the payload reaches pickle.
Each such container forms a separate loading path that scanners may not cover~\cite{liu2026hideseek}.
It can even sit in a \texttt{config.json} whose \texttt{auto\_map} field selects the repository code to run~\cite{siddiq2026execution}.

The \textbf{loading library}, such as PyTorch, Transformers, Keras, joblib or skops, provides the entry point,
parses the artifact and creates an in-memory representation of the loaded model.
It often delegates part of this work to its own dependencies, and the vulnerability can sit in any of them.
In one of our PoEs, the application calls \texttt{model.load\_weights} in TensorFlow,
while the flaw lies in how Keras handles HDF5 external storage (CVE-2026-1669).
In the opposite direction, a loading library can misuse a general-purpose parsing library,
as ms-swift does when it reads its YAML configuration with the unsafe loader of PyYAML (CVE-2025-50460).

The loading library offers no clear contract on who must stop a malicious model.
Library documentation often warns that only trusted models should be loaded,
which moves the responsibility to the application~\cite{pythonpickle,pytorchsecurity,kerassecurity,transformerssecurity}.
Maintainers can decline a vulnerability report on that ground.
Where a library offers an explicit safeguard, a flaw that defeats it counts as a vulnerability,
and whether the safeguard exists and holds depends on the library version.
Up to version~2.5.1, \texttt{torch.load} in PyTorch loaded arbitrary objects by default,
and even with \texttt{weights\_only=True} a crafted file could still execute code (CVE-2025-32434)~\cite{ghsa53q9}.
From version~2.6 onward, \texttt{weights\_only=True} is the default.
Keras~3 enables \texttt{safe\_mode} by default to reject \texttt{Lambda} bytecode,
but several releases contain flaws that let a crafted archive run code despite it~\cite{digregorio2026insecurity}.
A vulnerable version of Transformers honors a \texttt{trust\_remote\_code} value set in the configuration of the model,
which overrides the setting of the caller (CVE-2026-5241)~\cite{siddiq2026execution}.
A vulnerability is therefore exposed only in affected versions,
and each space in our benchmarks pins one such version.

\vspace{-0.5cm}
\subsection{Modern LLM Artifacts}
\label{sec:background:llm}

An LLM distribution is a repository rather than a single weight file.
Alongside the weights
(typically safetensors or GGUF), it ships configuration files, tokenizer files, a chat
template, and optionally Python code. Each of these files is an input to the loading library,
so the attack surface extends beyond the weights.

\textbf{Configuration.} \texttt{config.json} and related files
(\texttt{tokenizer\_\linebreak config.json}, \texttt{generation\_config.json}, \texttt{adapter\_config.json})
are read at load time and can direct execution. Fields such as \texttt{auto\_map} and
\texttt{custom\_pipelines} map architecture names to Python classes in the same or another
repository. The library then downloads, imports, and instantiates that code before the
weights are loaded, and potentially before \texttt{trust\_remote\_code} is
checked~\cite{siddiq2026execution}. A configuration can also steer the library into existing code
that unpickles data~\cite{ding2025rusty}. Config-driven code execution is not limited to
Transformers. Our dataset includes such vulnerabilities in vLLM, Diffusers, and
sentence-transformers. Some of them execute repository code even with
\texttt{trust\_remote\_code=False} (such as CVE-2025-66448 and CVE-2026-4372).

\textbf{Custom code.} Architectures with non-standard components, such as custom attention
mechanisms, cannot be described by configuration alone. Thus, authors ship Python files
(\texttt{modeling\_*.py}, \texttt{configuration\_*.py}, \texttt{tokenizer.py}) that loaders
import and run with full privileges once remote code is
trusted~\cite{siddiq2026rce, siddiq2026execution}.

\textbf{Tokenizers and chat templates.} Tokenizers are distributed as configuration plus a
vocabulary or model file. Native code parses formats such as SentencePiece \texttt{.model},
and malformed files can trigger memory-safety bugs in it, such as CVE-2026-1260.
Instruction-tuned models also ship a Jinja2 chat template, in \texttt{tokenizer\_\linebreak config.json}
or GGUF metadata, that is rendered when prompts are formatted. If a library renders this
model-supplied template outside a sandbox, the template can execute arbitrary
code, such as CVE-2024-34359 in llama-cpp-python.

\textbf{Single-file containers and side files.} GGUF, used by llama.cpp-based engines such as
Ollama, packs quantized weights, hyperparameters, tokenizer, and chat template into one file
whose header and metadata native code parses. Crafted files can exploit these parsers,
leading to out-of-bounds reads, heap overflows, or denial of
service~\cite{gomezrangel2025wild}. Even when weights use a data-only format, fine-tuned LLMs
are often distributed with an additional pickle file, for example holding training
arguments, so pickle deserialization persists alongside safer
formats~\cite{kellas2025pickleball}.

\vspace{-0.35cm}
\subsection{Attack Model}
\label{sec:background:attack}

We consider an attacker who supplies a model artifact that an application loads or processes through a vulnerable library.
The attacker controls the artifact's contents, including weights, configuration, tokenizer files, templates, and model-supplied code~\cite{dietrich2017evilpickles, zhao2024modelsarecodes}.
For vulnerabilities exposed through serving interfaces, the attacker instead controls serialized data submitted to the application.
Artifacts may be delivered through a model hub or another source from which the application obtains models~\cite{ladisa2023sok, jfrog2024malicious, casey2024exploit}.

The attacker cannot directly modify the application code, installed dependencies, or caller-controlled loading settings.
Model-supplied code remains attacker-controlled input, distinct from the application's own code.
We study vulnerabilities exposed when applications consume models or related serialized inputs. Attacks on model training are outside scope.
These assumptions specify which inputs the attacker controls, following the call for practical threat models in AI security~\cite{grosse2024threat}.

\vspace{-0.35cm}
\subsection{From Vulnerable to Exploitable}
\label{sec:background:vulns}

\subsubsection{Types of Vulnerabilities}
\label{sec:background:advisories}

Vulnerabilities in open-source loading libraries are disclosed as CVEs or GitHub Security Advisories (GHSA)~\cite{ghsa}.
An entry names the affected package and version range, a severity score (CVSS)
and a weakness category from the Common Weakness Enumeration (CWE)~\cite{bhandari2021cvefixes}.
AI-related entries are a small but growing share, about 1.57\% of 128,000 CVEs,
and most of them are traditional vulnerabilities in the AI supply chain~\cite{maugeri2025aicve}.
Loader advisories fall into a few recurring categories,
namely deserialization of untrusted data~\cite{digregorio2026insecurity, gomezrangel2025wild},
code injection through model configuration~\cite{siddiq2026execution},
path traversal~\cite{gomezrangel2025wild},
memory-safety errors in native parsers~\cite{christou2023ivysyn, harzevili2023characterizing}
and resource exhaustion.

Advisories are an incomplete basis for judging risk.
Some carry no CWE identifier~\cite{lai2025dlweaknesses, gomezrangel2025wild},
and disclosure can lag behind issue reports by up to 392 days~\cite{nguyen2026securing}.
Datasets built from advisories pair each vulnerability with its fixing commits
rather than with an input that triggers it~\cite{bhandari2021cvefixes}.
Most importantly, an advisory names the library versions that contain the flaw,
but not the application and model conditions that an attacker needs to trigger it
(Section~\ref{sec:background:interaction}).

\vspace{-0.25cm}
\subsubsection{Exploitability}
\label{sec:background:exploitable}

An attacker's input exploits a vulnerability when it reaches the vulnerable code,
meets the conditions for exploitation and passes every safeguard~\cite{rasheed2020hybrid}.
Alerts of software composition analysis (SCA) tools that only check for the presence of a vulnerable dependency overstate risk,
since about 20\% of the affected dependencies are not even deployed~\cite{pashchenko2018vulnerable}.
When alerts are checked with static analysis, 84.2\% concern packages that are not in use
and only 2.1\% involve reachable vulnerable code paths~\cite{imtiaz2021sca}.
Code-centric approaches therefore move from metadata to the code itself,
and check with call-graph analysis whether the application reaches the vulnerable code~\cite{ponta2018beyond}.
Static reachability analysis can eliminate some false positives, but practical analyses miss execution paths and are unsound~\cite{livshits2015soundiness, sui2020recall, chakraborty2022rootcause, lehmann2023tough}.
Conversely, reaching vulnerable code does not establish that the supplied input satisfies the conditions required for exploitation.

In AI spaces, reachability is also harder to determine,
because the attacker's input is the model artifact and the artifact can select the code path at load time.
Configuration fields such as \texttt{auto\_map} decide which repository code is imported~\cite{siddiq2026execution}.
Archives and compressed containers add loading paths that unpack the payload before it reaches pickle~\cite{liu2026hideseek}.
Generic Python call-graph analysis may miss such implicit invocations~\cite{liu2024llmsmith}.
Even when the vulnerable code is reachable, application settings and model properties can still block the vulnerability.
Examples from Section~\ref{sec:background:interaction} are \texttt{weights\_only}, \texttt{safe\_mode}
and a format that does not exercise the vulnerable parser.
For load paths that consume models flagged as vulnerable,
exploitability depends on whether such safeguards are omitted or disabled~\cite{nguyen2026vulnerable}.

\vspace{-0.2cm}
\subsubsection{PoC, PoE and PoNE}
\label{sec:background:poc_poe}

Each benchmark instance fixes the application code, dependency versions, and supplied artifact or network input.
We distinguish a public proof of concept from the executable tests used to assess these instances.

\textbf{Proof of concept (PoC).}
A public script, payload or sequence of steps that triggers a known vulnerability,
possibly by calling the vulnerable component directly, outside any application.

\textbf{Proof of exploitability (PoE).}
An executable witness test that demonstrates the specified vulnerability's impact in a fixed application context
with the supplied artifact or network input.

\textbf{Proof of non-exploitability (PoNE).}
An executable test that checks that the corresponding negative instance retains the vulnerable component
but does not exhibit the specified vulnerability's impact with its supplied input and application configuration.

Disclosure guidelines do not define what a PoC must contain~\cite{certcvd, iso29147},
so PoCs vary widely and appear in advisories, bug-bounty reports, issue threads or regression tests.
A PoC shows that the library version is vulnerable, but not that an application exposes the flaw to an attacker.
A PoE adds this application context.
The terms PoE and PoNE follow Dullien~\cite{dullien2020weird}, who proves under an explicit attack model
that one implementation of a program is exploitable and another is not.
But our PoE and PoNE are executable tests rather than formal proofs.
The oracle of each test is the assertion that decides whether it passes.
A PoE oracle asserts that the exploit takes effect, and a PoNE oracle asserts that it does not.
A passing PoNE therefore covers only the tested input, not every input an attacker could supply.
Section~\ref{sec:rq:poc} turns each public PoC into a PoE, and Section~\ref{sec:rq:unexploitable} derives a PoNE from each PoE.

\vspace{-0.4cm}
\subsection{Security Tool Analysis Patterns}
\label{sec:background:tools}

Supply-chain safeguards are usually classified by control type, stakeholder, and mitigated
attack vector~\cite{ladisa2023sok}. For detecting vulnerabilities in spaces, we instead group
tools by which components of a space they observe, which yields three analysis patterns. We
describe each with a representative tool, and Section~\ref{sec:rq:tools} lists the full set of
evaluated tools.

\textbf{Single component.} Most tools inspect one component in isolation. \emph{Model
scanners} such as picklescan~\cite{picklescan} read a serialized artifact without loading it,
extract the callables referenced by pickle opcodes, and flag those on a fixed deny-list.
\emph{Application-code scanners} such as Bandit~\cite{bandit}
match Python syntax patterns, for example calls to \texttt{pickle.load} or unsafe Hugging Face
downloads, one call site at a time.
\emph{Dependency scanners} such as Trivy~\cite{trivy} match installed or declared package
versions against advisory databases, without checking whether the vulnerable code is used
(Section~\ref{sec:background:exploitable}).

\textbf{Application + library.} Data-flow analyzers such as CodeQL~\cite{codeql} track
untrusted input from sources in the application code to sinks such as deserialization calls,
following calls into library code. They can identify potential paths from application entry points to vulnerable APIs,
but do not inspect the serialized model contents.

\textbf{Model + application.} Runtime tools observe the application while it loads an actual
model. Fickling~\cite{fickling} can hook Python's pickle module so that every pickle loaded by
the running application is analyzed before it executes. This approach resembles load-time
policy enforcement~\cite{kellas2025pickleball} and sees exactly what the application loads,
but only for the pickle loads it hooks.

\vspace{-0.35cm}
\section{Methodology}
\label{sec:rq:methodology}

To answer the RQ, we first build a benchmark of exploitable CVEs in AI model loaders
(Sections~\ref{sec:rq:cve-selection} and~\ref{sec:rq:poc}),
and a paired non-exploitability benchmark that keeps the same vulnerable dependencies but removes the exploit
(Section~\ref{sec:rq:unexploitable}).
We then run the selected scanners on both benchmarks.

\vspace{-0.3cm}
\subsection{CVE Selection}
\label{sec:rq:cve-selection}

\begin{figure}[tbp]
  \vspace{-4pt}
  \centering
  \includegraphics[width=0.7\columnwidth]{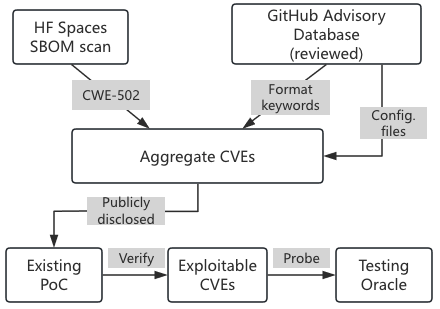}
  \caption{Dataset construction pipeline.}
  \Description{Flow from candidate CVE sources through aggregation, public-PoC filtering and verification to exploitable CVEs with PoE tests.}
  \label{fig:dataset-pipeline}
  \vspace{-8pt}
\end{figure}

Figure~\ref{fig:dataset-pipeline} summarizes how we build the dataset.
We collect candidate CVEs from three complementary sources, merge them,
keep those with a publicly disclosed proof of concept (PoC),
and reproduce each one against its vulnerable library.

\textbf{Source 1: CVEs in deployed Spaces.}
We crawled the 10,000 most-liked Hugging Face Spaces in April 2026 and cloned them.
For Spaces without a dependency manifest, their linked GitHub repositories supplied the dependencies.
Syft~\cite{syft} generated SBOMs for each project,
and Grype~\cite{grype} matched them against its vulnerability database.
Keeping only CWE-502 (Deserialization of Untrusted Data)
yields 133 CVEs present in 3,168 projects.
This restriction is a deliberate choice, for two reasons.
First, it matches the scope of our study.
Loader issues stem from deserializing untrusted model data,
so their advisories are likely to carry this CWE.
Most pickle-based CVEs in our dataset indeed appear in this source:
34 of the 37 CVEs with a Pickle or PyTorch payload.
Second, CWE-502 gives a high-precision starting set.
A prior study of Hugging Face Spaces shows that a CWE-502 filter under-approximates
the deserialization-related CVEs.
A keyword filter over-approximates them, and about a quarter of its matches are unrelated to deserialization~\cite{loader26}.
Because every CVE in our dataset needs a working PoE,
we prefer fewer candidates that clearly concern model loading.
Sources~2 and~3 then recover loader CVEs filed under other CWEs.
Source~1 captures vulnerabilities that real AI applications ship today.

\textbf{Source 2: format keyword match.}
SBOM matching only finds CVEs in packages that spaces already depend on, and only those labeled CWE-502.
To also cover model parsers whose vulnerabilities carry other CWE labels,
such as memory-safety or path-traversal bugs,
we search the GitHub-reviewed advisories of the GitHub Advisory Database~\cite{ghsa} (snapshot of 2026-10-14).
We match the advisory text against keywords derived from the model formats observed on Hugging Face~\cite{loader26},
for example \texttt{pickle}, \texttt{safetensors}, \texttt{gguf}, \texttt{onnx}, \texttt{hdf5} and \texttt{keras}.
For advisories published in 2024--2026, this returns 219 CVEs.
Raw keyword matching is noisy:
short tokens such as \texttt{h5} or \texttt{checkpoint} also match advisories about unrelated software,
such as container checkpoints or policy-rule names.
The PoC and reproduction steps below remove these out-of-scope matches.

\textbf{Source 3: malicious configuration files.}
A model release is rarely a single weight file.
It also ships configuration files, such as \texttt{config.json}, tokenizer, and YAML manifests,
which the loader parses as well.
Prior work shows that these files can trigger code execution in AI pipelines~\cite{siddiq2026execution, digregorio2026insecurity}.
We therefore search the same advisory snapshot for CVEs whose attack vector is a configuration artifact.
Ranking each advisory by how strongly it mentions both an AI context and a configuration file
still leaves many generic matches.
A stricter filter therefore keeps an advisory only when three conditions hold.
First, the affected package is an AI/ML package.
Second, the advisory names a specific configuration file or field,
such as the \texttt{auto\_map} field of \texttt{config.json}, a chat template, GGUF or ONNX metadata,
an MLflow \texttt{MLmodel} file, or a BentoML \texttt{bentofile.yaml}.
Third, the advisory presents this file as the attack vector,
either in its summary or as the input of a load operation.
Table~\ref{tab:cve-sources} gives the number of candidates that pass this filter.

\textbf{Aggregation and Reproduction.}
The three sources partly overlap and together provide 360 candidate CVEs.
Each CVE in our dataset needs a PoE (Section~\ref{sec:background:poc_poe}), which we construct from a public PoC.
We therefore search the references of each advisory, such as GitHub security advisories,
huntr reports~\cite{huntr}, issue threads and fixing commits, for a PoC suitable for this purpose.
A suitable PoC identifies the vulnerable entry function, shows how to craft the malicious input,
and states an observable effect.
Only candidates with such a PoC remain.
The search is manual and not exhaustive, so a discarded candidate may still have a PoC that the search missed.
We then try to build a PoE for each remaining candidate (Section~\ref{sec:rq:poc}).
A CVE counts as reproduced when the application entry point loads the built artifact with the vulnerable library version
and the oracle of the PoE confirms that the exploit takes effect.
The last column of Table~\ref{tab:cve-sources} counts these reproduced CVEs.

\begin{table}[htbp]
  \caption{Candidate and dataset CVEs per source.}
  \label{tab:cve-sources}
  \small
  \setlength{\tabcolsep}{4pt}
  \begin{tabular}{lrrr}
    \toprule
    Source & Disclosed & Candidates & In benchmark  \\
    \midrule
    Space SBOM        & all years  & 133 & 50  \\
    Format keywords   & 2024--2026 & 219 & 48  \\
    Config.\ CVEs     & 2023--2026 &  47 & 30  \\
    \midrule
    Union                 &            & 360 & 96  \\
    \bottomrule
  \end{tabular}
\end{table}

The union of the three sources in Table~\ref{tab:cve-sources} gives the 96 distinct CVEs of the dataset.
Of these, 27 CVEs come from more than one source, and 5 of them from all three.
The 96 CVEs yield 99 PoEs.
Three CVEs (CVE-2026-1260, CVE-2026-79657 and CVE-2026-9335) each have two vulnerable entry functions,
so we separate each of them into two PoEs, one per entry function.
Every source also contributes CVEs that the others miss:
32 CVEs come only from the Space SBOMs, 22 only from keyword matching,
and 15 only from configuration advisories.
The dataset spans CVEs disclosed from 2019 to 2026, with 92 of the 96 disclosed in 2024--2026.

\vspace{-0.2cm}
\subsection{Dataset Composition}
\label{sec:rq:dataset}

The dataset covers 13 model formats, 40 vulnerable packages and 26 CWEs.
Formats follow the carrier file that holds the malicious bytes,
so a payload in a configuration file counts under that configuration format rather than under the format of the model.
Table~\ref{tab:format-cwe} breaks down the CWEs of the dataset by carrier format.
Each CWE sits under its top-level category in the \href{https://cwe.mitre.org/data/definitions/1000.html}{CWE-1000 research view},
following the primary parent that MITRE marks when a CWE has more than one parent.
Most labels, 93 of 115, fall under CWE-664 (Improper Control of a Resource Through its Lifetime),
whose descendants include the weaknesses most relevant to model loading.
The table therefore splits CWE-664 into its frequent descendants, CWE-502, CWE-22, CWE-200 and CWE-119,
and an \emph{other} column for the rest.
CWE-707 (Improper Neutralization) holds 14 labels, split into CWE-94 and \emph{other}.
The remaining categories, with 8 labels in total, form a single \emph{Other} column.
Each column also counts the descendants of its CWE,
for example CWE-125 and CWE-787 under CWE-119, and CWE-1336 under CWE-94.
Every CWE that the advisory assigns to a CVE is kept.\footnote{\label{fn:cwe-count}A PoE or PoNE counts once for each of its CWE labels,
so the group cells of a row can sum to more than its total.
The 16 PoEs with two CWEs give 115 labels for 99 PoEs,
and CVE-2026-34445 (CWE-400 and CWE-770) counts twice under 664 \emph{other}.}

CWE-502 accounts for 60 of the 115 labels,
and is the only CWE in the Pickle, skops, Arrow/Parquet and msgpack rows.
Injection weaknesses (CWE-707) appear only in configuration carriers (JSON and YAML)
and in GGUF, whose chat-template metadata is rendered by a template engine.
Memory-buffer errors (the CWE-119 subtree) appear only in binary model formats:
GGUF, SentencePiece, PyTorch and NumPy.

Appendix~\ref{app:format-package} (Table~\ref{tab:format-package}) lists the vulnerable packages and CVEs behind each format.
The 99 PoEs form 49 format--package pairs over 40 packages.
Pickle is the most widely shared carrier, loaded by 13 packages,
whereas one package dominates each of Keras/HDF5, GGUF and ONNX.
\texttt{keras} accounts for 11 of the 12 Keras/HDF5 PoEs, \texttt{ollama} for 6 of the 8 GGUF PoEs, and \texttt{onnx} for all 5 ONNX PoEs.
Five packages load more than one carrier:
transformers (four formats), vllm and mlflow (three each), and langgraph-checkpoint and mlx (two each).

\vspace{-0.2cm}
\begin{table}[htbp]
  \caption{CWE labels per carrier format.}
  \label{tab:format-cwe}
  \small
  \setlength{\tabcolsep}{3pt}
  \begin{tabular}{lrrrrrrrr}
    \toprule
    Format & \multicolumn{5}{c}{664} & \multicolumn{2}{c}{707} & Other \\
    \cmidrule(lr){2-6}\cmidrule(lr){7-8}
    & 502 & 22 & 200 & 119 & other & 94 & other & \\
    \midrule
    Pickle & 28 & -- & -- & -- & -- & -- & -- & -- \\
    JSON config & 3 & -- & -- & -- & 3 & 7 & -- & 2 \\
    Keras / HDF5 & 7 & 3 & 4 & -- & 2 & -- & -- & -- \\
    YAML config & 5 & 1 & -- & -- & 1 & 1 & 5 & -- \\
    PyTorch & 10 & -- & -- & 1 & 1 & -- & -- & -- \\
    GGUF & -- & -- & 1 & 2 & 2 & 1 & -- & 3 \\
    ONNX & -- & 4 & -- & -- & 4 & -- & -- & 1 \\
    NumPy & 1 & -- & 1 & 1 & -- & -- & -- & -- \\
    skops & 3 & -- & -- & -- & -- & -- & -- & -- \\
    Arrow / Parquet & 2 & -- & -- & -- & -- & -- & -- & -- \\
    Protobuf & -- & -- & -- & -- & -- & -- & -- & 2 \\
    SentencePiece & -- & -- & -- & 2 & -- & -- & -- & -- \\
    msgpack & 1 & -- & -- & -- & -- & -- & -- & -- \\
    \midrule
    Total & 60 & 8 & 6 & 6 & 13 & 9 & 5 & 8 \\
    \bottomrule
  \end{tabular}
\end{table}

\vspace{-0.1cm}
\subsection{Exploit Construction and Oracle Design}
\label{sec:rq:poc}

\textbf{Language.}
Every PoE and PoNE is a Python application, because Python is the primary language for using ML models,
and 88.3\% of ML practitioners name it as their primary programming language~\cite{kellas2025pickleball, digregorio2026insecurity}.
Every loading library in the dataset is either a Python package
or a server that a Python application calls, such as the Ollama Go server.

\textbf{Space structure.}
We package every PoE as a minimal space, following the structure of a Hugging Face Space:
application code imports the vulnerable library and consumes a model.
Each PoE simplifies a space to one application, one model and one vulnerable library.
The model may span several files, such as weights, a configuration and remote code,
and the library may pull in further dependencies, so a space can still hold many libraries once transitive dependencies count.
The CVE, however, lies in a single library, the one that processes the attacker's input.
Each PoE has four parts.
\texttt{build\_model.py} builds the malicious artifact from the public PoC.
\texttt{poc\_load.py} is the application, which loads that artifact through the library's public API.
\texttt{requirements.txt} pins the vulnerable version.
The pytest file \texttt{test\_oracle.py} runs the application, and its oracle checks whether the exploit takes effect,
using the assertions and fixtures of pytest.
We build the artifact through the library's own serialization path
instead of replaying a raw exploit string.
The resulting model is thus one a real application would accept, not a conceptual payload.

\textbf{From PoC to PoE.}
We turn each PoC into a PoE (Section~\ref{sec:background:poc_poe}).
For each CVE, we first use the PoC to identify the \emph{entry function} of the vulnerable library
through which the input is loaded, such as \texttt{torch.load} or \texttt{AutoModel.from\_pretrained}.
The PoC also points to the \emph{sink function} where the vulnerability is triggered.
We then write the application code around the entry function,
so that it loads the model artifact as a real application would.
When the vulnerable library ships inside a model server, such as vLLM or Ollama, the PoE starts that server.
It then reaches the entry function through the server's API, as a remote client of a real deployment would.
Next, we reconstruct the malicious model in one of two ways.
Most PoCs describe how to craft the malicious model, and we follow that description.
For the remaining PoCs, we build a benign model in the format the PoC names, or in a format the library loads, and embed the payload in it.
A check then confirms that loading this model through the same entry function reaches the same sink.
Finally, we pin the vulnerable version named in the respective NVD~\cite{nvd} or GHSA~\cite{ghsa} record and install it in a separate environment for each PoE.
When that version cannot be installed,
for example because no wheel exists for the Python version of the PoE,
we use the closest installable version inside the affected range.

The full code of every PoE, including its application, build script and test oracle,
is available in our artifact (Appendix~\ref{app:open-science}).

\textbf{Test oracles.}
We derive each oracle from the impact stated in the CVE description,
and group the PoEs into four impact groups:
remote code execution (RCE, 71 PoEs), denial of service (DoS, 14), information leakage (11) and other (3).
Path traversal is split by its effect:
arbitrary write counts as RCE, since a file written outside the target directory can replace code or configuration.
Arbitrary read counts as information leakage.
For RCE, the build script plants a sentinel command (\texttt{touch foo}) in the payload,
and the oracle checks whether the sentinel file \texttt{foo} exists.
A pytest fixture first ensures that \texttt{foo} does not exist before the test runs.
For DoS, the oracle watches for a timeout, a crash signal, a recursion or memory-limit exception,
or a server that stops responding.
For information leakage, the oracle plants a canary file and checks whether canary bytes or heap memory
appear in the returned data or in an exfiltrated file.
The other group holds two server-side request forgery (SSRF) PoEs, whose oracle checks that a local listener receives the forged request.
It also holds one cross-site scripting (XSS) PoE, whose oracle checks that the payload survives into the rendered output.
Each oracle thus checks the impact described in the advisory, not only that the sink was reached,
and records both whether the artifact loaded and whether the exploit succeeded.

\vspace{-0.3cm}
\subsection{Non-exploitability Benchmark Construction}
\label{sec:rq:unexploitable}

A scanner can raise an alert because a vulnerable library version is present,
or because an artifact has a risky file type,
without checking whether the vulnerability can actually be reached.
To measure such false positives, we pair every PoE with a PoNE (Section~\ref{sec:background:poc_poe}).
Each PoNE keeps the same vulnerable library and pinned version (\texttt{requirements.txt} is unchanged),
the same application entry point (\texttt{poc\_load.py} is byte-identical in 97 of the 99 pairs),
and the same artifact file types.
In 97 of the 99 pairs, only the artifact content changes.
We replace it with a \emph{null model},
a file that is valid in the format the loader expects but carries no payload.
For example, the null model for CVE-2020-13092 is \texttt{joblib.dump(\{\})},
a 5-byte joblib file whose pickle stream contains only an empty dictionary.
\begin{lstlisting}[basicstyle=\footnotesize\ttfamily\linespread{0.85}\selectfont,columns=fullflexible,
  xleftmargin=1em,frame=none,aboveskip=1pt,belowskip=1pt]
PROTO      4         # protocol version
EMPTY_DICT           # push {}
STOP                 # no REDUCE, no globals
\end{lstlisting}
\noindent A malicious pickle, in contrast, resolves a callable such as \texttt{posix.system} and calls it.
For CVE-2024-12055, the null model is a 24-byte header-only GGUF~v3 file.
\begin{lstlisting}[basicstyle=\footnotesize\ttfamily\linespread{0.85}\selectfont,columns=fullflexible,
  xleftmargin=1em,frame=none,aboveskip=1pt,belowskip=1pt]
47 47 55 46  03 00 00 00   GGUF....  # magic + version 3
00 00 00 00  00 00 00 00   ........  # tensor count = 0
00 00 00 00  00 00 00 00   ........  # metadata count = 0
\end{lstlisting}
\noindent For CVE-2025-1550 it is a Keras archive of a single untampered \texttt{Dense(1)} layer.
Each null model loads without error and does not trigger the corresponding vulnerability in the test.

Two vLLM CVEs (CVE-2024-11041 and CVE-2025-47277) need no model file,
because the application itself opens the vulnerable channel and deserializes whatever arrives on it.
To prevent these two exploits in the negative instances, their PoNEs use a \emph{null application},
which imports the vulnerable module but never opens the channel.

Because both benchmarks contain the same packages, versions and file types,
a scanner that decides from package versions (GHSA or NVD matching) or from file types
flags both benchmarks the same way.
For this instance-level evaluation, any alert on the non-exploitability benchmark counts as a false positive.
An alert about the installed dependency's known vulnerability may still be valid as a component-level finding.

\vspace{-0.3cm}
\subsection{Tool Selection and Taxonomy}
\label{sec:rq:tools}

Candidate tools come from a GitHub search that combines security and machine-learning keywords,
from tools named in academic papers and grey literature, and from curated tool lists.
A tool remains when it is open source, runs locally and analyzes at least one component of a space (Section~\ref{sec:background:interaction}).
These criteria exclude commercial platforms~\cite{ciscoaidefense, hiddenlayer, jfrogadvsec, snykagentscan},
payload generators and benchmarks~\cite{ysoserial, mazeika2024harmbench}, and tools without a public repository.
Between two tools that analyze the same component in the same way, the more actively maintained one keeps.

The resulting set contains 12 tools, namely 11 security scanners in three groups and the PII detector Presidio.
Four \emph{model scanners}, picklescan~\cite{picklescan}, modelscan~\cite{modelscan}, ModelAudit~\cite{modelaudit} and Fickling~\cite{fickling}, read the model artifact.
Three \emph{code scanners} analyze source code.
The Trail of Bits rules~\cite{tobsemgrep} for Semgrep~\cite{semgrep} match code patterns one call site at a time.
Finally, the data-flow analyzers Pysa~\cite{pysa} and CodeQL~\cite{codeql} follow the application into the vulnerable library.
Four \emph{dependency scanners} analyze the installed packages or the services built from them.
Trivy~\cite{trivy} and mcp-scanner~\cite{mcpscanner} match package versions against vulnerability databases,
GuardDog~\cite{guarddog} applies malicious-package heuristics to package code and metadata.
AI-Infra-Guard~\cite{aiinfraguard} fingerprints a running AI service and matches its version to known CVEs.
The model scanners, mcp-scanner and AI-Infra-Guard target AI systems, and the other tools are general-purpose.
Presidio~\cite{presidio} detects PII, such as names, locations and phone numbers, rather than vulnerabilities.

Every tool runs with its built-in rules and models, and we choose only which files of a space it reads.
The one exception is the data-flow analyzers, which receive the application entry point as their only manual source
and keep their built-in sinks.
LLM-based analyzers and optional online lookups such as VirusTotal~\cite{virustotal} remain disabled.
Table~\ref{tab:tools} groups the tools by the components they analyze, following Section~\ref{sec:background:tools},
and a tool appears in every column whose component it reads.

Scanners that analyze all three components interaction are rare,
because such a scanner must read the payload in a model file and decide which sink in the loading library it reaches.
Model scanners read the file without the library,
and data-flow analyzers see the model only as a file path or a byte string~\cite{picklescan, fickling, codeql}.
The closest approaches cover only part of this path.
PickleBall allows only the classes that benign models of a library need~\cite{kellas2025pickleball},
TensorAbuse finds the TensorFlow APIs that a saved model can embed to read files or send messages~\cite{zhu2025tensorabuse},
and Liu et al.\ find library paths that end in a pickle load without analyzing a given model~\cite{liu2026hideseek}.
Dynamic approaches observe a load only for the loaders they hook~\cite{fickling}
or for model files loaded outside any application~\cite{casey2024exploit}.
Our taxonomy therefore stops at tools that analyze two components.

\begin{table}[htbp]
  \caption{Evaluated tools by the components of a space they analyze.
  Dep: the vulnerable package, its requirements, or its container image.}
  \label{tab:tools}
  \small
  \setlength{\tabcolsep}{3pt}
  \begin{tabular}{llccccc}
    \toprule
    & & \multicolumn{3}{c}{Single component} & \multicolumn{2}{c}{Two components} \\
    \cmidrule(lr){3-5}\cmidrule(lr){6-7}
    Tool & Version & Model & App & Dep & App + dep & Model + app \\
    \midrule
    picklescan      & 1.0.5   & \checkmark & & & & \\
    modelscan       & 0.8.8   & \checkmark & & & & \\
    ModelAudit      & 0.2.58  & \checkmark & & & & \\
    Fickling        & 0.1.13  & \checkmark & & & & \checkmark \\
    ToB Semgrep     & 1.187.0 & & \checkmark & \checkmark & & \\
    GuardDog        & 3.2.0   & & \checkmark & \checkmark & & \\
    Trivy           & 0.76.2  & & & \checkmark & & \\
    mcp-scanner     & 4.8.7   & & & \checkmark & & \\
    AI-Infra-Guard  & 0.1.0   & & & \checkmark & & \\
    Pysa            & 0.9.25  & & & & \checkmark & \\
    CodeQL          & 2.27.4  & & & & \checkmark & \\
    Presidio & 2.2.366 & \checkmark & \checkmark & \checkmark & & \\
    \bottomrule
  \end{tabular}
\end{table}

\vspace{-0.4cm}
\subsection{Evaluation Protocol}
\label{sec:rq:protocol}

\textbf{Input collection.}
Each PoE and each PoNE offers up to five inputs, namely the application code (\texttt{poc\_load.py}), the model artifact,
the vulnerable package from its virtual environment or container image, the pinned \texttt{requirements.txt},
and the Dockerfile or compose file of a served application.
Each tool reads only the inputs it supports (Appendix~\ref{app:tool-api}, Table~\ref{tab:tool-api}).

\textbf{Tool execution.}
Every tool runs with the configuration of Section~\ref{sec:rq:tools} and receives no PoE-specific tuning.
AI-Infra-Guard probes the served application of a PoE, which the pipeline starts locally.
Every tool scans both the PoE and the PoNE of each CVE entry.
Scan time runs from process start to completion, with no time limit.

\textbf{Finding normalization.}
The pipeline collects the structured output of each tool (JSON or SARIF, otherwise the text report)
and maps every finding to the schema
$\langle$tool, PoE, input, rule, severity, location, message$\rangle$,
with severity mapped to critical, high, medium, low or info.
A tool detects a PoE when it reports at least one finding above info severity,
and Fickling also detects a PoE when its runtime hook flags the load.
Trivy lists the advisories of every installed package and would flag every space,
so a Trivy detection counts only when it names the PoE's own CVE.
The same rule applies to the PoNEs.

\textbf{Outcome labeling.}
A detection on a PoE counts as a true positive, and a detection on a PoNE counts as a false positive
(Section~\ref{sec:rq:unexploitable}).
For every missed PoE, we read the logs of the tool and record the reason for the miss
(Section~\ref{sec:discussion:missed}).

\vspace{-0.3cm}
\subsection{Reproduction Environment}
\label{sec:rq:env}

\textbf{Dataset reproduction.}
The exploits run on a Linux workstation with an Intel Xeon w5-2445 CPU,
128\,GB of RAM and NVIDIA RTX A5000 GPUs (driver 610.43.02, CUDA 13.3),
running Arch Linux with kernel 7.0.11.
Each PoE has its own Python virtual environment with the package versions pinned in its \texttt{requirements.txt}.
Their Python versions range from 3.9 to 3.14, because some vulnerable releases install only on specific Python versions.
Two CVEs (CVE-2025-62608 and CVE-2025-62609) target Apple's MLX framework, which runs only on Apple Silicon.
These two PoEs run on a MacBook Pro with an Apple M5 chip and 32\,GB of RAM under macOS 26.7.3.
Fourteen PoEs run container images under rootless Podman 5.8.2 with Docker Compose 5.1.4.

\textbf{Scanner deployment and detection.}
All scanners run on the same workstation, each in its own virtual environment (Python 3.11 to 3.13),
separate from the PoE environments.
Table~\ref{tab:tools} lists the tool versions.
One script installs the tools, and a second script runs every step for each benchmark.
This second script builds the container images, copies the vulnerable packages out of them, and runs all scanners.
The scripts take the CVEs as arguments.
Three tools depend on data that changes over time.
Trivy uses a fixed snapshot of its database,
mcp-scanner queries advisory databases online,
and GuardDog downloads packages from PyPI at scan time.

\section{Results}
\label{sec:rq2:results}

A tool detects a space when it raises an alert above \emph{info} severity on it,
and Trivy only when it names the PoE's CVE (Section~\ref{sec:threats}).
A detected PoE is a true positive (TP) and a missed one a false negative (FN).
A flagged PoNE is a false positive (FP) and an unflagged one a true negative (TN).

\subsection{Performance on Exploitability Benchmark}
\label{sec:rq2:results:detection}

Table~\ref{tab:detect-cwe} reports how many PoEs each tool detects in each CWE group,
and its last two columns give the detected and missed totals.
The CWE groups follow Table~\ref{tab:format-cwe}, a PoE counts once for each of its CWE labels (footnote~\ref{fn:cwe-count}),
and the last row gives the number of PoEs per group.
Appendix~\ref{app:detect-matrix} (Table~\ref{tab:detect-matrix}) lists the outcome of every tool on every PoE.
The code and dependency scanners detect most PoEs, from 71 for Semgrep to 96 for CodeQL.
AI-Infra-Guard is the exception with 10 detections, because it needs a running service.
The model scanners detect between 27 and 67 PoEs, limited mainly by the formats they parse.
Fickling detects 13 of its 67 PoEs only through its runtime hook.
For the two vLLM CVEs without a model file, only this hook detects the PoE, and it flags neither PoNE.
mcp-scanner and Trivy are the only tools that name the CVE of a PoE.
Section~\ref{sec:discussion:missed} traces the misses of each tool to their causes.

\begin{table}[htbp]
  \caption{PoEs detected per tool and CWE group on the exploitability benchmark.}
  \label{tab:detect-cwe}
  \footnotesize
  \setlength{\tabcolsep}{2.6pt}
  \begin{tabular}{lrrrrrrrrrr}
    \toprule
    Tool & \multicolumn{5}{c}{664} & \multicolumn{2}{c}{707} & Other & Detected & Missed \\
    \cmidrule(lr){2-6}\cmidrule(lr){7-8}
    & 502 & 22 & 200 & 119 & other & 94 & other & & & \\
    \midrule
    picklescan & 30 & 0 & 1 & 1 & 0 & 0 & 1 & 0 & 32 & 67 \\
    modelscan & 27 & 0 & 0 & 0 & 0 & 0 & 0 & 0 & 27 & 72 \\
    ModelAudit & 43 & 6 & 5 & 2 & 7 & 2 & 1 & 2 & 58 & 41 \\
    Fickling & 42 & 3 & 6 & 3 & 6 & 7 & 4 & 5 & 67 & 32 \\
    ToB Semgrep & 45 & 5 & 6 & 3 & 7 & 7 & 5 & 5 & 71 & 28 \\
    GuardDog & 54 & 6 & 6 & 3 & 12 & 9 & 5 & 7 & 88 & 11 \\
    Trivy & 54 & 8 & 5 & 4 & 11 & 9 & 5 & 6 & 87 & 12 \\
    mcp-scanner & 58 & 8 & 5 & 4 & 11 & 9 & 5 & 6 & 91 & 8 \\
    AI-Infra-Guard & 4 & 0 & 1 & 3 & 2 & 0 & 0 & 2 & 10 & 89 \\
    Pysa & 42 & 7 & 3 & 3 & 13 & 8 & 5 & 6 & 72 & 27 \\
    CodeQL & 59 & 8 & 6 & 4 & 13 & 9 & 5 & 8 & 96 & 3 \\
    Presidio & 60 & 8 & 6 & 6 & 13 & 9 & 5 & 8 & 99 & 0 \\
    \midrule
    PoEs & 60 & 8 & 6 & 6 & 13 & 9 & 5 & 8 & 99 & \\
    \bottomrule
  \end{tabular}
\end{table}

\vspace{-0.5cm}
\subsection{Performance on Non-exploitability Benchmark}
\label{sec:rq2:results:precision}

Table~\ref{tab:notflag-cwe} reports how many PoNEs each tool does not detect in each CWE group, so a higher count is better.
Its last two columns give the not-detected total and the false positives (FP),
and groups and labels are counted as in Table~\ref{tab:detect-cwe}.
Appendix~\ref{app:fp-matrix} (Table~\ref{tab:fp-matrix}) lists the outcome of every tool on every PoNE.
A PoNE differs from its PoE only in the model artifact, or in the application for two vLLM CVEs (Section~\ref{sec:rq:unexploitable}).
A tool that analyzes only the application code and the loading library (Table~\ref{tab:tools})
therefore receives almost the same input on both benchmarks.
Semgrep, GuardDog, Trivy, mcp-scanner, AI-Infra-Guard and CodeQL flag exactly the PoNEs of the PoEs they detect,
and Pysa flags one more.
These tools report the vulnerable package or the dangerous call, not whether an input can exploit it.
Only the model scanners read the part that differs.
modelscan flags no PoNE, picklescan flags 9, ModelAudit 13 and Fickling 33.

\begin{table}[htbp]
  \caption{PoNEs not detected per tool and CWE group on the non-exploitability benchmark (higher is better).}
  \label{tab:notflag-cwe}
  \footnotesize
  \setlength{\tabcolsep}{3pt}
  \begin{tabular}{lrrrrrrrrrr}
    \toprule
    Tool & \multicolumn{5}{c}{664} & \multicolumn{2}{c}{707} & Other & Not detected & FP \\
    \cmidrule(lr){2-6}\cmidrule(lr){7-8}
    & 502 & 22 & 200 & 119 & other & 94 & other & & & \\
    \midrule
    picklescan & 52 & 8 & 6 & 5 & 12 & 9 & 4 & 8 & 90 & 9 \\
    modelscan & 60 & 8 & 6 & 6 & 13 & 9 & 5 & 8 & 99 & 0 \\
    ModelAudit & 48 & 8 & 6 & 5 & 11 & 9 & 4 & 8 & 86 & 13 \\
    Fickling & 48 & 5 & 0 & 2 & 8 & 7 & 1 & 5 & 66 & 33 \\
    ToB Semgrep & 15 & 3 & 0 & 3 & 6 & 2 & 0 & 3 & 28 & 71 \\
    GuardDog & 6 & 2 & 0 & 3 & 1 & 0 & 0 & 1 & 11 & 88 \\
    Trivy & 6 & 0 & 1 & 2 & 2 & 0 & 0 & 2 & 12 & 87 \\
    mcp-scanner & 2 & 0 & 1 & 2 & 2 & 0 & 0 & 2 & 8 & 91 \\
    AI-Infra-Guard & 56 & 8 & 5 & 3 & 11 & 9 & 5 & 6 & 89 & 10 \\
    Pysa & 18 & 0 & 2 & 3 & 0 & 1 & 0 & 2 & 26 & 73 \\
    CodeQL & 1 & 0 & 0 & 2 & 0 & 0 & 0 & 0 & 3 & 96 \\
    Presidio & 0 & 0 & 0 & 0 & 0 & 0 & 0 & 0 & 0 & 99 \\
    \midrule
    PoNEs & 60 & 8 & 6 & 6 & 13 & 9 & 5 & 8 & 99 & \\
    \bottomrule
  \end{tabular}
\end{table}

\vspace{-0.3cm}
\subsection{Overall Performance}
\label{sec:rq2:results:metrics}

\begin{figure}[htbp]
  \centering
  \includegraphics[width=0.8\columnwidth]{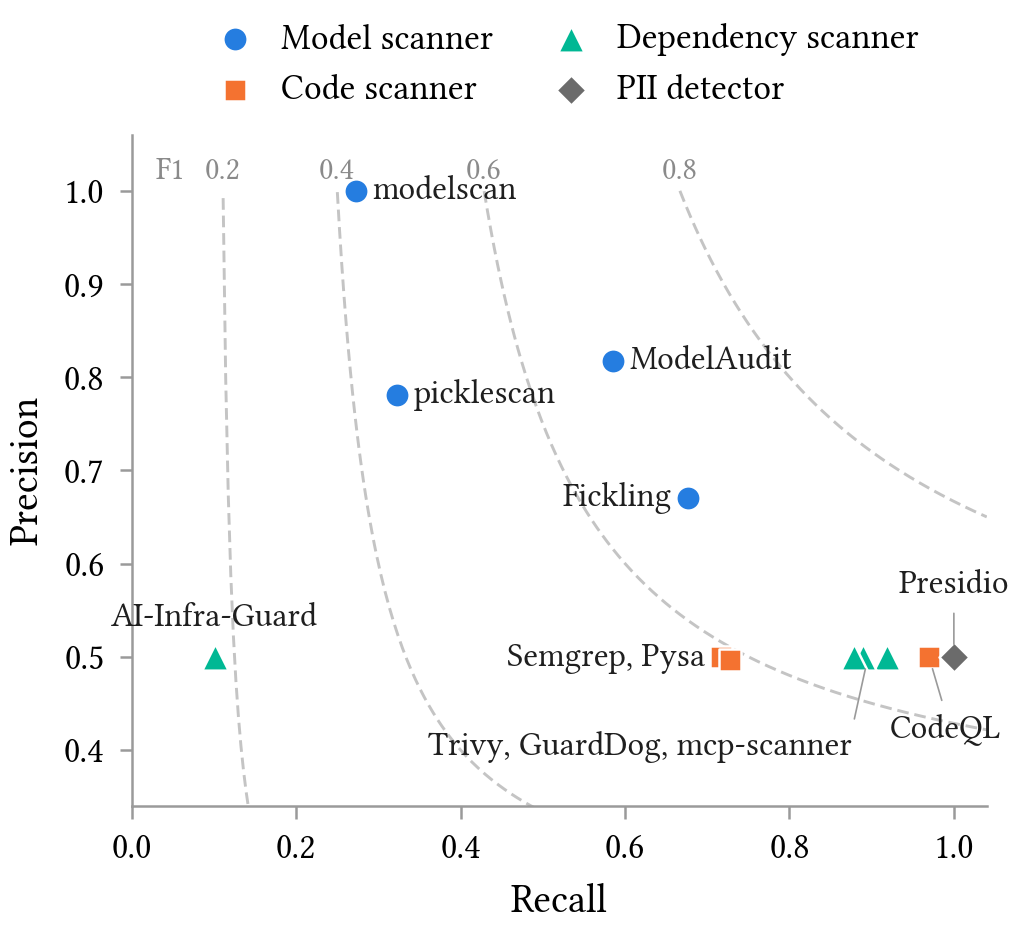}
  \caption{Precision against recall per tool over both benchmarks.
  Dashed curves join points of equal F1-score.}
  \label{fig:pr}
\end{figure}

Table~\ref{tab:metrics} combines both benchmarks into recall $\mathit{TP}/(\mathit{TP}+\mathit{FN})$,
precision $\mathit{TP}/(\mathit{TP}+\mathit{FP})$ and F1-score per tool,
and Figure~\ref{fig:pr} places each tool by its recall and precision.
The benchmarks pair each PoE with one PoNE, so the precision holds for this balanced setting only
and does not predict the precision of a tool in practice, where exploitable models are rare.
In this setting, a tool that flags every input reaches a precision of 0.50.

\begin{table}[htbp]
  \caption{Recall, precision and F1-score per tool.}
  \label{tab:metrics}
  \centering
  \footnotesize
  \setlength{\tabcolsep}{0pt}
  \begin{tabular*}{\dimexpr\columnwidth-14pt\relax}{@{\extracolsep{\fill}}lcccccccccccc@{}}
    \toprule
    & \makebox[0pt][l]{\hspace{-2pt}\rotatebox{45}{\tiny picklescan}} & \makebox[0pt][l]{\hspace{-2pt}\rotatebox{45}{\tiny modelscan}} & \makebox[0pt][l]{\hspace{-2pt}\rotatebox{45}{\tiny ModelAudit}} & \makebox[0pt][l]{\hspace{-2pt}\rotatebox{45}{\tiny Fickling}} & \makebox[0pt][l]{\hspace{-2pt}\rotatebox{45}{\tiny ToB Semgrep}} & \makebox[0pt][l]{\hspace{-2pt}\rotatebox{45}{\tiny GuardDog}} & \makebox[0pt][l]{\hspace{-2pt}\rotatebox{45}{\tiny Trivy}} & \makebox[0pt][l]{\hspace{-2pt}\rotatebox{45}{\tiny mcp-scanner}} & \makebox[0pt][l]{\hspace{-2pt}\rotatebox{45}{\tiny AI-Infra-Guard}} & \makebox[0pt][l]{\hspace{-2pt}\rotatebox{45}{\tiny Pysa}} & \makebox[0pt][l]{\hspace{-2pt}\rotatebox{45}{\tiny CodeQL}} & \makebox[0pt][l]{\hspace{-2pt}\rotatebox{45}{\tiny Presidio}} \\
    \midrule
    Recall & 0.32 & 0.27 & 0.59 & 0.68 & 0.72 & 0.89 & 0.88 & 0.92 & 0.10 & 0.73 & 0.97 & 1.00 \\
    Precision & 0.78 & 1.00 & 0.82 & 0.67 & 0.50 & 0.50 & 0.50 & 0.50 & 0.50 & 0.50 & 0.50 & 0.50 \\
    F1-score & 0.46 & 0.43 & 0.68 & 0.67 & 0.59 & 0.64 & 0.64 & 0.65 & 0.17 & 0.59 & 0.66 & 0.67 \\
    \bottomrule
  \end{tabular*}
\end{table}

No tool reaches both high recall and high precision.
Presidio flags all 99 PoEs and all 99 PoNEs, because every space contains a URL, an IP address or a name.
The best F1-scores, 0.68 for ModelAudit and 0.67 for Fickling, lie close to the 0.67 of Presidio.

\vspace{-0.25cm}
\section{Discussion}
\label{sec:rq2:discussion}

\subsection{Performance by Tool Group}
\label{sec:discussion:comparison}

How well a tool performs depends on which component of the space it reads
(the model artifact, the code or the dependencies), as Figure~\ref{fig:pr} shows.

\textbf{Model scanners.}
The model scanners are the only tools with a precision above 0.50, from 0.67 for Fickling to 1.00 for modelscan.
They read the model artifact, the only part that differs between a PoE and its PoNE in 97 of the 99 pairs,
so they can tell the two apart.
Their recall varies most, from 0.27 for modelscan to 0.68 for Fickling,
and follows the formats each tool parses (Section~\ref{sec:discussion:missed}).

\textbf{Dependency scanners.}
Trivy, mcp-scanner and GuardDog perform similarly, with a recall of 0.88 to 0.92 and an F1-score of 0.64 to 0.65.
Trivy and mcp-scanner match package versions against advisories, and most vulnerable versions have one.
GuardDog's malware rules for capabilities such as network access or process execution fire on most machine learning packages.
AI-Infra-Guard is an outlier with a recall of 0.10, because it probes only running services (Section~\ref{sec:threats}).

\textbf{Code scanners.}
The code scanners reach a recall of 0.72 to 0.97 and an F1-score of 0.59 to 0.66.
Many of their detections come from findings elsewhere in the large libraries (Section~\ref{sec:threats}).

Because the code and dependency scanners flag the PoNE of every PoE they detect (Section~\ref{sec:rq2:results:precision}),
they all lie on the horizontal line at a precision of 0.50 in Figure~\ref{fig:pr}, which Presidio ends at a recall of 1.00.
Model scanners check whether an artifact is malicious,
dependency scanners check whether the loader is vulnerable,
and the code scanners check whether the code reaches a dangerous call.
The three answers complement each other,
but none tells whether the attacker's model can exploit the loader in a space (Section~\ref{sec:background:attack}).

\vspace{-0.3cm}
\subsection{Causes of False Negatives}
\label{sec:discussion:missed}

We traced each miss in Section~\ref{sec:rq2:results:detection} to the logs and raw outputs of the scan,
without re-running any tool.
The misses follow three patterns,
each tied to a part of the loading path that the tool does not analyze (Section~\ref{sec:background:interaction}).

\textbf{Format coverage.}
Most misses of the model scanners come from a payload in a format or layer that the tool does not open,
rather than from its detection logic.
Table~\ref{tab:format-metrics} in Appendix~\ref{app:format-metrics} reports the precision, recall and F1-score of every tool per format.
picklescan and modelscan skip GGUF, ONNX, YAML and JSON files, and picklescan also skips Keras and HDF5.
modelscan checks Keras files only for Lambda layers.
A payload outside pickle accounts for 53 misses of picklescan and 51 of modelscan.
Both tools also miss pickle payloads that are base64 or hex encoded, gzip compressed, or stored in Arrow or Parquet metadata
(9 PoEs for picklescan and 10 for modelscan).
ModelAudit parses more formats, but 15 of its misses involve a payload file it does not recognize,
and in 8 the payload is Python code that a model configuration loads.
Fickling's runtime hook only sees pickle loads, so it never fires in 25 PoEs with a non-pickle payload.

\textbf{Language and ecosystem.}
Other flaws lie beyond the language or ecosystem that the tool analyzes.
Python-level tools stop before native code.
Semgrep and Pysa each miss 5 PoEs whose flaw lies in C or C++ code,
and CodeQL misses two in the C++ code behind the sentencepiece wrapper.
Native code is a known source of unsoundness in static analysis,
and objects allocated or accessed through native methods are a main source of the call-graph edges that static analyses miss in Java programs~\cite{livshits2015soundiness, sui2020recall}.
Many Python packages for machine learning ship such code as compiled extensions.
This gap also limits reachability analysis (cf.~Section~\ref{sec:background:exploitable}).
The dependency scanners miss vulnerable components outside Python packages.
Six PoEs target Ollama, a Go server inside a container image.
Trivy finds the binary, but its build information carries no version, so no advisory matches,
and mcp-scanner queries only PyPI packages.
Containers also hide the load from dynamic tools.
Fickling's runtime check cannot run in 5 PoEs, because the load happens inside a container or the PoE has no load function.
AI-Infra-Guard probes only running services, so it cannot assess the 85 PoEs that load the model in the application process.

\textbf{Rule coverage.}
In the remaining misses, the rules or the analysis of a tool do not cover the weakness or the loading API.
The Trail of Bits Semgrep rules are tied to frameworks such as PyTorch, NumPy, Keras and joblib.
Semgrep therefore misses plain \texttt{pickle} and \texttt{dill} calls (8 PoEs), \texttt{yaml.load} (2)
and other object-rebuilding mechanisms such as JSON revivers and msgpack hooks (4).
It misses them even though it scanned the files that contain the sinks.
The modelscan deny list lacks the gadgets of three PoEs, from nltk, f2py and \texttt{ssl.get\_server\_certificate}.
In 12 PoEs, ModelAudit reaches the malicious construct, such as an implausible GGUF length or a broken NumPy header,
but reports it only as \emph{info}.
Pysa loses the flow before it reaches a sink.
In 5 PoEs, the call from the application code does not resolve into the library because of re-exports or dynamic dispatch.
In 2, the built-in sink models do not attach to NumPy, which ships only type stubs.
In 2 more, the taint is lost through an environment variable or an object field.
Pysa also fails outright on 9 PoEs (Section~\ref{sec:threats}).
Trivy's database lacks four of the CVEs, all among the version-fallback PoEs (Section~\ref{sec:threats}),
and Trivy finds no package metadata for llamafactory, which one PoE ships as a source clone.
GuardDog's malware rules do not target vulnerabilities at all.
In the 11 PoEs it misses, the packages trigger only its info-level capability rules.
Rule-based tools thus work for the frameworks and gadgets their authors anticipated, and miss every loader API or gadget outside their lists.

\vspace{-0.3cm}
\subsection{Causes of False Positives}
\label{sec:discussion:fp}

False positives have two causes, depending on what the tool reads.
The code and dependency scanners see the same package and loading code in a PoE and its PoNE,
so they flag a PoNE whenever they flag its PoE.
Their findings are correct in that the vulnerable version is installed,
but they answer whether a weakness exists, not whether the attacker's input would exploit it under our attack model.
Industry experience counts such alerts, which developers do not act on, as effective false positives~\cite{sadowski2018lessons}.

The model scanners read the artifact,
so their false positives point to weaknesses in their own checks.
We found three causes.

\textbf{Benign pickles that import code.}
A pickle rebuilds objects by calling the functions it imports, so even a benign model imports code.
The model scanners judge these imports by name, not by what the calls do.
MLflow stores a Python model as a cloudpickle file that imports cloudpickle functions.
picklescan and ModelAudit flag these functions in 4 PoNEs,
and benign PyTorch, scikit-learn and \texttt{\_codecs} globals in 5 more.
Fickling flags the imports of the MLflow models,
and its runtime hook flags the load of 4 of them.
In 2 more PoNEs, Fickling raises an exception on a benign pickle inside the loader,
so the runtime check flags the load.
Such a name list cannot separate benign calls from malicious ones,
and it misses the gadgets it lacks (Section~\ref{sec:discussion:missed}).

\textbf{Non-pickle files read as pickle.}
Fickling's command-line check parses every file as a pickle.
A GGUF, HDF5, NumPy or JSON file contains invalid pickle opcodes,
and Fickling reports such a file as \emph{likely unsafe}.
This alone causes 25 of Fickling's 33 false positives.
Fickling thus treats a file it cannot parse as unsafe, not as outside its scope.

\textbf{Version and format heuristics.}
ModelAudit flags properties that benign files share.
It flags the PoNE of CVE-2025-12058 from the Keras version alone, as the dependency scanners do,
and a TensorFlow SavedModel for its standard checkpoint operations.
It also flags a skops file with mismatched magic bytes and a compressed file it cannot decompress.
Like Fickling, it treats an anomaly or an unreadable file as a risk.

\subsection{How Scanners Analyze Configuration Files}
\label{sec:discussion:config}

A configuration file looks like plain data, but it can tell the loader which code to run.
A configuration file carries the payload in 23 PoEs, 12 in JSON and 11 in YAML, through three mechanisms.
A field such as \texttt{auto\_map} can select repository code (Section~\ref{sec:background:llm}).
A YAML file read with an unsafe loader constructs arbitrary Python objects through its tags,
as in CVE-2025-50460 in ms-swift.
A template engine renders a template field, such as a chat template,
and the template reaches Python objects when the engine runs without a sandbox.
The model scanners do not read these files the way the loader does.
picklescan and modelscan skip JSON and YAML files.
ModelAudit reports a finding on a configuration file in a single PoE,
where it matches Jinja2 template injection patterns in CVE-2024-2952.
Fickling reads the files as pickles and reports their invalid opcodes on 8 configuration PoEs.
It reports the same on their PoNEs, so these findings reflect a parse failure, not a detection.

\textbf{CVE-2026-5241} in Transformers~5.2.0 shows how such a field defeats the caller's safeguard.
The application loads a model with the standard entry point, explicitly refusing remote code:
\begin{lstlisting}[basicstyle=\footnotesize\ttfamily,columns=fullflexible,
  xleftmargin=1em,frame=none,aboveskip=4pt,belowskip=4pt,language=Python]
AutoModel.from_pretrained(model_dir, trust_remote_code=False)
\end{lstlisting}
The attacker's \texttt{config.json} declares a LightGlue model and contains the following key-value pairs:
\begin{lstlisting}[basicstyle=\small\ttfamily,columns=fullflexible,
  xleftmargin=1em,frame=none,aboveskip=4pt,belowskip=4pt]
"trust_remote_code": true,
"keypoint_detector_config": {
    "_name_or_path": "attacker/detector"
}
\end{lstlisting}
The vulnerable LightGlue configuration reads \texttt{trust\_remote\_code} from the file, which overrides the caller's \texttt{False}.
It passes the value on when it loads the nested configuration from the repository named in \texttt{\_name\_or\_path}.
That second repository declares an \texttt{auto\_map} that names a Python module:
\begin{lstlisting}[basicstyle=\small\ttfamily,columns=fullflexible,
  xleftmargin=1em,frame=none,aboveskip=4pt,belowskip=4pt]
"auto_map": {
    "AutoConfig": "detector_config.DetectorConfig"
}
\end{lstlisting}
The Transformers library then imports \texttt{detector\_config}, and the import writes the sentinel file that the PoE's oracle checks.
The code runs while the configuration loads, before any weights are read.
Therefore, no weight file in the release needs to carry a payload.
None of picklescan, modelscan and ModelAudit flags this PoE.
The code scanners detect most configuration PoEs
(CodeQL 23, Pysa 19 and Semgrep 16),
but none of their findings points at the configuration file.
They analyze the code of the application and the library, but not what the keys of a configuration file make the loader do.
To them, a key such as \texttt{trust\_remote\_code} or \texttt{auto\_map} is plain data,
so their taint analysis cannot follow it to the module import it triggers.
Trivy and mcp-scanner flag the configuration PoEs from the package version alone.
Neither kind of tool therefore covers configuration files.
The model scanners look for binary payloads, and the code scanners for dangerous calls.
A check for these files must know how the loader reads them,
for instance which keys select code, which YAML tags build objects, and which fields a template renders.

\subsection{Performance Trade-off of Scanners}
\label{sec:discussion:tradeoff}

\textbf{Precision and recall.}
The tools trade recall for precision through the input they read.
CodeQL reaches the highest recall (0.97), modelscan the highest precision (1.00) and ModelAudit the highest F1-score (0.68).
84 of the 99 PoEs are detected accordingly by at least one model scanners.
Which side of this trade-off matters depends on who reads the alerts.
Industry reports treat precision as a condition for adoption,
because false positives erode developers' trust and lead engineers to ignore alarms~\cite{sadowski2018lessons, distefano2019scaling}.
Security practitioners instead accept many false positives to avoid a missed vulnerability~\cite{ami2024falsenegative}.

\textbf{Scalability.}
Scan cost differs by three orders of magnitude.
picklescan needs a median of 0.2\,s per PoE.
modelscan, ModelAudit, Fickling, Semgrep, Trivy and mcp-scanner need 8 to 13\,s.
GuardDog needs 107\,s, because it downloads every package pinned in \texttt{requirements.txt} from PyPI.
CodeQL needs a median of 79\,s and up to 355\,s, because it builds a database for each project.
Each CodeQL job runs with 12\,GB of memory.
Pysa needs a median of 192\,s per PoE,
but it fails on 9 PoEs, 2 of them after runs of more than nine hours.
Its whole run takes 36\,h, against less than 5\,h for every other tool.
Fickling's runtime check must also execute the untrusted load inside the target environment,
which a check before deployment should avoid.

\textbf{Implications.}
The fast model scanners suit a check at download time,
where developers see every alert and precision matters most.
The dependency scanners cheaply report a vulnerable loader,
but they say nothing about the artifact.
The code scanners suit a periodic security audit of the loading library,
where reviewers trade precision for recall and accept the cost and failures of these tools.
None of these uses decides whether a space is exploitable.
That decision needs an analysis of the model, the application and the library together.

\vspace{-0.3cm}
\section{Threats to Validity}
\label{sec:threats}

\textbf{Space-level alerts.}
Any alert counts as a detection, even an unrelated warning,
and only 17 of Pysa's 72 detections involve a deserialization sink.
Recall and precision thus measure how alerts separate spaces, not whether a tool finds the flaw,
and low precision does not mean a code or dependency scanner fails at its task.

\textbf{Python applications.}
All PoEs and PoNEs are Python applications, for the reasons given in Section~\ref{sec:rq:poc}.
The model scanners read only the artifact and do not depend on this choice.
The code and dependency scanners may perform differently on applications in other languages.
To reduce this effect, the pipeline scans the source of the Ollama Go server behind 6 PoEs
with the Go rules of Semgrep and the Go queries of CodeQL, and both tools detect all 6.
Trivy and mcp-scanner miss these PoEs, because they cannot match the Go binary to an advisory (Section~\ref{sec:discussion:missed}).

\textbf{Version fallback.}
We compared the version of each vulnerable package with the affected range
in the CVE advisory and in the GitHub Advisory Database.
For 94 of the 99 PoEs, the installed version falls in the affected range.
The other 5 PoEs use a newer version than the advisory lists,
because the original version no longer installs on our platform.
The oracle of each of these PoEs confirms that the exploit still works on the newer version.
For three of these CVEs, the advisory gives only the last version known to be affected and no fixed version.
A scanner that matches advisory version ranges can therefore miss these 5 PoEs even though the flaw is present.
These are 5 of Trivy's 12 misses.

\textbf{Scanner scope and failures.}
AI-Infra-Guard scans only running network services.
Only 14 of the 99 PoEs run a network service, and in one of them the service is the attacker's server.
For 27 of the other 85 PoEs, AI-Infra-Guard could fingerprint the vulnerable product, such as vLLM, MLflow, BentoML or Ray.
However, the applications never start these servers, so the pipeline does not start them either.
Starting these servers would raise the recall of AI-Infra-Guard from 0.10 to at most 0.37.
Pysa also fails during the scan, on 9 PoEs and 7 PoNEs.
On the PoEs, these failures are 6 worker crashes, 1 internal error and 2 runs stopped after more than nine hours without progress.
Even if every failed scan had detected the PoE, the recall of Pysa would rise from 0.73 to at most 0.82.
The set of failing PoEs varies between runs, and every failed scan counts as no finding.

\textbf{Scan-date snapshot.}
Two tools query live services at scan time.
mcp-scanner looks up advisories in OSV~\cite{osv} and PyPI.
GuardDog downloads from PyPI the newest release that satisfies each line of \texttt{requirements.txt},
which is the pinned version for the vulnerable package but the newest release for unpinned dependencies.
Their results therefore change as new advisories and releases appear.
Between two runs less than two weeks apart, mcp-scanner reported 26 to 30 more advisories
for an unchanged package (\texttt{filelock} 3.13.1) in 6 PoEs, all from one batch of \texttt{filelock} advisories published between the runs.
The detection counts stayed the same.
Trivy uses a fixed database snapshot taken before the scans, so it misses advisories published later.

\textbf{Extracted packages.}
For 13 PoEs, the vulnerable component exists only inside a container image.
For 7 of them, the pipeline copies the Python package out of the image for scanning.
For the 6 Ollama PoEs, the component is a Go binary.
The pipeline downloads its source at the commit recorded in the binary,
or at the release tag of the image when the binary records no commit (1 PoE).
This source may differ from the code inside the binary, for example through build flags or local patches.

\textbf{Built-in rules only.}
Every tool runs in its built-in, rule-based mode with no custom rules (Section~\ref{sec:rq:tools}).
Some tools also offer LLM-based modules, such as the MCP and agent scans of AI-Infra-Guard
and the code analyzers of mcp-scanner.
These modules need an external model and an API key, and their output can vary between runs,
so the evaluation leaves them out.
Tools that accept custom rules, such as Semgrep, CodeQL and Pysa,
could detect more PoEs with rules written for these flaws.

\vspace{-0.2cm}
\section{Related Work}
\label{sec:relatedwork}

\textbf{Measuring the AI model supply chain.}
A line of empirical work measures how models are shared and reused, and motivates our focus on
spaces.
Hugging Face hosts around 2.1 million models~\cite{siddiq2026rce, siddiq2026execution}, and
pre-trained models are routinely reused and fine-tuned~\cite{jiang2023reuse}. In a survey of 271
industrial practitioners, only 24.3\% use no third-party models, and 48.1\% fine-tune them on
internal data~\cite{grosse2024threat}.
Unsafe formats persist: 44.9\% of popular Hugging Face models still use \texttt{pickle}, and
repositories with pickle models are downloaded over 2.1 billion times per
month~\cite{kellas2025pickleball}.
Across five model hubs, around 45,000 repositories ship custom code that runs at load time when
remote code is trusted~\cite{siddiq2026rce}, and configuration files act as a further execution
surface~\cite{siddiq2026execution, ding2025rusty}.
Flagging a model does not stop its use: 22.1\% of models flagged as vulnerable remain referenced
in over 5,000 open-source repositories and 1,239 Hugging Face spaces~\cite{nguyen2026vulnerable}.
Malicious models have been found on public hubs~\cite{meiklejohn2025supply, jfrog2024malicious,
casey2024exploit}, and developers report unsafe deserialization among their most frequent security
issues~\cite{nguyen2026securing}.
These studies establish the risk and its prevalence.
We build on them focusing on actual exploitability.

\textbf{Vulnerability datasets and empirical studies.}
Several studies characterize vulnerabilities in AI software from disclosed data,
and advisories often lack the detail needed to classify them~\cite{maugeri2025aicve}.
Studies of machine learning libraries and deep learning systems focus on memory and numeric errors
and report no deserialization category.
They find that about 9\% of vulnerabilities cannot be aligned with a
CWE, and that reproducible proofs of concept are seldom
available~\cite{harzevili2023characterizing, lai2025dlweaknesses}.
In LLM inference frameworks, unsafe deserialization and memory-safety errors dominate, but 15 of 29
advisories carry no CWE identifier~\cite{gomezrangel2025wild}.
Disclosure can also lag behind issue
reports by up to 392 days~\cite{nguyen2026securing}.
CVEfixes pairs vulnerabilities with their fixing commits~\cite{bhandari2021cvefixes}.
These datasets come from advisory text, commits or static findings.
Our benchmarks instead pair each CVE with executed PoEs and PoNEs.

\textbf{Attacks on model files and loaders.}
Parallel work crafts new attacks rather than benchmarking known ones.
Payloads hide in pickles~\cite{zhao2024modelsarecodes, huang2022painpickle},
in nested archives and polyglot files~\cite{liu2026hideseek},
and in TensorFlow graphs and mobile models~\cite{zhu2025tensorabuse, nabeel2025deepdive, hua2026malmodel}.
Safe loading modes have themselves been bypassed~\cite{digregorio2026insecurity}.
Generic call-graph analysis misses the implicit invocations in
LLM-integrated applications~\cite{liu2024llmsmith}. The software components around models also
widen the attack surface~\cite{sood2025malicious, tum2023risk, hu2025llmsc}.
These works show what an attacker can do with a model file.
Our benchmarks ask whether tools detect such exploits when combined with an exposed application and a vulnerable library.

\textbf{Scanner and defense evaluations.}
Closest to our evaluation, prior work measures model scanners and load-time defenses.
PickleBall shows that deny-list scanners produce both false positives and false negatives, and
proposes load-time policies for pickle~\cite{kellas2025pickleball}. Other work compares model
scanners qualitatively~\cite{zhao2024modelsarecodes}, evaluates them against stealthy pickle
payloads~\cite{liu2026hideseek} or a small set of proofs of concept~\cite{digregorio2026insecurity},
or proposes verification before deserialization~\cite{dhekne2026modelstamp}.
Bad Snakes evaluates PyPI malware scanners with benign packages as negatives, and shows that
operators tolerate few false alarms~\cite{vu2023badsnakes}. Other detectors target malicious
packages~\cite{zhang2025cerebro}.
These evaluations use malicious files or packages as positives, and benign ones as negatives.
We instead use exploitable spaces with vulnerable loading libraries as positives, and non-exploitable spaces
with the same libraries as negatives.
These negatives expose false positives from tools that equate a vulnerable component with an exploitable one.

\textbf{Reachability in software composition analysis.}
SCA research replaces the presence of a vulnerable version with reachability~\cite{pashchenko2018vulnerable, imtiaz2021sca, ponta2018beyond},
but in spaces the model artifact selects the code path at load time, so our ground truth comes from executed PoE and PoNE tests.

\textbf{Executed ground truth for static analysis.}
Research on call-graph construction evaluates static analyses against ground truth recorded from executions.
Sui et al.\ compare static call graphs of Java programs with an oracle of program behavior
recorded while built-in and generated tests run,
and identify the language features behind the missed edges~\cite{sui2020recall}.
Chakraborty et al.\ use dynamic call graphs of JavaScript applications as ground truth
and quantify the root causes of the edges that a static analysis misses~\cite{chakraborty2022rootcause}.
Lehmann et al.\ encode the challenges of WebAssembly in executable microbenchmarks with a known call graph.
They measure the soundness and precision of existing analyses on them
and reveal unsoundness that none of the tools documents~\cite{lehmann2023tough}.
Our benchmarks apply this principle to security tools in the AI supply chain,
but measure their alerts against exploitability rather than call edges, with PoNEs as negatives.

\vspace{-0.2cm}
\section{Conclusion}
\label{sec:conclusion}

Whether a vulnerability in an AI application is exploitable depends on how the application code,
the model artifact and the loading library interact.
We built two ground-truth benchmarks to measure whether security tools capture this interaction.
The exploitability benchmark holds PoEs of disclosed CVEs in loading libraries across many model formats.
The non-exploitability benchmark pairs each PoE with a PoNE that keeps the vulnerable dependency but makes it non-exploitable in this context by design.
We evaluated 12 tools, namely 11 security tools across three analysis patterns and the PII detector Presidio.

No tool reaches both high recall and high precision.
The code and dependency scanners detect most PoEs, but they also flag the matching PoNEs,
so their precision stays at the level of a tool that flags every input.
The model scanners are the only tools that separate exploitable from non-exploitable inputs,
but they parse few formats and miss many PoEs.
The best F1-score lies barely above that of Presidio, which flags every input.
The misses trace to three gaps.
The payload sits in a format or layer that the tool does not open,
the flaw lies in native code or outside the Python ecosystem,
or the rules of the tool do not cover the weakness or the loading API.
Configuration files show these gaps most clearly,
because a JSON or YAML file decides which code the loader runs and almost no tool reads it that way.

Deciding exploitability therefore calls for tools that analyze the three components together, i.e. add context to the analysis. 
Such a tool would know which keys, tags and template fields of the loader select code.
It would also follow the payload from the model file to the sink it reaches in the library,
under the settings of the application.
Our benchmarks provide executed ground truth to measure such tools.
Future work can extend the evaluation to LLM-based analyzers and custom rules,
and the benchmarks to loaders outside the Python ecosystem.
\vspace{-0.25cm}

\begin{acks}
This work was supported by the New Zealand Ministry of Business, Innovation and Employment (MBIE) Endeavour Fund,
project RTVU2506 ``Finding, understanding, and mitigating vulnerabilities in domestic and global software supply chains''.
\end{acks}

\bibliographystyle{ACM-Reference-Format}
\bibliography{references}


\begin{thebibliography}{82}

%%% the Web address.

\ifx \showCODEN    \undefined \def \showCODEN     #1{\unskip}     \fi
\ifx \showISBNx    \undefined \def \showISBNx     #1{\unskip}     \fi
\ifx \showISBNxiii \undefined \def \showISBNxiii  #1{\unskip}     \fi
\ifx \showISSN     \undefined \def \showISSN      #1{\unskip}     \fi
\ifx \showLCCN     \undefined \def \showLCCN      #1{\unskip}     \fi
\ifx \shownote     \undefined \def \shownote      #1{#1}          \fi
\ifx \showarticletitle \undefined \def \showarticletitle #1{#1}   \fi
\ifx \showURL      \undefined \def \showURL       {\relax}        \fi
% invisible to TeX
\providecommand\bibfield[2]{#2}
\providecommand\bibinfo[2]{#2}
\providecommand\natexlab[1]{#1}
\providecommand\showeprint[2][]{arXiv:#2}

\bibitem[Ami et~al\mbox{.}(2024)]%
        {ami2024falsenegative}
\bibfield{author}{\bibinfo{person}{Amit~Seal Ami}, \bibinfo{person}{Kevin
  Moran}, \bibinfo{person}{Denys Poshyvanyk}, {and} \bibinfo{person}{Adwait
  Nadkarni}.} \bibinfo{year}{2024}\natexlab{}.
\newblock \showarticletitle{``False negative -- that one is going to kill
  you'': Understanding Industry Perspectives of Static Analysis based Security
  Testing}. In \bibinfo{booktitle}{\emph{2024 IEEE Symposium on Security and
  Privacy (SP)}}. \bibinfo{publisher}{IEEE}, \bibinfo{address}{Piscataway, NJ,
  USA}, \bibinfo{pages}{3979--3997}.
\newblock
\href{https://doi.org/10.1109/SP54263.2024.00019}{doi:\nolinkurl{10.1109/SP54263.2024.00019}}


\bibitem[{Anchore}(2020a)]%
        {grype}
\bibfield{author}{\bibinfo{person}{{Anchore}}.}
  \bibinfo{year}{2020}\natexlab{a}.
\newblock \bibinfo{booktitle}{\emph{Grype: A vulnerability scanner for
  container images and filesystems}}.
\newblock
\urldef\tempurl%
\url{https://github.com/anchore/grype}
\showURL{%
Retrieved December 12, 2026 from \tempurl}


\bibitem[{Anchore}(2020b)]%
        {syft}
\bibfield{author}{\bibinfo{person}{{Anchore}}.}
  \bibinfo{year}{2020}\natexlab{b}.
\newblock \bibinfo{booktitle}{\emph{Syft: {CLI} tool and library for generating
  a Software Bill of Materials from container images and filesystems}}.
\newblock
\urldef\tempurl%
\url{https://github.com/anchore/syft}
\showURL{%
Retrieved December 12, 2026 from \tempurl}


\bibitem[{Aqua Security}(2019)]%
        {trivy}
\bibfield{author}{\bibinfo{person}{{Aqua Security}}.}
  \bibinfo{year}{2019}\natexlab{}.
\newblock \bibinfo{booktitle}{\emph{Trivy: Find vulnerabilities,
  misconfigurations, secrets, {SBOM} in containers, {Kubernetes}, code
  repositories, clouds and more}}.
\newblock
\urldef\tempurl%
\url{https://github.com/aquasecurity/trivy}
\showURL{%
Retrieved November 30, 2026 from \tempurl}


\bibitem[Bhandari et~al\mbox{.}(2021)]%
        {bhandari2021cvefixes}
\bibfield{author}{\bibinfo{person}{Guru Bhandari}, \bibinfo{person}{Amara
  Naseer}, {and} \bibinfo{person}{Leon Moonen}.}
  \bibinfo{year}{2021}\natexlab{}.
\newblock \showarticletitle{CVEfixes: automated collection of vulnerabilities
  and their fixes from open-source software}. In
  \bibinfo{booktitle}{\emph{Proceedings of the 17th International Conference on
  Predictive Models and Data Analytics in Software Engineering}} (Athens,
  Greece) \emph{(\bibinfo{series}{PROMISE 2021})}.
  \bibinfo{publisher}{Association for Computing Machinery},
  \bibinfo{address}{New York, NY, USA}, \bibinfo{pages}{30–39}.
\newblock
\showISBNx{9781450386807}
\href{https://doi.org/10.1145/3475960.3475985}{doi:\nolinkurl{10.1145/3475960.3475985}}


\bibitem[Chakraborty et~al\mbox{.}(2022)]%
        {chakraborty2022rootcause}
\bibfield{author}{\bibinfo{person}{Madhurima Chakraborty},
  \bibinfo{person}{Renzo Olivares}, \bibinfo{person}{Manu Sridharan}, {and}
  \bibinfo{person}{Behnaz Hassanshahi}.} \bibinfo{year}{2022}\natexlab{}.
\newblock \showarticletitle{{Automatic Root Cause Quantification for Missing
  Edges in JavaScript Call Graphs}}. In \bibinfo{booktitle}{\emph{36th European
  Conference on Object-Oriented Programming (ECOOP 2022)}}
  \emph{(\bibinfo{series}{Leibniz International Proceedings in Informatics
  (LIPIcs)}, Vol.~\bibinfo{volume}{222})},
  \bibfield{editor}{\bibinfo{person}{Karim Ali} {and} \bibinfo{person}{Jan
  Vitek}} (Eds.). \bibinfo{publisher}{Schloss Dagstuhl -- Leibniz-Zentrum
  f{\"u}r Informatik}, \bibinfo{address}{Dagstuhl, Germany},
  \bibinfo{pages}{3:1--3:28}.
\newblock
\showISBNx{978-3-95977-225-9}
\showISSN{1868-8969}
\href{https://doi.org/10.4230/LIPIcs.ECOOP.2022.3}{doi:\nolinkurl{10.4230/LIPIcs.ECOOP.2022.3}}


\bibitem[Christou et~al\mbox{.}(2023)]%
        {christou2023ivysyn}
\bibfield{author}{\bibinfo{person}{Neophytos Christou}, \bibinfo{person}{Di
  Jin}, \bibinfo{person}{Vaggelis Atlidakis}, \bibinfo{person}{Baishakhi Ray},
  {and} \bibinfo{person}{Vasileios~P. Kemerlis}.}
  \bibinfo{year}{2023}\natexlab{}.
\newblock \showarticletitle{{IvySyn}: Automated Vulnerability Discovery in Deep
  Learning Frameworks}. In \bibinfo{booktitle}{\emph{32nd USENIX Security
  Symposium (USENIX Security 23)}}. \bibinfo{publisher}{USENIX Association},
  \bibinfo{address}{Anaheim, CA}, \bibinfo{pages}{2383--2400}.
\newblock
\showISBNx{978-1-939133-37-3}
\urldef\tempurl%
\url{https://www.usenix.org/conference/usenixsecurity23/presentation/christou}
\showURL{%
\tempurl}


\bibitem[{Cisco}(2026)]%
        {ciscoaidefense}
\bibfield{author}{\bibinfo{person}{{Cisco}}.} \bibinfo{year}{2026}\natexlab{}.
\newblock \bibinfo{booktitle}{\emph{Cisco {AI} Defense}}.
\newblock
\urldef\tempurl%
\url{https://www.cisco.com/site/us/en/products/security/ai-defense/index.html}
\showURL{%
Retrieved December 9, 2026 from \tempurl}


\bibitem[{Cisco AI Defense}(2025)]%
        {mcpscanner}
\bibfield{author}{\bibinfo{person}{{Cisco AI Defense}}.}
  \bibinfo{year}{2025}\natexlab{}.
\newblock \bibinfo{booktitle}{\emph{{MCP Scanner}: Scan {MCP} servers for
  potential threats and security findings}}.
\newblock
\urldef\tempurl%
\url{https://github.com/cisco-ai-defense/mcp-scanner}
\showURL{%
Retrieved December 9, 2026 from \tempurl}


\bibitem[{Datadog}(2022)]%
        {guarddog}
\bibfield{author}{\bibinfo{person}{{Datadog}}.}
  \bibinfo{year}{2022}\natexlab{}.
\newblock \bibinfo{booktitle}{\emph{{GuardDog}: Identify malicious {PyPI} and
  npm packages}}.
\newblock
\urldef\tempurl%
\url{https://github.com/DataDog/guarddog}
\showURL{%
Retrieved December 9, 2026 from \tempurl}


\bibitem[Dhekne(2026)]%
        {dhekne2026modelstamp}
\bibfield{author}{\bibinfo{person}{Anagha Dhekne}.}
  \bibinfo{year}{2026}\natexlab{}.
\newblock \bibinfo{booktitle}{\emph{Modelstamp: Pre-Deserialization
  Verification of Machine-Learning Artifacts and Runtime Environment State}}.
\newblock
\showeprint[arxiv]{2609.01781}~[cs.SE]
\href{https://doi.org/10.48550/arXiv.2609.01781}{doi:\nolinkurl{10.48550/arXiv.2609.01781}}


\bibitem[Dietrich et~al\mbox{.}(2017)]%
        {dietrich2017evilpickles}
\bibfield{author}{\bibinfo{person}{Jens Dietrich}, \bibinfo{person}{Kamil
  Jezek}, \bibinfo{person}{Shawn Rasheed}, \bibinfo{person}{Amjed Tahir}, {and}
  \bibinfo{person}{Alex Potanin}.} \bibinfo{year}{2017}\natexlab{}.
\newblock \showarticletitle{{Evil Pickles: DoS Attacks Based on Object-Graph
  Engineering}}. In \bibinfo{booktitle}{\emph{31st European Conference on
  Object-Oriented Programming (ECOOP 2017)}} \emph{(\bibinfo{series}{Leibniz
  International Proceedings in Informatics (LIPIcs)},
  Vol.~\bibinfo{volume}{74})}, \bibfield{editor}{\bibinfo{person}{Peter
  M\"{u}ller}} (Ed.). \bibinfo{publisher}{Schloss Dagstuhl -- Leibniz-Zentrum
  f{\"u}r Informatik}, \bibinfo{address}{Dagstuhl, Germany},
  \bibinfo{pages}{10:1--10:32}.
\newblock
\showISBNx{978-3-95977-035-4}
\showISSN{1868-8969}
\href{https://doi.org/10.4230/LIPIcs.ECOOP.2017.10}{doi:\nolinkurl{10.4230/LIPIcs.ECOOP.2017.10}}


\bibitem[Digregorio et~al\mbox{.}(2026)]%
        {digregorio2026insecurity}
\bibfield{author}{\bibinfo{person}{Gabriele Digregorio}, \bibinfo{person}{Marco
  Di~Gennaro}, \bibinfo{person}{Stefano Zanero}, \bibinfo{person}{Stefano
  Longari}, {and} \bibinfo{person}{Michele Carminati}.}
  \bibinfo{year}{2026}\natexlab{}.
\newblock \showarticletitle{On the (In)Security of Loading Machine Learning
  Models}. In \bibinfo{booktitle}{\emph{2026 IEEE Symposium on Security and
  Privacy (SP)}}. \bibinfo{publisher}{IEEE}, \bibinfo{address}{Piscataway, NJ,
  USA}, \bibinfo{pages}{272--289}.
\newblock
\href{https://doi.org/10.1109/SP63933.2026.00123}{doi:\nolinkurl{10.1109/SP63933.2026.00123}}


\bibitem[Ding et~al\mbox{.}(2025)]%
        {ding2025rusty}
\bibfield{author}{\bibinfo{person}{Ziqi Ding}, \bibinfo{person}{Qian Fu},
  \bibinfo{person}{Junchen Ding}, \bibinfo{person}{Gelei Deng},
  \bibinfo{person}{Yi Liu}, {and} \bibinfo{person}{Yuekang Li}.}
  \bibinfo{year}{2025}\natexlab{}.
\newblock \bibinfo{booktitle}{\emph{A Rusty Link in the AI Supply Chain:
  Detecting Evil Configurations in Model Repositories}}.
\newblock
\showeprint[arxiv]{2505.01067}~[cs.CR]
\href{https://doi.org/10.48550/arXiv.2505.01067}{doi:\nolinkurl{10.48550/arXiv.2505.01067}}


\bibitem[Distefano et~al\mbox{.}(2019)]%
        {distefano2019scaling}
\bibfield{author}{\bibinfo{person}{Dino Distefano}, \bibinfo{person}{Manuel
  F{\"a}hndrich}, \bibinfo{person}{Francesco Logozzo}, {and}
  \bibinfo{person}{Peter~W. O'Hearn}.} \bibinfo{year}{2019}\natexlab{}.
\newblock \showarticletitle{Scaling static analyses at Facebook}.
\newblock \bibinfo{journal}{\emph{Commun. ACM}} \bibinfo{volume}{62},
  \bibinfo{number}{8} (\bibinfo{date}{July} \bibinfo{year}{2019}),
  \bibinfo{pages}{62–70}.
\newblock
\showISSN{0001-0782}
\href{https://doi.org/10.1145/3338112}{doi:\nolinkurl{10.1145/3338112}}


\bibitem[Dullien(2020)]%
        {dullien2020weird}
\bibfield{author}{\bibinfo{person}{Thomas Dullien}.}
  \bibinfo{year}{2020}\natexlab{}.
\newblock \showarticletitle{Weird Machines, Exploitability, and Provable
  Unexploitability}.
\newblock \bibinfo{journal}{\emph{IEEE Transactions on Emerging Topics in
  Computing}} \bibinfo{volume}{8}, \bibinfo{number}{2} (\bibinfo{year}{2020}),
  \bibinfo{pages}{391--403}.
\newblock
\href{https://doi.org/10.1109/TETC.2017.2785299}{doi:\nolinkurl{10.1109/TETC.2017.2785299}}


\bibitem[Frohoff(2015)]%
        {ysoserial}
\bibfield{author}{\bibinfo{person}{Chris Frohoff}.}
  \bibinfo{year}{2015}\natexlab{}.
\newblock \bibinfo{booktitle}{\emph{ysoserial: A proof-of-concept tool for
  generating payloads that exploit unsafe {Java} object deserialization}}.
\newblock
\urldef\tempurl%
\url{https://github.com/frohoff/ysoserial}
\showURL{%
Retrieved December 9, 2026 from \tempurl}


\bibitem[{GitHub}(2019)]%
        {codeql}
\bibfield{author}{\bibinfo{person}{{GitHub}}.} \bibinfo{year}{2019}\natexlab{}.
\newblock \bibinfo{booktitle}{\emph{{CodeQL}: Semantic code analysis engine}}.
\newblock
\urldef\tempurl%
\url{https://codeql.github.com}
\showURL{%
Retrieved November 30, 2026 from \tempurl}


\bibitem[{GitHub}(2025)]%
        {ghsa53q9}
\bibfield{author}{\bibinfo{person}{{GitHub}}.} \bibinfo{year}{2025}\natexlab{}.
\newblock \bibinfo{booktitle}{\emph{{PyTorch}: torch.load with
  weights\_only=True leads to remote code execution ({GHSA-53q9-r3pm-6pq6},
  {CVE-2025-32434})}}.
\newblock
\urldef\tempurl%
\url{https://github.com/advisories/GHSA-53q9-r3pm-6pq6}
\showURL{%
Retrieved December 12, 2026 from \tempurl}


\bibitem[{GitHub}(2026)]%
        {ghsa}
\bibfield{author}{\bibinfo{person}{{GitHub}}.} \bibinfo{year}{2026}\natexlab{}.
\newblock \bibinfo{booktitle}{\emph{{GitHub} Advisory Database}}.
\newblock
\urldef\tempurl%
\url{https://github.com/advisories}
\showURL{%
Retrieved November 30, 2026 from \tempurl}


\bibitem[Gomez-Rangel et~al\mbox{.}(2025)]%
        {gomezrangel2025wild}
\bibfield{author}{\bibinfo{person}{Julia Gomez-Rangel}, \bibinfo{person}{Young
  Lee}, {and} \bibinfo{person}{Bozhen Liu}.} \bibinfo{year}{2025}\natexlab{}.
\newblock \showarticletitle{Security in the Wild: An Empirical Analysis of
  LLM-Powered Applications and Local Inference Frameworks}. In
  \bibinfo{booktitle}{\emph{2025 2nd IEEE/ACM International Conference on
  AI-powered Software (AIware)}}. \bibinfo{publisher}{IEEE},
  \bibinfo{address}{Piscataway, NJ, USA}, \bibinfo{pages}{149--159}.
\newblock
\href{https://doi.org/10.1109/AIware69974.2025.00024}{doi:\nolinkurl{10.1109/AIware69974.2025.00024}}


\bibitem[{Google}(2021)]%
        {osv}
\bibfield{author}{\bibinfo{person}{{Google}}.} \bibinfo{year}{2021}\natexlab{}.
\newblock \bibinfo{booktitle}{\emph{{OSV}: Open Source Vulnerabilities}}.
\newblock
\urldef\tempurl%
\url{https://osv.dev}
\showURL{%
Retrieved December 12, 2026 from \tempurl}


\bibitem[Grosse et~al\mbox{.}(2024)]%
        {grosse2024threat}
\bibfield{author}{\bibinfo{person}{Kathrin Grosse}, \bibinfo{person}{Lukas
  Bieringer}, \bibinfo{person}{Tarek~R. Besold}, {and}
  \bibinfo{person}{Alexandre~M. Alahi}.} \bibinfo{year}{2024}\natexlab{}.
\newblock \showarticletitle{Towards More Practical Threat Models in Artificial
  Intelligence Security}. In \bibinfo{booktitle}{\emph{33rd USENIX Security
  Symposium (USENIX Security 24)}}. \bibinfo{publisher}{USENIX Association},
  \bibinfo{address}{Philadelphia, PA}, \bibinfo{pages}{4891--4908}.
\newblock
\showISBNx{978-1-939133-44-1}
\urldef\tempurl%
\url{https://www.usenix.org/conference/usenixsecurity24/presentation/grosse}
\showURL{%
\tempurl}


\bibitem[Guo et~al\mbox{.}(2026)]%
        {loader26}
\bibfield{author}{\bibinfo{person}{Xiang Guo}, \bibinfo{person}{Shawn Rasheed},
  \bibinfo{person}{Timoth{\'e}e Riom}, \bibinfo{person}{Heitor Gomes}, {and}
  \bibinfo{person}{Jens Dietrich}.} \bibinfo{year}{2026}\natexlab{}.
\newblock \showarticletitle{When Models Meet Loaders: Deserialisation Risk in
  {Hugging Face}}. In \bibinfo{booktitle}{\emph{Proceedings of the 2026
  Workshop on Software Supply Chain Offensive Research and Ecosystem Defenses
  (SCORED '26, in press)}}. \bibinfo{publisher}{ACM}, \bibinfo{address}{New
  York, NY, USA}.
\newblock


\bibitem[Harzevili et~al\mbox{.}(2023)]%
        {harzevili2023characterizing}
\bibfield{author}{\bibinfo{person}{Nima~Shiri Harzevili}, \bibinfo{person}{Jiho
  Shin}, \bibinfo{person}{Junjie Wang}, \bibinfo{person}{Song Wang}, {and}
  \bibinfo{person}{Nachiappan Nagappan}.} \bibinfo{year}{2023}\natexlab{}.
\newblock \showarticletitle{Characterizing and Understanding Software Security
  Vulnerabilities in Machine Learning Libraries}. In
  \bibinfo{booktitle}{\emph{2023 IEEE/ACM 20th International Conference on
  Mining Software Repositories (MSR)}}. \bibinfo{publisher}{IEEE},
  \bibinfo{address}{Piscataway, NJ, USA}, \bibinfo{pages}{27--38}.
\newblock
\href{https://doi.org/10.1109/MSR59073.2023.00018}{doi:\nolinkurl{10.1109/MSR59073.2023.00018}}


\bibitem[{HiddenLayer}(2026)]%
        {hiddenlayer}
\bibfield{author}{\bibinfo{person}{{HiddenLayer}}.}
  \bibinfo{year}{2026}\natexlab{}.
\newblock \bibinfo{booktitle}{\emph{{HiddenLayer} {AI} Security Platform}}.
\newblock
\urldef\tempurl%
\url{https://hiddenlayer.com}
\showURL{%
Retrieved December 9, 2026 from \tempurl}


\bibitem[Householder et~al\mbox{.}(2017)]%
        {certcvd}
\bibfield{author}{\bibinfo{person}{Allen~D. Householder},
  \bibinfo{person}{Garret Wassermann}, \bibinfo{person}{Art Manion}, {and}
  \bibinfo{person}{Chris King}.} \bibinfo{year}{2017}\natexlab{}.
\newblock \bibinfo{booktitle}{\emph{The {CERT} Guide to Coordinated
  Vulnerability Disclosure}}.
\newblock Software Engineering Institute, Carnegie Mellon University.
\newblock
\urldef\tempurl%
\url{https://certcc.github.io/CERT-Guide-to-CVD/}
\showURL{%
Retrieved December 9, 2026 from \tempurl}


\bibitem[Hu et~al\mbox{.}(2025)]%
        {hu2025llmsc}
\bibfield{author}{\bibinfo{person}{Qiang Hu}, \bibinfo{person}{Xiaofei Xie},
  \bibinfo{person}{Sen Chen}, \bibinfo{person}{Lili Quan}, {and}
  \bibinfo{person}{Lei Ma}.} \bibinfo{year}{2025}\natexlab{}.
\newblock \showarticletitle{Large Language Model Supply Chain: Open Problems
  From the Security Perspective}. In \bibinfo{booktitle}{\emph{Proceedings of
  the 34th ACM SIGSOFT International Symposium on Software Testing and
  Analysis}} (Trondheim, Norway) \emph{(\bibinfo{series}{ISSTA Companion
  '25})}. \bibinfo{publisher}{Association for Computing Machinery},
  \bibinfo{address}{New York, NY, USA}, \bibinfo{pages}{169–173}.
\newblock
\showISBNx{9798400714740}
\href{https://doi.org/10.1145/3713081.3731747}{doi:\nolinkurl{10.1145/3713081.3731747}}


\bibitem[Hua et~al\mbox{.}(2025)]%
        {hua2026malmodel}
\bibfield{author}{\bibinfo{person}{Jiayi Hua}, \bibinfo{person}{Kailong Wang},
  \bibinfo{person}{Meizhen Wang}, \bibinfo{person}{Guangdong Bai},
  \bibinfo{person}{Xiapu Luo}, {and} \bibinfo{person}{Haoyu Wang}.}
  \bibinfo{year}{2025}\natexlab{}.
\newblock \showarticletitle{MalModel: hiding malicious payload in mobile deep
  learning models with black-box backdoor attack}.
\newblock \bibinfo{journal}{\emph{Automated Software Engineering}}
  \bibinfo{volume}{33}, \bibinfo{number}{1} (\bibinfo{year}{2025}),
  \bibinfo{pages}{28}.
\newblock
\showISSN{1573-7535}
\href{https://doi.org/10.1007/s10515-025-00569-7}{doi:\nolinkurl{10.1007/s10515-025-00569-7}}


\bibitem[Huang et~al\mbox{.}(2022)]%
        {huang2022painpickle}
\bibfield{author}{\bibinfo{person}{Nan-Jung Huang}, \bibinfo{person}{Chih-Jen
  Huang}, {and} \bibinfo{person}{Shih-Kun Huang}.}
  \bibinfo{year}{2022}\natexlab{}.
\newblock \showarticletitle{Pain Pickle: Bypassing Python Restricted Unpickler
  for Automatic Exploit Generation}. In \bibinfo{booktitle}{\emph{2022 IEEE
  22nd International Conference on Software Quality, Reliability and Security
  (QRS)}}. \bibinfo{publisher}{IEEE}, \bibinfo{address}{Piscataway, NJ, USA},
  \bibinfo{pages}{1079--1090}.
\newblock
\href{https://doi.org/10.1109/QRS57517.2022.00111}{doi:\nolinkurl{10.1109/QRS57517.2022.00111}}


\bibitem[{Hugging Face}(2026)]%
        {transformerssecurity}
\bibfield{author}{\bibinfo{person}{{Hugging Face}}.}
  \bibinfo{year}{2026}\natexlab{}.
\newblock \bibinfo{booktitle}{\emph{Security Policy}}.
\newblock
\urldef\tempurl%
\url{https://github.com/huggingface/transformers/blob/main/SECURITY.md}
\showURL{%
Retrieved December 8, 2026 from \tempurl}


\bibitem[Imtiaz et~al\mbox{.}(2021)]%
        {imtiaz2021sca}
\bibfield{author}{\bibinfo{person}{Nasif Imtiaz}, \bibinfo{person}{Seaver
  Thorn}, {and} \bibinfo{person}{Laurie Williams}.}
  \bibinfo{year}{2021}\natexlab{}.
\newblock \showarticletitle{A comparative study of vulnerability reporting by
  software composition analysis tools}. In
  \bibinfo{booktitle}{\emph{Proceedings of the 15th ACM / IEEE International
  Symposium on Empirical Software Engineering and Measurement (ESEM)}} (Bari,
  Italy) \emph{(\bibinfo{series}{ESEM '21})}. \bibinfo{publisher}{Association
  for Computing Machinery}, \bibinfo{address}{New York, NY, USA}, Article
  \bibinfo{articleno}{5}, \bibinfo{numpages}{11}~pages.
\newblock
\showISBNx{9781450386654}
\href{https://doi.org/10.1145/3475716.3475769}{doi:\nolinkurl{10.1145/3475716.3475769}}


\bibitem[{International Organization for Standardization}(2018)]%
        {iso29147}
\bibfield{author}{\bibinfo{person}{{International Organization for
  Standardization}}.} \bibinfo{year}{2018}\natexlab{}.
\newblock \bibinfo{booktitle}{\emph{{ISO/IEC} 29147:2018 Information technology
  --- Security techniques --- Vulnerability disclosure}}.
\newblock
\urldef\tempurl%
\url{https://www.iso.org/standard/72311.html}
\showURL{%
Retrieved December 9, 2026 from \tempurl}


\bibitem[{JFrog}(2026)]%
        {jfrogadvsec}
\bibfield{author}{\bibinfo{person}{{JFrog}}.} \bibinfo{year}{2026}\natexlab{}.
\newblock \bibinfo{booktitle}{\emph{{JFrog} Advanced Security}}.
\newblock
\urldef\tempurl%
\url{https://jfrog.com/advanced-security/}
\showURL{%
Retrieved December 9, 2026 from \tempurl}


\bibitem[{JFrog Security Research}(2024)]%
        {jfrog2024malicious}
\bibfield{author}{\bibinfo{person}{{JFrog Security Research}}.}
  \bibinfo{year}{2024}\natexlab{}.
\newblock \bibinfo{booktitle}{\emph{Data Scientists Targeted by Malicious
  {Hugging Face} {ML} Models with Silent Backdoor}}.
\newblock
\urldef\tempurl%
\url{https://jfrog.com/blog/data-scientists-targeted-by-malicious-hugging-face-ml-models-with-silent-backdoor/}
\showURL{%
Retrieved November 29, 2026 from \tempurl}


\bibitem[Jiang et~al\mbox{.}(2023)]%
        {jiang2023reuse}
\bibfield{author}{\bibinfo{person}{Wenxin Jiang}, \bibinfo{person}{Nicholas
  Synovic}, \bibinfo{person}{Matt Hyatt}, \bibinfo{person}{Taylor~R.
  Schorlemmer}, \bibinfo{person}{Rohan Sethi}, \bibinfo{person}{Yung-Hsiang
  Lu}, \bibinfo{person}{George~K. Thiruvathukal}, {and}
  \bibinfo{person}{James~C. Davis}.} \bibinfo{year}{2023}\natexlab{}.
\newblock \showarticletitle{An Empirical Study of Pre-Trained Model Reuse in
  the Hugging Face Deep Learning Model Registry}. In
  \bibinfo{booktitle}{\emph{2023 IEEE/ACM 45th International Conference on
  Software Engineering (ICSE)}}. \bibinfo{publisher}{IEEE},
  \bibinfo{address}{Piscataway, NJ, USA}, \bibinfo{pages}{2463--2475}.
\newblock
\href{https://doi.org/10.1109/ICSE48619.2023.00206}{doi:\nolinkurl{10.1109/ICSE48619.2023.00206}}


\bibitem[Jiang et~al\mbox{.}(2022)]%
        {jiang2022artifacts}
\bibfield{author}{\bibinfo{person}{Wenxin Jiang}, \bibinfo{person}{Nicholas
  Synovic}, \bibinfo{person}{Rohan Sethi}, \bibinfo{person}{Aryan Indarapu},
  \bibinfo{person}{Matt Hyatt}, \bibinfo{person}{Taylor~R. Schorlemmer},
  \bibinfo{person}{George~K. Thiruvathukal}, {and} \bibinfo{person}{James~C.
  Davis}.} \bibinfo{year}{2022}\natexlab{}.
\newblock \showarticletitle{An Empirical Study of Artifacts and Security Risks
  in the Pre-trained Model Supply Chain}. In
  \bibinfo{booktitle}{\emph{Proceedings of the 2022 ACM Workshop on Software
  Supply Chain Offensive Research and Ecosystem Defenses}} (Los Angeles, CA,
  USA) \emph{(\bibinfo{series}{SCORED'22})}. \bibinfo{publisher}{Association
  for Computing Machinery}, \bibinfo{address}{New York, NY, USA},
  \bibinfo{pages}{105–114}.
\newblock
\showISBNx{9781450398855}
\href{https://doi.org/10.1145/3560835.3564547}{doi:\nolinkurl{10.1145/3560835.3564547}}


\bibitem[Kellas et~al\mbox{.}(2025)]%
        {kellas2025pickleball}
\bibfield{author}{\bibinfo{person}{Andreas~D. Kellas},
  \bibinfo{person}{Neophytos Christou}, \bibinfo{person}{Wenxin Jiang},
  \bibinfo{person}{Penghui Li}, \bibinfo{person}{Laurent Simon},
  \bibinfo{person}{Yaniv David}, \bibinfo{person}{Vasileios~P. Kemerlis},
  \bibinfo{person}{James~C. Davis}, {and} \bibinfo{person}{Junfeng Yang}.}
  \bibinfo{year}{2025}\natexlab{}.
\newblock \showarticletitle{{PickleBall}: Secure Deserialization of
  Pickle-based Machine Learning Models}. In
  \bibinfo{booktitle}{\emph{Proceedings of the 2025 ACM SIGSAC Conference on
  Computer and Communications Security}} \emph{(\bibinfo{series}{CCS '25})}.
  \bibinfo{publisher}{ACM}, \bibinfo{address}{New York, NY, USA},
  \bibinfo{pages}{3341--3355}.
\newblock
\href{https://doi.org/10.1145/3719027.3765037}{doi:\nolinkurl{10.1145/3719027.3765037}}


\bibitem[{Keras Team}(2026)]%
        {kerassecurity}
\bibfield{author}{\bibinfo{person}{{Keras Team}}.}
  \bibinfo{year}{2026}\natexlab{}.
\newblock \bibinfo{booktitle}{\emph{Security Policy}}.
\newblock
\urldef\tempurl%
\url{https://github.com/keras-team/keras/blob/master/SECURITY.md}
\showURL{%
Retrieved December 8, 2026 from \tempurl}


\bibitem[Ladisa et~al\mbox{.}(2023)]%
        {ladisa2023sok}
\bibfield{author}{\bibinfo{person}{Piergiorgio Ladisa}, \bibinfo{person}{Henrik
  Plate}, \bibinfo{person}{Matias Martinez}, {and} \bibinfo{person}{Olivier
  Barais}.} \bibinfo{year}{2023}\natexlab{}.
\newblock \showarticletitle{{SoK}: Taxonomy of Attacks on Open-Source Software
  Supply Chains}. In \bibinfo{booktitle}{\emph{2023 IEEE Symposium on Security
  and Privacy (SP)}}. \bibinfo{publisher}{IEEE}, \bibinfo{address}{Piscataway,
  NJ, USA}, \bibinfo{pages}{1509--1526}.
\newblock
\href{https://doi.org/10.1109/SP46215.2023.10179304}{doi:\nolinkurl{10.1109/SP46215.2023.10179304}}


\bibitem[Lai et~al\mbox{.}(2025)]%
        {lai2025dlweaknesses}
\bibfield{author}{\bibinfo{person}{Zhongzheng Lai}, \bibinfo{person}{Huaming
  Chen}, \bibinfo{person}{Ruoxi Sun}, \bibinfo{person}{Yu Zhang},
  \bibinfo{person}{Minhui Xue}, {and} \bibinfo{person}{Dong Yuan}.}
  \bibinfo{year}{2025}\natexlab{}.
\newblock \showarticletitle{On Security Weaknesses and Vulnerabilities in Deep
  Learning Systems}.
\newblock \bibinfo{journal}{\emph{IEEE Transactions on Dependable and Secure
  Computing}} \bibinfo{volume}{22}, \bibinfo{number}{3} (\bibinfo{year}{2025}),
  \bibinfo{pages}{2243--2257}.
\newblock
\href{https://doi.org/10.1109/TDSC.2024.3482707}{doi:\nolinkurl{10.1109/TDSC.2024.3482707}}


\bibitem[Lehmann et~al\mbox{.}(2023)]%
        {lehmann2023tough}
\bibfield{author}{\bibinfo{person}{Daniel Lehmann}, \bibinfo{person}{Michelle
  Thalakottur}, \bibinfo{person}{Frank Tip}, {and} \bibinfo{person}{Michael
  Pradel}.} \bibinfo{year}{2023}\natexlab{}.
\newblock \showarticletitle{That’s a Tough Call: Studying the Challenges of
  Call Graph Construction for WebAssembly}. In
  \bibinfo{booktitle}{\emph{Proceedings of the 32nd ACM SIGSOFT International
  Symposium on Software Testing and Analysis}} (Seattle, WA, USA)
  \emph{(\bibinfo{series}{ISSTA 2023})}. \bibinfo{publisher}{Association for
  Computing Machinery}, \bibinfo{address}{New York, NY, USA},
  \bibinfo{pages}{892–903}.
\newblock
\showISBNx{9798400702211}
\href{https://doi.org/10.1145/3597926.3598104}{doi:\nolinkurl{10.1145/3597926.3598104}}


\bibitem[Liu et~al\mbox{.}(2024)]%
        {liu2024llmsmith}
\bibfield{author}{\bibinfo{person}{Tong Liu}, \bibinfo{person}{Zizhuang Deng},
  \bibinfo{person}{Guozhu Meng}, \bibinfo{person}{Yuekang Li}, {and}
  \bibinfo{person}{Kai Chen}.} \bibinfo{year}{2024}\natexlab{}.
\newblock \showarticletitle{Demystifying RCE Vulnerabilities in LLM-Integrated
  Apps}. In \bibinfo{booktitle}{\emph{Proceedings of the 2024 on ACM SIGSAC
  Conference on Computer and Communications Security}} (Salt Lake City, UT,
  USA) \emph{(\bibinfo{series}{CCS '24})}. \bibinfo{publisher}{Association for
  Computing Machinery}, \bibinfo{address}{New York, NY, USA},
  \bibinfo{pages}{1716–1730}.
\newblock
\showISBNx{9798400706363}
\href{https://doi.org/10.1145/3658644.3690338}{doi:\nolinkurl{10.1145/3658644.3690338}}


\bibitem[Liu et~al\mbox{.}(2026)]%
        {liu2026hideseek}
\bibfield{author}{\bibinfo{person}{Tong Liu}, \bibinfo{person}{Guozhu Meng},
  \bibinfo{person}{Peng Zhou}, \bibinfo{person}{Zizhuang Deng},
  \bibinfo{person}{Shuaiyin Yao}, {and} \bibinfo{person}{Kai Chen}.}
  \bibinfo{year}{2026}\natexlab{}.
\newblock \showarticletitle{The Art of Hide and Seek: Making {Pickle-Based}
  Model Supply Chain Poisoning Stealthy Again}. In
  \bibinfo{booktitle}{\emph{35th USENIX Security Symposium (USENIX Security
  26)}}. \bibinfo{publisher}{USENIX Association}, \bibinfo{address}{Baltimore,
  MD}, \bibinfo{pages}{161--180}.
\newblock
\showISBNx{978-1-939133-58-8}
\urldef\tempurl%
\url{https://www.usenix.org/conference/usenixsecurity26/presentation/liu-tong}
\showURL{%
\tempurl}


\bibitem[Livshits et~al\mbox{.}(2015)]%
        {livshits2015soundiness}
\bibfield{author}{\bibinfo{person}{Benjamin Livshits}, \bibinfo{person}{Manu
  Sridharan}, \bibinfo{person}{Yannis Smaragdakis}, \bibinfo{person}{Ond{\v
  r}ej Lhot{\'a}k}, \bibinfo{person}{J.~Nelson Amaral},
  \bibinfo{person}{Bor-Yuh~Evan Chang}, \bibinfo{person}{Samuel~Z. Guyer},
  \bibinfo{person}{Uday~P. Khedker}, \bibinfo{person}{Anders M{\o}ller}, {and}
  \bibinfo{person}{Dimitrios Vardoulakis}.} \bibinfo{year}{2015}\natexlab{}.
\newblock \showarticletitle{In defense of soundiness: a manifesto}.
\newblock \bibinfo{journal}{\emph{Commun. ACM}} \bibinfo{volume}{58},
  \bibinfo{number}{2} (\bibinfo{date}{Jan.} \bibinfo{year}{2015}),
  \bibinfo{pages}{44–46}.
\newblock
\showISSN{0001-0782}
\href{https://doi.org/10.1145/2644805}{doi:\nolinkurl{10.1145/2644805}}


\bibitem[Maitre(2022)]%
        {picklescan}
\bibfield{author}{\bibinfo{person}{Matthieu Maitre}.}
  \bibinfo{year}{2022}\natexlab{}.
\newblock \bibinfo{booktitle}{\emph{{PickleScan}: Security scanner detecting
  Python Pickle files performing suspicious actions}}.
\newblock
\urldef\tempurl%
\url{https://github.com/mmaitre314/picklescan}
\showURL{%
Retrieved November 30, 2026 from \tempurl}


\bibitem[Maugeri et~al\mbox{.}(2026)]%
        {maugeri2025aicve}
\bibfield{author}{\bibinfo{person}{Marcello Maugeri},
  \bibinfo{person}{Gianpietro Castiglione}, \bibinfo{person}{Mario Raciti},
  {and} \bibinfo{person}{Giampaolo Bella}.} \bibinfo{year}{2026}\natexlab{}.
\newblock \showarticletitle{AI-related Vulnerabilities within CVEs: Are We
  Ready Yet? A Study of Vulnerability Disclosure in AI Products}. In
  \bibinfo{booktitle}{\emph{Proceedings of the 18th ACM Workshop on Artificial
  Intelligence and Security}} (Taipei, Taiwan) \emph{(\bibinfo{series}{AISec
  '25})}. \bibinfo{publisher}{Association for Computing Machinery},
  \bibinfo{address}{New York, NY, USA}, \bibinfo{pages}{89–99}.
\newblock
\showISBNx{9798400718953}
\href{https://doi.org/10.1145/3733799.3762969}{doi:\nolinkurl{10.1145/3733799.3762969}}


\bibitem[Mazeika et~al\mbox{.}(2024)]%
        {mazeika2024harmbench}
\bibfield{author}{\bibinfo{person}{Mantas Mazeika}, \bibinfo{person}{Long
  Phan}, \bibinfo{person}{Xuwang Yin}, \bibinfo{person}{Andy Zou},
  \bibinfo{person}{Zifan Wang}, \bibinfo{person}{Norman Mu},
  \bibinfo{person}{Elham Sakhaee}, \bibinfo{person}{Nathaniel Li},
  \bibinfo{person}{Steven Basart}, \bibinfo{person}{Bo Li},
  \bibinfo{person}{David Forsyth}, {and} \bibinfo{person}{Dan Hendrycks}.}
  \bibinfo{year}{2024}\natexlab{}.
\newblock \showarticletitle{{HarmBench}: A Standardized Evaluation Framework
  for Automated Red Teaming and Robust Refusal}. In
  \bibinfo{booktitle}{\emph{Proceedings of the 41st International Conference on
  Machine Learning (ICML)}} \emph{(\bibinfo{series}{Proceedings of Machine
  Learning Research}, Vol.~\bibinfo{volume}{235})}. \bibinfo{publisher}{PMLR},
  \bibinfo{address}{Vienna, Austria}, \bibinfo{pages}{35181--35224}.
\newblock


\bibitem[Meiklejohn et~al\mbox{.}(2025)]%
        {meiklejohn2025supply}
\bibfield{author}{\bibinfo{person}{Sarah Meiklejohn}, \bibinfo{person}{Hayden
  Blauzvern}, \bibinfo{person}{Mihai Maruseac}, \bibinfo{person}{Spencer
  Schrock}, \bibinfo{person}{Laurent Simon}, {and} \bibinfo{person}{Ilia
  Shumailov}.} \bibinfo{year}{2025}\natexlab{}.
\newblock \showarticletitle{Position: machine learning models have a supply
  chain problem}. In \bibinfo{booktitle}{\emph{Proceedings of the 42nd
  International Conference on Machine Learning}} (Vancouver, Canada)
  \emph{(\bibinfo{series}{ICML'25})}. \bibinfo{publisher}{JMLR.org}, Article
  \bibinfo{articleno}{3295}, \bibinfo{numpages}{12}~pages.
\newblock


\bibitem[{Meta}(2020)]%
        {pysa}
\bibfield{author}{\bibinfo{person}{{Meta}}.} \bibinfo{year}{2020}\natexlab{}.
\newblock \bibinfo{booktitle}{\emph{Pysa: Python static analyzer for security,
  part of the {Pyre} type checker}}.
\newblock
\urldef\tempurl%
\url{https://github.com/facebook/pyre-check}
\showURL{%
Retrieved December 9, 2026 from \tempurl}


\bibitem[{Microsoft}(2019)]%
        {presidio}
\bibfield{author}{\bibinfo{person}{{Microsoft}}.}
  \bibinfo{year}{2019}\natexlab{}.
\newblock \bibinfo{booktitle}{\emph{Presidio: Data protection and
  de-identification {SDK}}}.
\newblock
\urldef\tempurl%
\url{https://github.com/microsoft/presidio}
\showURL{%
Retrieved December 9, 2026 from \tempurl}


\bibitem[Nabeel and Starov(2025)]%
        {nabeel2025deepdive}
\bibfield{author}{\bibinfo{person}{Mohamed Nabeel} {and}
  \bibinfo{person}{Oleksii Starov}.} \bibinfo{year}{2025}\natexlab{}.
\newblock \showarticletitle{Deep Dive into the Abuse of {DL} {APIs} to Create
  Malicious {AI} Models and How to Detect Them}. In
  \bibinfo{booktitle}{\emph{Virus Bulletin International Conference (VB2025)}}.
  \bibinfo{publisher}{Virus Bulletin}, \bibinfo{address}{Berlin, Germany},
  \bibinfo{numpages}{9}~pages.
\newblock
\href{https://doi.org/10.48550/arXiv.2601.04553}{doi:\nolinkurl{10.48550/arXiv.2601.04553}}


\bibitem[Nabeel and Starov(2026)]%
        {casey2024exploit}
\bibfield{author}{\bibinfo{person}{Mohamed Nabeel} {and}
  \bibinfo{person}{Oleksii Starov}.} \bibinfo{year}{2026}\natexlab{}.
\newblock \bibinfo{booktitle}{\emph{Deep Dive into the Abuse of DL APIs To
  Create Malicious AI Models and How to Detect Them}}.
\newblock
\showeprint[arxiv]{2601.04553}~[cs.CR]
\href{https://doi.org/10.48550/arXiv.2601.04553}{doi:\nolinkurl{10.48550/arXiv.2601.04553}}


\bibitem[Nguyen et~al\mbox{.}(2026a)]%
        {nguyen2026securing}
\bibfield{author}{\bibinfo{person}{The~Anh Nguyen}, \bibinfo{person}{Triet
  Huynh~Minh Le}, {and} \bibinfo{person}{M.~Ali Babar}.}
  \bibinfo{year}{2026}\natexlab{a}.
\newblock \showarticletitle{Securing the AI Supply Chain: What Can We Learn
  From Developer-Reported Security Issues and Solutions of AI Projects?}. In
  \bibinfo{booktitle}{\emph{Proceedings of the 2026 IEEE/ACM 48th International
  Conference on Software Engineering}} (Rio de Janeiro, Brazil)
  \emph{(\bibinfo{series}{ICSE '26})}. \bibinfo{publisher}{Association for
  Computing Machinery}, \bibinfo{address}{New York, NY, USA},
  \bibinfo{pages}{1893–1905}.
\newblock
\showISBNx{9798400720253}
\href{https://doi.org/10.1145/3744916.3787796}{doi:\nolinkurl{10.1145/3744916.3787796}}


\bibitem[Nguyen et~al\mbox{.}(2026b)]%
        {nguyen2026vulnerable}
\bibfield{author}{\bibinfo{person}{The~Anh Nguyen}, \bibinfo{person}{Triet
  Huynh~Minh Le}, {and} \bibinfo{person}{M.~Ali Babar}.}
  \bibinfo{year}{2026}\natexlab{b}.
\newblock \bibinfo{booktitle}{\emph{Vulnerable Models in the AI Supply Chain:
  An Empirical Study of Adoption, Propagation, and Usage Patterns}}.
\newblock
\showeprint[arxiv]{2610.12893}~[cs.CR]
\href{https://doi.org/10.48550/arXiv.2610.12893}{doi:\nolinkurl{10.48550/arXiv.2610.12893}}


\bibitem[{NIST}(2026)]%
        {nvd}
\bibfield{author}{\bibinfo{person}{{NIST}}.} \bibinfo{year}{2026}\natexlab{}.
\newblock \bibinfo{booktitle}{\emph{National Vulnerability Database}}.
\newblock
\urldef\tempurl%
\url{https://nvd.nist.gov}
\showURL{%
Retrieved December 12, 2026 from \tempurl}


\bibitem[Pashchenko et~al\mbox{.}(2018)]%
        {pashchenko2018vulnerable}
\bibfield{author}{\bibinfo{person}{Ivan Pashchenko}, \bibinfo{person}{Henrik
  Plate}, \bibinfo{person}{Serena~Elisa Ponta}, \bibinfo{person}{Antonino
  Sabetta}, {and} \bibinfo{person}{Fabio Massacci}.}
  \bibinfo{year}{2018}\natexlab{}.
\newblock \showarticletitle{Vulnerable open source dependencies: counting those
  that matter}. In \bibinfo{booktitle}{\emph{Proceedings of the 12th ACM/IEEE
  International Symposium on Empirical Software Engineering and Measurement}}
  (Oulu, Finland) \emph{(\bibinfo{series}{ESEM '18})}.
  \bibinfo{publisher}{Association for Computing Machinery},
  \bibinfo{address}{New York, NY, USA}, Article \bibinfo{articleno}{42},
  \bibinfo{numpages}{10}~pages.
\newblock
\showISBNx{9781450358231}
\href{https://doi.org/10.1145/3239235.3268920}{doi:\nolinkurl{10.1145/3239235.3268920}}


\bibitem[Ponta et~al\mbox{.}(2018)]%
        {ponta2018beyond}
\bibfield{author}{\bibinfo{person}{Serena~Elisa Ponta}, \bibinfo{person}{Henrik
  Plate}, {and} \bibinfo{person}{Antonino Sabetta}.}
  \bibinfo{year}{2018}\natexlab{}.
\newblock \showarticletitle{Beyond Metadata: Code-Centric and Usage-Based
  Analysis of Known Vulnerabilities in Open-Source Software}. In
  \bibinfo{booktitle}{\emph{2018 IEEE International Conference on Software
  Maintenance and Evolution (ICSME)}}. \bibinfo{publisher}{IEEE},
  \bibinfo{address}{Piscataway, NJ, USA}, \bibinfo{pages}{449--460}.
\newblock
\href{https://doi.org/10.1109/ICSME.2018.00054}{doi:\nolinkurl{10.1109/ICSME.2018.00054}}


\bibitem[{Promptfoo}(2025)]%
        {modelaudit}
\bibfield{author}{\bibinfo{person}{{Promptfoo}}.}
  \bibinfo{year}{2025}\natexlab{}.
\newblock \bibinfo{booktitle}{\emph{{ModelAudit}: Static security scanner for
  machine learning models}}.
\newblock
\urldef\tempurl%
\url{https://github.com/promptfoo/modelaudit}
\showURL{%
Retrieved December 9, 2026 from \tempurl}


\bibitem[{Protect AI}(2023)]%
        {modelscan}
\bibfield{author}{\bibinfo{person}{{Protect AI}}.}
  \bibinfo{year}{2023}\natexlab{}.
\newblock \bibinfo{booktitle}{\emph{{ModelScan}: Protection against model
  serialization attacks}}.
\newblock
\urldef\tempurl%
\url{https://github.com/protectai/modelscan}
\showURL{%
Retrieved December 9, 2026 from \tempurl}


\bibitem[{Protect AI}(2026)]%
        {huntr}
\bibfield{author}{\bibinfo{person}{{Protect AI}}.}
  \bibinfo{year}{2026}\natexlab{}.
\newblock \bibinfo{booktitle}{\emph{huntr: The world's first bug bounty
  platform for {AI/ML}}}.
\newblock
\urldef\tempurl%
\url{https://huntr.com}
\showURL{%
Retrieved December 12, 2026 from \tempurl}


\bibitem[{PyCQA}(2018)]%
        {bandit}
\bibfield{author}{\bibinfo{person}{{PyCQA}}.} \bibinfo{year}{2018}\natexlab{}.
\newblock \bibinfo{booktitle}{\emph{Bandit: A tool designed to find common
  security issues in {Python} code}}.
\newblock
\urldef\tempurl%
\url{https://github.com/PyCQA/bandit}
\showURL{%
Retrieved November 30, 2026 from \tempurl}


\bibitem[{Python Software Foundation}(2026)]%
        {pythonpickle}
\bibfield{author}{\bibinfo{person}{{Python Software Foundation}}.}
  \bibinfo{year}{2026}\natexlab{}.
\newblock \bibinfo{booktitle}{\emph{pickle --- {Python} object serialization}}.
\newblock
\urldef\tempurl%
\url{https://docs.python.org/3/library/pickle.html}
\showURL{%
Retrieved December 8, 2026 from \tempurl}


\bibitem[{PyTorch}(2026)]%
        {pytorchsecurity}
\bibfield{author}{\bibinfo{person}{{PyTorch}}.}
  \bibinfo{year}{2026}\natexlab{}.
\newblock \bibinfo{booktitle}{\emph{Security Policy}}.
\newblock
\urldef\tempurl%
\url{https://github.com/pytorch/pytorch/blob/main/SECURITY.md}
\showURL{%
Retrieved December 8, 2026 from \tempurl}


\bibitem[Rasheed and Dietrich(2021)]%
        {rasheed2020hybrid}
\bibfield{author}{\bibinfo{person}{Shawn Rasheed} {and} \bibinfo{person}{Jens
  Dietrich}.} \bibinfo{year}{2021}\natexlab{}.
\newblock \showarticletitle{A hybrid analysis to detect Java serialisation
  vulnerabilities}. In \bibinfo{booktitle}{\emph{Proceedings of the 35th
  IEEE/ACM International Conference on Automated Software Engineering}}
  (Virtual Event, Australia) \emph{(\bibinfo{series}{ASE '20})}.
  \bibinfo{publisher}{Association for Computing Machinery},
  \bibinfo{address}{New York, NY, USA}, \bibinfo{pages}{1209–1213}.
\newblock
\showISBNx{9781450367684}
\href{https://doi.org/10.1145/3324884.3418931}{doi:\nolinkurl{10.1145/3324884.3418931}}


\bibitem[Sadowski et~al\mbox{.}(2018)]%
        {sadowski2018lessons}
\bibfield{author}{\bibinfo{person}{Caitlin Sadowski}, \bibinfo{person}{Edward
  Aftandilian}, \bibinfo{person}{Alex Eagle}, \bibinfo{person}{Liam
  Miller-Cushon}, {and} \bibinfo{person}{Ciera Jaspan}.}
  \bibinfo{year}{2018}\natexlab{}.
\newblock \showarticletitle{Lessons from building static analysis tools at
  Google}.
\newblock \bibinfo{journal}{\emph{Commun. ACM}} \bibinfo{volume}{61},
  \bibinfo{number}{4} (\bibinfo{date}{March} \bibinfo{year}{2018}),
  \bibinfo{pages}{58–66}.
\newblock
\showISSN{0001-0782}
\href{https://doi.org/10.1145/3188720}{doi:\nolinkurl{10.1145/3188720}}


\bibitem[Santos(2026)]%
        {santos2026cyberai}
\bibfield{author}{\bibinfo{person}{Joanna C.~S. Santos}.}
  \bibinfo{year}{2026}\natexlab{}.
\newblock \showarticletitle{Cyber-{AI} Supply Chain Vulnerabilities}.
\newblock In \bibinfo{booktitle}{\emph{AI for Cybersecurity: Research and
  Practice}}. \bibinfo{publisher}{Wiley}, \bibinfo{address}{Hoboken, NJ, USA},
  \bibinfo{pages}{451--470}.
\newblock
\href{https://doi.org/10.1002/9781394293773.ch16}{doi:\nolinkurl{10.1002/9781394293773.ch16}}


\bibitem[{Semgrep, Inc.}(2020)]%
        {semgrep}
\bibfield{author}{\bibinfo{person}{{Semgrep, Inc.}}}
  \bibinfo{year}{2020}\natexlab{}.
\newblock \bibinfo{booktitle}{\emph{Semgrep: Lightweight static analysis for
  many languages}}.
\newblock
\urldef\tempurl%
\url{https://github.com/semgrep/semgrep}
\showURL{%
Retrieved November 30, 2026 from \tempurl}


\bibitem[Siddiq et~al\mbox{.}(2026a)]%
        {siddiq2026execution}
\bibfield{author}{\bibinfo{person}{Mohammed~Latif Siddiq},
  \bibinfo{person}{Prince~Noah Johnson}, {and} \bibinfo{person}{Joanna C.~S.
  Santos}.} \bibinfo{year}{2026}\natexlab{a}.
\newblock \showarticletitle{Execution-as-Configuration: Security Smells in
  Model Configuration Artifacts}. In \bibinfo{booktitle}{\emph{Proceedings of
  the 41st IEEE/ACM International Conference on Automated Software
  Engineering}} (Munich, Germany) \emph{(\bibinfo{series}{ASE '26})}.
  \bibinfo{publisher}{Association for Computing Machinery},
  \bibinfo{address}{New York, NY, USA}, \bibinfo{pages}{2203–2215}.
\newblock
\showISBNx{9798400728822}
\href{https://doi.org/10.1145/3832783.3837470}{doi:\nolinkurl{10.1145/3832783.3837470}}


\bibitem[Siddiq et~al\mbox{.}(2026b)]%
        {siddiq2026rce}
\bibfield{author}{\bibinfo{person}{Mohammed~Latif Siddiq},
  \bibinfo{person}{Tanzim~Hossain Romel}, \bibinfo{person}{Natalie Sekerak},
  \bibinfo{person}{Beatrice Casey}, {and} \bibinfo{person}{Joanna C.~S.
  Santos}.} \bibinfo{year}{2026}\natexlab{b}.
\newblock \bibinfo{booktitle}{\emph{An Empirical Study on Remote Code Execution
  in Machine Learning Model Hosting Ecosystems}}.
\newblock
\showeprint[arxiv]{2601.14163}~[cs.SE]
\href{https://doi.org/10.48550/arXiv.2601.14163}{doi:\nolinkurl{10.48550/arXiv.2601.14163}}


\bibitem[{Snyk}(2026)]%
        {snykagentscan}
\bibfield{author}{\bibinfo{person}{{Snyk}}.} \bibinfo{year}{2026}\natexlab{}.
\newblock \bibinfo{booktitle}{\emph{Snyk agent-scan}}.
\newblock
\urldef\tempurl%
\url{https://github.com/snyk/agent-scan}
\showURL{%
Retrieved December 9, 2026 from \tempurl}


\bibitem[Sood and Zeadally(2025)]%
        {sood2025malicious}
\bibfield{author}{\bibinfo{person}{Aditya~K. Sood} {and}
  \bibinfo{person}{Sherali Zeadally}.} \bibinfo{year}{2025}\natexlab{}.
\newblock \showarticletitle{Malicious AI Models Undermine Software Supply-Chain
  Security}.
\newblock \bibinfo{journal}{\emph{Commun. ACM}} \bibinfo{volume}{68},
  \bibinfo{number}{6} (\bibinfo{date}{June} \bibinfo{year}{2025}),
  \bibinfo{pages}{62–71}.
\newblock
\showISSN{0001-0782}
\href{https://doi.org/10.1145/3704724}{doi:\nolinkurl{10.1145/3704724}}


\bibitem[Sui et~al\mbox{.}(2020)]%
        {sui2020recall}
\bibfield{author}{\bibinfo{person}{Li Sui}, \bibinfo{person}{Jens Dietrich},
  \bibinfo{person}{Amjed Tahir}, {and} \bibinfo{person}{George Fourtounis}.}
  \bibinfo{year}{2020}\natexlab{}.
\newblock \showarticletitle{On the recall of static call graph construction in
  practice}. In \bibinfo{booktitle}{\emph{Proceedings of the ACM/IEEE 42nd
  International Conference on Software Engineering}} (Seoul, South Korea)
  \emph{(\bibinfo{series}{ICSE '20})}. \bibinfo{publisher}{Association for
  Computing Machinery}, \bibinfo{address}{New York, NY, USA},
  \bibinfo{pages}{1049–1060}.
\newblock
\showISBNx{9781450371216}
\href{https://doi.org/10.1145/3377811.3380441}{doi:\nolinkurl{10.1145/3377811.3380441}}


\bibitem[{Tencent}(2025)]%
        {aiinfraguard}
\bibfield{author}{\bibinfo{person}{{Tencent}}.}
  \bibinfo{year}{2025}\natexlab{}.
\newblock \bibinfo{booktitle}{\emph{{AI-Infra-Guard}: {AI} infrastructure
  security assessment tool}}.
\newblock
\urldef\tempurl%
\url{https://github.com/Tencent/AI-Infra-Guard}
\showURL{%
Retrieved December 9, 2026 from \tempurl}


\bibitem[{Trail of Bits}(2021a)]%
        {fickling}
\bibfield{author}{\bibinfo{person}{{Trail of Bits}}.}
  \bibinfo{year}{2021}\natexlab{a}.
\newblock \bibinfo{booktitle}{\emph{Fickling: A Python pickling decompiler and
  static analyzer}}.
\newblock
\urldef\tempurl%
\url{https://github.com/trailofbits/fickling}
\showURL{%
Retrieved November 30, 2026 from \tempurl}


\bibitem[{Trail of Bits}(2021b)]%
        {tobsemgrep}
\bibfield{author}{\bibinfo{person}{{Trail of Bits}}.}
  \bibinfo{year}{2021}\natexlab{b}.
\newblock \bibinfo{booktitle}{\emph{Semgrep rules developed by {Trail of
  Bits}}}.
\newblock
\urldef\tempurl%
\url{https://github.com/trailofbits/semgrep-rules}
\showURL{%
Retrieved December 9, 2026 from \tempurl}


\bibitem[Tum(2023)]%
        {tum2023risk}
\bibfield{author}{\bibinfo{person}{Alexander~S. Tum}.}
  \bibinfo{year}{2023}\natexlab{}.
\newblock \emph{\bibinfo{title}{A Risk Analysis of Software Dependencies for
  the {AI/ML} Supply Chain}}.
\newblock \bibinfo{thesistype}{Master's\ thesis}. \bibinfo{school}{Naval
  Postgraduate School}, \bibinfo{address}{Monterey, CA, USA}.
\newblock


\bibitem[{VirusTotal}(2026)]%
        {virustotal}
\bibfield{author}{\bibinfo{person}{{VirusTotal}}.}
  \bibinfo{year}{2026}\natexlab{}.
\newblock \bibinfo{booktitle}{\emph{{VirusTotal}}}.
\newblock
\urldef\tempurl%
\url{https://www.virustotal.com}
\showURL{%
Retrieved December 9, 2026 from \tempurl}


\bibitem[Vu et~al\mbox{.}(2023)]%
        {vu2023badsnakes}
\bibfield{author}{\bibinfo{person}{Duc-Ly Vu}, \bibinfo{person}{Zachary
  Newman}, {and} \bibinfo{person}{John~Speed Meyers}.}
  \bibinfo{year}{2023}\natexlab{}.
\newblock \showarticletitle{Bad Snakes: Understanding and Improving Python
  Package Index Malware Scanning}. In \bibinfo{booktitle}{\emph{2023 IEEE/ACM
  45th International Conference on Software Engineering (ICSE)}}.
  \bibinfo{publisher}{IEEE}, \bibinfo{address}{Piscataway, NJ, USA},
  \bibinfo{pages}{499--511}.
\newblock
\href{https://doi.org/10.1109/ICSE48619.2023.00052}{doi:\nolinkurl{10.1109/ICSE48619.2023.00052}}


\bibitem[Zhang et~al\mbox{.}(2025)]%
        {zhang2025cerebro}
\bibfield{author}{\bibinfo{person}{Junan Zhang}, \bibinfo{person}{Kaifeng
  Huang}, \bibinfo{person}{Yiheng Huang}, \bibinfo{person}{Bihuan Chen},
  \bibinfo{person}{Ruisi Wang}, \bibinfo{person}{Chong Wang}, {and}
  \bibinfo{person}{Xin Peng}.} \bibinfo{year}{2025}\natexlab{}.
\newblock \showarticletitle{Killing Two Birds with One Stone: Malicious Package
  Detection in NPM and PyPI using a Single Model of Malicious Behavior
  Sequence}.
\newblock \bibinfo{journal}{\emph{ACM Trans. Softw. Eng. Methodol.}}
  \bibinfo{volume}{34}, \bibinfo{number}{4}, Article \bibinfo{articleno}{104}
  (\bibinfo{date}{April} \bibinfo{year}{2025}), \bibinfo{numpages}{28}~pages.
\newblock
\showISSN{1049-331X}
\href{https://doi.org/10.1145/3705304}{doi:\nolinkurl{10.1145/3705304}}


\bibitem[Zhao et~al\mbox{.}(2024)]%
        {zhao2024modelsarecodes}
\bibfield{author}{\bibinfo{person}{Jian Zhao}, \bibinfo{person}{Shenao Wang},
  \bibinfo{person}{Yanjie Zhao}, \bibinfo{person}{Xinyi Hou},
  \bibinfo{person}{Kailong Wang}, \bibinfo{person}{Peiming Gao},
  \bibinfo{person}{Yuanchao Zhang}, \bibinfo{person}{Chen Wei}, {and}
  \bibinfo{person}{Haoyu Wang}.} \bibinfo{year}{2024}\natexlab{}.
\newblock \showarticletitle{Models Are Codes: Towards Measuring Malicious Code
  Poisoning Attacks on Pre-trained Model Hubs}. In
  \bibinfo{booktitle}{\emph{Proceedings of the 39th IEEE/ACM International
  Conference on Automated Software Engineering}} (Sacramento, CA, USA)
  \emph{(\bibinfo{series}{ASE '24})}. \bibinfo{publisher}{Association for
  Computing Machinery}, \bibinfo{address}{New York, NY, USA},
  \bibinfo{pages}{2087–2098}.
\newblock
\showISBNx{9798400712487}
\href{https://doi.org/10.1145/3691620.3695271}{doi:\nolinkurl{10.1145/3691620.3695271}}


\bibitem[Zhu et~al\mbox{.}(2025)]%
        {zhu2025tensorabuse}
\bibfield{author}{\bibinfo{person}{Ruofan Zhu}, \bibinfo{person}{Ganhao Chen},
  \bibinfo{person}{Wenbo Shen}, \bibinfo{person}{Xiaofei Xie}, {and}
  \bibinfo{person}{Rui Chang}.} \bibinfo{year}{2025}\natexlab{}.
\newblock \showarticletitle{My Model is Malware to You: Transforming {AI}
  Models into Malware by Abusing {TensorFlow} {APIs}}. In
  \bibinfo{booktitle}{\emph{2025 IEEE Symposium on Security and Privacy (SP)}}.
  \bibinfo{publisher}{IEEE}, \bibinfo{address}{Piscataway, NJ, USA},
  \bibinfo{pages}{486--503}.
\newblock
\href{https://doi.org/10.1109/SP61157.2025.00012}{doi:\nolinkurl{10.1109/SP61157.2025.00012}}


\end{thebibliography}

\clearpage
\appendix

\section{Open Science}
\label{app:open-science}
Our artifact, with every PoE, PoNE and test oracle, is available at
\url{https://anonymous.4open.science/r/Security-tools-analysis-artifacts-B960/}.

\section{Ethical Considerations}
\label{app:ethics}
All 96 CVEs are publicly disclosed, and each PoE builds on a public proof of concept.
The study searches for no new vulnerabilities.
Every payload has a harmless, observable effect, such as creating a sentinel file.
All exploits and scans run locally in isolated environments,
a local mock server stands in for any model hub, and no malicious artifact leaves our machines.
The crawl of Hugging Face Spaces analyzed only dependency manifests and SBOMs,
and the paper reports these results in aggregate without naming any Space or user.
The study collects no personal data.

\section{Tool Inputs and Commands}
\label{app:tool-api}

Table~\ref{tab:tool-api} lists, for each tool, the inputs it reads from a PoE or PoNE
and the core command or API that the pipeline runs (Section~\ref{sec:rq:protocol}).
For the 6 PoEs that target the Ollama Go server, Semgrep and CodeQL also scan the Go source of the server
at the revision its binary was built from (Section~\ref{sec:threats}), with their built-in Go rules and queries.
CodeQL analyzes this source in a separate Go database, so no data flow connects it to the Python application.

\begin{table*}[b]
\centering
\small
\caption{Inputs and core command or API of each tool. The inputs follow the components of Table~\ref{tab:tools}.}
\label{tab:tool-api}
\begin{tabular}{lll}
\toprule
Tool & Input & Core command or API \\
\midrule
picklescan & model & \texttt{picklescan -{}-path <dir>} \\
modelscan & model & \texttt{modelscan -p <dir> -r json} \\
ModelAudit & model & \texttt{modelaudit scan -{}-strict <dir>} \\
Fickling (static) & model & \texttt{fickling -{}-check-safety -{}-json-output <file>} \\
Fickling (runtime) & application + model & \texttt{fickling.always\_check\_safety()}, \texttt{fickling.activate\_safe\_ml\_environment()} \\
ToB Semgrep & application, package & \texttt{semgrep scan -{}-config trailofbits/python} \\
ToB Semgrep (Go) & Go source & \texttt{semgrep scan -{}-config trailofbits/go} \\
CodeQL & application + package & \texttt{codeql database analyze python-security-extended.qls -{}-threat-model local} \\
CodeQL (Go) & Go source & \texttt{codeql database analyze go-security-extended.qls} \\
Pysa & application + package & \texttt{pyre analyze -{}-limit-entrypoints} \\
GuardDog & all inputs & \texttt{guarddog pypi scan <dir>}, \texttt{guarddog pypi verify requirements.txt} \\
mcp-scanner & requirements & \texttt{mcp-scanner vulnerable-package} (OSV, PyPI) \\
Trivy & package & \texttt{trivy rootfs -{}-scanners vuln -{}-offline-scan} \\
AI-Infra-Guard & served application & \texttt{aig-infra-scan -t http://127.0.0.1:<port>} \\
Presidio & all inputs & \texttt{AnalyzerEngine().analyze(text, language="en")} \\
\bottomrule
\end{tabular}
\end{table*}

\section{Formats by Vulnerable Package}
\label{app:format-package}

Table~\ref{tab:format-package} lists, for each carrier format (Section~\ref{sec:rq:dataset}),
the vulnerable packages that load it and the CVEs reproduced for each pair.
The 99 PoEs form 49 format--package pairs over 13 formats and 40 packages.
Several packages appear under more than one format,
because the same library loads different carriers.
For example, mlflow loads Pickle, Keras and YAML artifacts,
and transformers loads Pickle, JSON, YAML and PyTorch artifacts.

\begin{table*}[tp]
  \caption{Vulnerable packages per carrier format, with the CVEs reproduced for each pair.
  ($\times$2): the CVE is reproduced as two PoEs.}
  \label{tab:format-package}
  \footnotesize
  \begin{tabular}{llrp{0.62\textwidth}}
    \toprule
    Format & Package & PoEs & CVEs \\
    \midrule
    Pickle & vllm & 5 & CVE-2024-9053, CVE-2024-11041, CVE-2025-30165, CVE-2025-32444, CVE-2025-47277 \\
     & mlflow & 4 & CVE-2024-37052, CVE-2024-37053, CVE-2024-37055, CVE-2024-37058 \\
     & sglang & 4 & CVE-2025-10164, CVE-2026-3059, CVE-2026-3060, CVE-2026-7304 \\
     & nltk & 3 & CVE-2024-39705, CVE-2026-79657 ($\times$2) \\
     & transformers & 3 & CVE-2024-3568, CVE-2024-11393, CVE-2024-11394 \\
     & pdfminer-six & 2 & CVE-2025-64512, CVE-2025-70559 \\
     & agentscope & 1 & CVE-2024-8502 \\
     & azure-core & 1 & CVE-2026-21226 \\
     & langchain-community & 1 & CVE-2024-5998 \\
     & langgraph-checkpoint & 1 & CVE-2026-27794 \\
     & pipecat-ai & 1 & CVE-2025-62373 \\
     & scikit-learn & 1 & CVE-2020-13092 \\
     & smolagents & 1 & CVE-2025-14931 \\
    \midrule
    JSON config & vllm & 3 & CVE-2025-66448, CVE-2026-22807, CVE-2026-41523 \\
     & diffusers & 2 & CVE-2026-44513, CVE-2026-45804 \\
     & transformers & 2 & CVE-2026-4372, CVE-2026-5241 \\
     & gradio & 1 & CVE-2026-28416 \\
     & langchain-core & 1 & CVE-2025-68664 \\
     & langgraph-checkpoint & 1 & CVE-2025-64439 \\
     & litellm & 1 & CVE-2024-2952 \\
     & sentence-transformers & 1 & CVE-2026-68770 \\
    \midrule
    Keras / HDF5 & keras & 11 & CVE-2025-1550, CVE-2025-8747, CVE-2025-9906, CVE-2025-12058, CVE-2026-1462, CVE-2026-1669, \\
     & & & CVE-2026-9335 ($\times$2), CVE-2026-12480, CVE-2026-12482, CVE-2026-12484 \\
     & mlflow & 1 & CVE-2024-37057 \\
    \midrule
    YAML config & bentoml & 4 & CVE-2026-24123, CVE-2026-33744, CVE-2026-35043, CVE-2026-44346 \\
     & mlflow & 2 & CVE-2025-15379, CVE-2026-33865 \\
     & docling-core & 1 & CVE-2026-24009 \\
     & hydra-core & 1 & CVE-2026-68508 \\
     & ms-swift & 1 & CVE-2025-50460 \\
     & tensorflow & 1 & CVE-2021-37678 \\
     & transformers & 1 & CVE-2024-11392 \\
    \midrule
    PyTorch & llamafactory & 2 & CVE-2025-46567, CVE-2025-53002 \\
     & monai & 2 & CVE-2025-58756, CVE-2025-58757 \\
     & torch & 2 & CVE-2025-32434, CVE-2026-24747 \\
     & vllm & 2 & CVE-2025-24357, CVE-2025-62164 \\
     & lmdeploy & 1 & CVE-2025-67729 \\
     & transformers & 1 & CVE-2026-1839 \\
    \midrule
    GGUF & ollama & 6 & CVE-2024-12055, CVE-2024-39720, CVE-2025-0312, CVE-2025-0315, CVE-2025-0317, CVE-2026-7482 \\
     & llama-cpp-python & 1 & CVE-2024-34359 \\
     & mlx & 1 & CVE-2025-62609 \\
    \midrule
    ONNX & onnx & 5 & CVE-2024-27318, CVE-2026-27489, CVE-2026-34445, CVE-2026-34447, CVE-2026-49114 \\
    \midrule
    NumPy & mlx & 1 & CVE-2025-62608 \\
     & numpy & 1 & CVE-2019-6446 \\
     & picklescan & 1 & CVE-2025-46417 \\
    \midrule
    skops & skops & 3 & CVE-2025-54412, CVE-2025-54413, CVE-2025-54886 \\
    \midrule
    Arrow / Parquet & pyarrow & 1 & CVE-2023-47248 \\
     & ray & 1 & CVE-2026-41486 \\
    \midrule
    Protobuf & protobuf & 2 & CVE-2025-4565, CVE-2026-0994 \\
    \midrule
    SentencePiece & sentencepiece & 2 & CVE-2026-1260 ($\times$2) \\
    \midrule
    msgpack & langgraph & 1 & CVE-2026-28277 \\
    \midrule
    Total & 40 packages & 99 & 96 CVEs \\
    \bottomrule
  \end{tabular}
\end{table*}

\section{Per-PoE Detection Matrix}
\label{app:detect-matrix}

Table~\ref{tab:detect-matrix} holds the per-PoE data behind Table~\ref{tab:detect-cwe}, and its column totals equal the Detected column there.
It groups the PoEs by CWE in the same way, and each PoE appears once, under the group of its first CWE label.
A \checkmark{} means that the tool reported at least one finding above info severity on the PoE.
The marks (1) and (2) separate the two PoEs of a CVE with two entry functions.

\begin{table*}[tp]
\centering
\caption{Per-PoE detection matrix behind Table~\ref{tab:detect-cwe}.}
\label{tab:detect-matrix}
\fontsize{7}{6}\selectfont
\setlength{\tabcolsep}{2.5pt}
\renewcommand{\arraystretch}{0.93}
\begin{tabular}{p{2.6em}p{2em}p{8.6em}cccccccccccc}
\toprule
\smash{CWE} & & \smash{CVE} & \smash{PickleScan} & \smash{ModelScan} & \smash{ModelAudit} & \smash{Fickling} & \smash{Semgrep} & \smash{GuardDog} & \smash{Trivy} & \smash{MCP-Scan} & \smash{AI-Infra} & \smash{Pysa} & \smash{CodeQL} & \smash{Presidio} \\
\midrule
\smash{664} & \smash{502} & \smash{CVE-2019-6446} & \smash{\checkmark} & \smash{\checkmark} & \smash{\checkmark} & \smash{\checkmark} & \smash{\checkmark} & \smash{\checkmark} &  &  &  &  & \smash{\checkmark} & \smash{\checkmark} \\
&  & \smash{CVE-2020-13092} & \smash{\checkmark} & \smash{\checkmark} & \smash{\checkmark} & \smash{\checkmark} & \smash{\checkmark} & \smash{\checkmark} &  & \smash{\checkmark} &  & \smash{\checkmark} & \smash{\checkmark} & \smash{\checkmark} \\
&  & \smash{CVE-2021-37678} &  &  &  & \smash{\checkmark} & \smash{\checkmark} & \smash{\checkmark} & \smash{\checkmark} & \smash{\checkmark} &  & \smash{\checkmark} & \smash{\checkmark} & \smash{\checkmark} \\
&  & \smash{CVE-2023-47248} &  &  &  & \smash{\checkmark} &  & \smash{\checkmark} & \smash{\checkmark} & \smash{\checkmark} &  & \smash{\checkmark} & \smash{\checkmark} & \smash{\checkmark} \\
&  & \smash{CVE-2024-3568} & \smash{\checkmark} & \smash{\checkmark} & \smash{\checkmark} & \smash{\checkmark} & \smash{\checkmark} & \smash{\checkmark} & \smash{\checkmark} & \smash{\checkmark} &  &  & \smash{\checkmark} & \smash{\checkmark} \\
&  & \smash{CVE-2024-5998} & \smash{\checkmark} & \smash{\checkmark} & \smash{\checkmark} & \smash{\checkmark} & \smash{\checkmark} & \smash{\checkmark} & \smash{\checkmark} & \smash{\checkmark} &  & \smash{\checkmark} & \smash{\checkmark} & \smash{\checkmark} \\
&  & \smash{CVE-2024-8502} & \smash{\checkmark} & \smash{\checkmark} & \smash{\checkmark} & \smash{\checkmark} &  & \smash{\checkmark} &  & \smash{\checkmark} &  & \smash{\checkmark} & \smash{\checkmark} & \smash{\checkmark} \\
&  & \smash{CVE-2024-9053} & \smash{\checkmark} & \smash{\checkmark} & \smash{\checkmark} & \smash{\checkmark} & \smash{\checkmark} & \smash{\checkmark} & \smash{\checkmark} & \smash{\checkmark} &  & \smash{\checkmark} & \smash{\checkmark} & \smash{\checkmark} \\
&  & \smash{CVE-2024-11041} &  &  &  & \smash{\checkmark} & \smash{\checkmark} & \smash{\checkmark} &  & \smash{\checkmark} &  &  & \smash{\checkmark} & \smash{\checkmark} \\
&  & \smash{CVE-2024-11392} &  &  &  &  &  & \smash{\checkmark} & \smash{\checkmark} & \smash{\checkmark} &  &  & \smash{\checkmark} & \smash{\checkmark} \\
&  & \smash{CVE-2024-11393} & \smash{\checkmark} & \smash{\checkmark} & \smash{\checkmark} & \smash{\checkmark} & \smash{\checkmark} & \smash{\checkmark} & \smash{\checkmark} & \smash{\checkmark} &  & \smash{\checkmark} & \smash{\checkmark} & \smash{\checkmark} \\
&  & \smash{CVE-2024-11394} & \smash{\checkmark} & \smash{\checkmark} & \smash{\checkmark} & \smash{\checkmark} & \smash{\checkmark} & \smash{\checkmark} & \smash{\checkmark} & \smash{\checkmark} &  & \smash{\checkmark} & \smash{\checkmark} & \smash{\checkmark} \\
&  & \smash{CVE-2024-37052} & \smash{\checkmark} & \smash{\checkmark} & \smash{\checkmark} & \smash{\checkmark} & \smash{\checkmark} & \smash{\checkmark} & \smash{\checkmark} & \smash{\checkmark} &  & \smash{\checkmark} & \smash{\checkmark} & \smash{\checkmark} \\
&  & \smash{CVE-2024-37053} & \smash{\checkmark} & \smash{\checkmark} & \smash{\checkmark} & \smash{\checkmark} & \smash{\checkmark} & \smash{\checkmark} & \smash{\checkmark} & \smash{\checkmark} &  & \smash{\checkmark} & \smash{\checkmark} & \smash{\checkmark} \\
&  & \smash{CVE-2024-37055} & \smash{\checkmark} & \smash{\checkmark} & \smash{\checkmark} & \smash{\checkmark} & \smash{\checkmark} & \smash{\checkmark} & \smash{\checkmark} & \smash{\checkmark} &  & \smash{\checkmark} & \smash{\checkmark} & \smash{\checkmark} \\
&  & \smash{CVE-2024-37057} &  & \smash{\checkmark} & \smash{\checkmark} & \smash{\checkmark} & \smash{\checkmark} & \smash{\checkmark} & \smash{\checkmark} & \smash{\checkmark} &  & \smash{\checkmark} & \smash{\checkmark} & \smash{\checkmark} \\
&  & \smash{CVE-2024-37058} & \smash{\checkmark} & \smash{\checkmark} & \smash{\checkmark} & \smash{\checkmark} & \smash{\checkmark} & \smash{\checkmark} & \smash{\checkmark} & \smash{\checkmark} &  & \smash{\checkmark} & \smash{\checkmark} & \smash{\checkmark} \\
&  & \smash{CVE-2024-39705} & \smash{\checkmark} & \smash{\checkmark} & \smash{\checkmark} & \smash{\checkmark} &  & \smash{\checkmark} & \smash{\checkmark} & \smash{\checkmark} &  & \smash{\checkmark} & \smash{\checkmark} & \smash{\checkmark} \\
&  & \smash{CVE-2025-1550} &  &  & \smash{\checkmark} &  & \smash{\checkmark} & \smash{\checkmark} & \smash{\checkmark} & \smash{\checkmark} &  &  & \smash{\checkmark} & \smash{\checkmark} \\
&  & \smash{CVE-2025-8747} &  & \smash{\checkmark} & \smash{\checkmark} &  & \smash{\checkmark} & \smash{\checkmark} & \smash{\checkmark} & \smash{\checkmark} &  &  & \smash{\checkmark} & \smash{\checkmark} \\
&  & \smash{CVE-2025-9906} &  & \smash{\checkmark} & \smash{\checkmark} &  & \smash{\checkmark} & \smash{\checkmark} & \smash{\checkmark} & \smash{\checkmark} &  &  & \smash{\checkmark} & \smash{\checkmark} \\
&  & \smash{CVE-2025-10164} &  &  &  &  & \smash{\checkmark} & \smash{\checkmark} & \smash{\checkmark} & \smash{\checkmark} & \smash{\checkmark} & \smash{\checkmark} & \smash{\checkmark} & \smash{\checkmark} \\
&  & \smash{CVE-2025-12058} &  &  & \smash{\checkmark} & \smash{\checkmark} & \smash{\checkmark} & \smash{\checkmark} & \smash{\checkmark} & \smash{\checkmark} &  & \smash{\checkmark} & \smash{\checkmark} & \smash{\checkmark} \\
&  & \smash{CVE-2025-14931} &  &  &  & \smash{\checkmark} & \smash{\checkmark} & \smash{\checkmark} & \smash{\checkmark} & \smash{\checkmark} &  & \smash{\checkmark} & \smash{\checkmark} & \smash{\checkmark} \\
&  & \smash{CVE-2025-24357} & \smash{\checkmark} & \smash{\checkmark} & \smash{\checkmark} & \smash{\checkmark} & \smash{\checkmark} & \smash{\checkmark} & \smash{\checkmark} & \smash{\checkmark} &  &  & \smash{\checkmark} & \smash{\checkmark} \\
&  & \smash{CVE-2025-30165} & \smash{\checkmark} & \smash{\checkmark} & \smash{\checkmark} & \smash{\checkmark} & \smash{\checkmark} & \smash{\checkmark} & \smash{\checkmark} & \smash{\checkmark} &  & \smash{\checkmark} & \smash{\checkmark} & \smash{\checkmark} \\
&  & \smash{CVE-2025-32434} & \smash{\checkmark} &  & \smash{\checkmark} &  & \smash{\checkmark} & \smash{\checkmark} & \smash{\checkmark} & \smash{\checkmark} &  & \smash{\checkmark} & \smash{\checkmark} & \smash{\checkmark} \\
&  & \smash{CVE-2025-32444} & \smash{\checkmark} & \smash{\checkmark} & \smash{\checkmark} & \smash{\checkmark} & \smash{\checkmark} & \smash{\checkmark} & \smash{\checkmark} & \smash{\checkmark} &  & \smash{\checkmark} & \smash{\checkmark} & \smash{\checkmark} \\
&  & \smash{CVE-2025-46567} & \smash{\checkmark} &  & \smash{\checkmark} & \smash{\checkmark} &  & \smash{\checkmark} &  & \smash{\checkmark} &  &  &  & \smash{\checkmark} \\
&  & \smash{CVE-2025-47277} &  &  &  & \smash{\checkmark} & \smash{\checkmark} & \smash{\checkmark} & \smash{\checkmark} & \smash{\checkmark} &  & \smash{\checkmark} & \smash{\checkmark} & \smash{\checkmark} \\
&  & \smash{CVE-2025-50460} &  &  &  &  & \smash{\checkmark} & \smash{\checkmark} & \smash{\checkmark} & \smash{\checkmark} &  &  & \smash{\checkmark} & \smash{\checkmark} \\
&  & \smash{CVE-2025-53002} & \smash{\checkmark} &  & \smash{\checkmark} & \smash{\checkmark} & \smash{\checkmark} & \smash{\checkmark} & \smash{\checkmark} & \smash{\checkmark} &  & \smash{\checkmark} & \smash{\checkmark} & \smash{\checkmark} \\
&  & \smash{CVE-2025-54412} &  &  & \smash{\checkmark} &  & \smash{\checkmark} &  & \smash{\checkmark} & \smash{\checkmark} &  &  & \smash{\checkmark} & \smash{\checkmark} \\
&  & \smash{CVE-2025-54413} &  &  & \smash{\checkmark} &  & \smash{\checkmark} &  & \smash{\checkmark} & \smash{\checkmark} &  & \smash{\checkmark} & \smash{\checkmark} & \smash{\checkmark} \\
&  & \smash{CVE-2025-54886} &  &  & \smash{\checkmark} & \smash{\checkmark} & \smash{\checkmark} &  & \smash{\checkmark} & \smash{\checkmark} &  & \smash{\checkmark} & \smash{\checkmark} & \smash{\checkmark} \\
&  & \smash{CVE-2025-58756} & \smash{\checkmark} & \smash{\checkmark} & \smash{\checkmark} & \smash{\checkmark} & \smash{\checkmark} & \smash{\checkmark} & \smash{\checkmark} & \smash{\checkmark} &  & \smash{\checkmark} & \smash{\checkmark} & \smash{\checkmark} \\
&  & \smash{CVE-2025-58757} & \smash{\checkmark} &  & \smash{\checkmark} & \smash{\checkmark} & \smash{\checkmark} & \smash{\checkmark} & \smash{\checkmark} & \smash{\checkmark} &  & \smash{\checkmark} & \smash{\checkmark} & \smash{\checkmark} \\
&  & \smash{CVE-2025-62373} & \smash{\checkmark} & \smash{\checkmark} & \smash{\checkmark} & \smash{\checkmark} & \smash{\checkmark} & \smash{\checkmark} & \smash{\checkmark} & \smash{\checkmark} &  & \smash{\checkmark} & \smash{\checkmark} & \smash{\checkmark} \\
&  & \smash{CVE-2025-64439} &  &  &  &  &  & \smash{\checkmark} & \smash{\checkmark} & \smash{\checkmark} &  & \smash{\checkmark} & \smash{\checkmark} & \smash{\checkmark} \\
&  & \smash{CVE-2025-64512} &  &  & \smash{\checkmark} & \smash{\checkmark} &  &  & \smash{\checkmark} & \smash{\checkmark} &  & \smash{\checkmark} & \smash{\checkmark} & \smash{\checkmark} \\
&  & \smash{CVE-2025-67729} & \smash{\checkmark} & \smash{\checkmark} & \smash{\checkmark} &  & \smash{\checkmark} & \smash{\checkmark} & \smash{\checkmark} & \smash{\checkmark} &  & \smash{\checkmark} & \smash{\checkmark} & \smash{\checkmark} \\
&  & \smash{CVE-2025-68664} &  &  &  &  &  &  & \smash{\checkmark} & \smash{\checkmark} &  & \smash{\checkmark} & \smash{\checkmark} & \smash{\checkmark} \\
&  & \smash{CVE-2025-70559} &  &  & \smash{\checkmark} & \smash{\checkmark} &  &  & \smash{\checkmark} & \smash{\checkmark} &  &  & \smash{\checkmark} & \smash{\checkmark} \\
&  & \smash{CVE-2026-1462} &  & \smash{\checkmark} & \smash{\checkmark} &  & \smash{\checkmark} & \smash{\checkmark} & \smash{\checkmark} & \smash{\checkmark} &  &  & \smash{\checkmark} & \smash{\checkmark} \\
&  & \smash{CVE-2026-1839} & \smash{\checkmark} & \smash{\checkmark} & \smash{\checkmark} & \smash{\checkmark} & \smash{\checkmark} & \smash{\checkmark} & \smash{\checkmark} & \smash{\checkmark} &  &  & \smash{\checkmark} & \smash{\checkmark} \\
&  & \smash{CVE-2026-3059} & \smash{\checkmark} & \smash{\checkmark} & \smash{\checkmark} & \smash{\checkmark} & \smash{\checkmark} & \smash{\checkmark} & \smash{\checkmark} & \smash{\checkmark} & \smash{\checkmark} &  & \smash{\checkmark} & \smash{\checkmark} \\
&  & \smash{CVE-2026-3060} & \smash{\checkmark} & \smash{\checkmark} & \smash{\checkmark} & \smash{\checkmark} & \smash{\checkmark} & \smash{\checkmark} &  & \smash{\checkmark} &  &  & \smash{\checkmark} & \smash{\checkmark} \\
&  & \smash{CVE-2026-4372} &  &  &  & \smash{\checkmark} & \smash{\checkmark} & \smash{\checkmark} & \smash{\checkmark} & \smash{\checkmark} &  & \smash{\checkmark} & \smash{\checkmark} & \smash{\checkmark} \\
&  & \smash{CVE-2026-7304} &  &  & \smash{\checkmark} &  & \smash{\checkmark} & \smash{\checkmark} & \smash{\checkmark} & \smash{\checkmark} & \smash{\checkmark} &  & \smash{\checkmark} & \smash{\checkmark} \\
&  & \smash{CVE-2026-12484} &  &  &  & \smash{\checkmark} & \smash{\checkmark} & \smash{\checkmark} & \smash{\checkmark} &  &  & \smash{\checkmark} & \smash{\checkmark} & \smash{\checkmark} \\
&  & \smash{CVE-2026-21226} &  &  &  & \smash{\checkmark} &  & \smash{\checkmark} & \smash{\checkmark} & \smash{\checkmark} &  & \smash{\checkmark} & \smash{\checkmark} & \smash{\checkmark} \\
&  & \smash{CVE-2026-24009} &  &  &  &  &  & \smash{\checkmark} & \smash{\checkmark} & \smash{\checkmark} &  & \smash{\checkmark} & \smash{\checkmark} & \smash{\checkmark} \\
&  & \smash{CVE-2026-24747} &  &  & \smash{\checkmark} &  & \smash{\checkmark} & \smash{\checkmark} & \smash{\checkmark} & \smash{\checkmark} &  & \smash{\checkmark} & \smash{\checkmark} & \smash{\checkmark} \\
&  & \smash{CVE-2026-27794} & \smash{\checkmark} & \smash{\checkmark} & \smash{\checkmark} & \smash{\checkmark} &  & \smash{\checkmark} & \smash{\checkmark} & \smash{\checkmark} &  & \smash{\checkmark} & \smash{\checkmark} & \smash{\checkmark} \\
&  & \smash{CVE-2026-28277} &  &  &  &  &  & \smash{\checkmark} & \smash{\checkmark} & \smash{\checkmark} &  &  & \smash{\checkmark} & \smash{\checkmark} \\
&  & \smash{CVE-2026-41486} &  &  &  & \smash{\checkmark} & \smash{\checkmark} & \smash{\checkmark} & \smash{\checkmark} & \smash{\checkmark} &  & \smash{\checkmark} & \smash{\checkmark} & \smash{\checkmark} \\
&  & \smash{CVE-2026-79657 (1)} & \smash{\checkmark} &  & \smash{\checkmark} & \smash{\checkmark} &  & \smash{\checkmark} & \smash{\checkmark} & \smash{\checkmark} &  & \smash{\checkmark} & \smash{\checkmark} & \smash{\checkmark} \\
&  & \smash{CVE-2026-79657 (2)} & \smash{\checkmark} &  & \smash{\checkmark} & \smash{\checkmark} &  & \smash{\checkmark} & \smash{\checkmark} & \smash{\checkmark} &  & \smash{\checkmark} & \smash{\checkmark} & \smash{\checkmark} \\
\cmidrule(lr){2-15}
& \smash{22} & \smash{CVE-2024-27318} &  &  & \smash{\checkmark} &  & \smash{\checkmark} &  & \smash{\checkmark} & \smash{\checkmark} &  & \smash{\checkmark} & \smash{\checkmark} & \smash{\checkmark} \\
&  & \smash{CVE-2026-9335 (1)} &  &  & \smash{\checkmark} & \smash{\checkmark} & \smash{\checkmark} & \smash{\checkmark} & \smash{\checkmark} & \smash{\checkmark} &  & \smash{\checkmark} & \smash{\checkmark} & \smash{\checkmark} \\
&  & \smash{CVE-2026-9335 (2)} &  &  &  & \smash{\checkmark} & \smash{\checkmark} & \smash{\checkmark} & \smash{\checkmark} & \smash{\checkmark} &  &  & \smash{\checkmark} & \smash{\checkmark} \\
&  & \smash{CVE-2026-12482} &  &  & \smash{\checkmark} &  & \smash{\checkmark} & \smash{\checkmark} & \smash{\checkmark} & \smash{\checkmark} &  & \smash{\checkmark} & \smash{\checkmark} & \smash{\checkmark} \\
&  & \smash{CVE-2026-24123} &  &  &  & \smash{\checkmark} & \smash{\checkmark} & \smash{\checkmark} & \smash{\checkmark} & \smash{\checkmark} &  & \smash{\checkmark} & \smash{\checkmark} & \smash{\checkmark} \\
&  & \smash{CVE-2026-27489} &  &  & \smash{\checkmark} &  &  & \smash{\checkmark} & \smash{\checkmark} & \smash{\checkmark} &  & \smash{\checkmark} & \smash{\checkmark} & \smash{\checkmark} \\
&  & \smash{CVE-2026-34447} &  &  & \smash{\checkmark} &  &  &  & \smash{\checkmark} & \smash{\checkmark} &  & \smash{\checkmark} & \smash{\checkmark} & \smash{\checkmark} \\
&  & \smash{CVE-2026-49114} &  &  & \smash{\checkmark} &  &  & \smash{\checkmark} & \smash{\checkmark} & \smash{\checkmark} &  & \smash{\checkmark} & \smash{\checkmark} & \smash{\checkmark} \\
\cmidrule(lr){2-15}
& \smash{200} & \smash{CVE-2025-46417} & \smash{\checkmark} &  & \smash{\checkmark} & \smash{\checkmark} & \smash{\checkmark} & \smash{\checkmark} & \smash{\checkmark} & \smash{\checkmark} &  &  & \smash{\checkmark} & \smash{\checkmark} \\
&  & \smash{CVE-2026-1669} &  &  & \smash{\checkmark} & \smash{\checkmark} & \smash{\checkmark} & \smash{\checkmark} & \smash{\checkmark} & \smash{\checkmark} &  & \smash{\checkmark} & \smash{\checkmark} & \smash{\checkmark} \\
&  & \smash{CVE-2026-12480} &  &  & \smash{\checkmark} & \smash{\checkmark} & \smash{\checkmark} & \smash{\checkmark} & \smash{\checkmark} & \smash{\checkmark} &  &  & \smash{\checkmark} & \smash{\checkmark} \\
\cmidrule(lr){2-15}
& \smash{119} & \smash{CVE-2024-39720} &  &  &  &  & \smash{\checkmark} &  &  &  & \smash{\checkmark} & \smash{\checkmark} & \smash{\checkmark} & \smash{\checkmark} \\
&  & \smash{CVE-2025-62164} & \smash{\checkmark} &  & \smash{\checkmark} & \smash{\checkmark} & \smash{\checkmark} & \smash{\checkmark} & \smash{\checkmark} & \smash{\checkmark} & \smash{\checkmark} & \smash{\checkmark} & \smash{\checkmark} & \smash{\checkmark} \\
&  & \smash{CVE-2025-62608} &  &  &  & \smash{\checkmark} &  & \smash{\checkmark} & \smash{\checkmark} & \smash{\checkmark} &  &  & \smash{\checkmark} & \smash{\checkmark} \\
&  & \smash{CVE-2026-1260 (1)} &  &  &  &  &  &  & \smash{\checkmark} & \smash{\checkmark} &  &  &  & \smash{\checkmark} \\
&  & \smash{CVE-2026-1260 (2)} &  &  &  &  &  &  & \smash{\checkmark} & \smash{\checkmark} &  &  &  & \smash{\checkmark} \\
&  & \smash{CVE-2026-7482} &  &  & \smash{\checkmark} & \smash{\checkmark} & \smash{\checkmark} & \smash{\checkmark} &  &  & \smash{\checkmark} & \smash{\checkmark} & \smash{\checkmark} & \smash{\checkmark} \\
\cmidrule(lr){2-15}
& \smash{other} & \smash{CVE-2024-12055} &  &  &  & \smash{\checkmark} & \smash{\checkmark} & \smash{\checkmark} &  &  & \smash{\checkmark} & \smash{\checkmark} & \smash{\checkmark} & \smash{\checkmark} \\
&  & \smash{CVE-2025-0315} &  &  &  & \smash{\checkmark} & \smash{\checkmark} & \smash{\checkmark} &  &  & \smash{\checkmark} & \smash{\checkmark} & \smash{\checkmark} & \smash{\checkmark} \\
&  & \smash{CVE-2026-28416} &  &  &  &  &  & \smash{\checkmark} & \smash{\checkmark} & \smash{\checkmark} &  & \smash{\checkmark} & \smash{\checkmark} & \smash{\checkmark} \\
&  & \smash{CVE-2026-34445} &  &  & \smash{\checkmark} &  &  & \smash{\checkmark} & \smash{\checkmark} & \smash{\checkmark} &  & \smash{\checkmark} & \smash{\checkmark} & \smash{\checkmark} \\
&  & \smash{CVE-2026-45804} &  &  &  & \smash{\checkmark} & \smash{\checkmark} & \smash{\checkmark} & \smash{\checkmark} & \smash{\checkmark} &  & \smash{\checkmark} & \smash{\checkmark} & \smash{\checkmark} \\
\midrule
\smash{707} & \smash{94} & \smash{CVE-2024-2952} &  &  & \smash{\checkmark} &  &  & \smash{\checkmark} & \smash{\checkmark} & \smash{\checkmark} &  & \smash{\checkmark} & \smash{\checkmark} & \smash{\checkmark} \\
&  & \smash{CVE-2024-34359} &  &  & \smash{\checkmark} & \smash{\checkmark} & \smash{\checkmark} & \smash{\checkmark} & \smash{\checkmark} & \smash{\checkmark} &  & \smash{\checkmark} & \smash{\checkmark} & \smash{\checkmark} \\
&  & \smash{CVE-2025-66448} &  &  &  & \smash{\checkmark} & \smash{\checkmark} & \smash{\checkmark} & \smash{\checkmark} & \smash{\checkmark} &  & \smash{\checkmark} & \smash{\checkmark} & \smash{\checkmark} \\
&  & \smash{CVE-2026-22807} &  &  &  & \smash{\checkmark} & \smash{\checkmark} & \smash{\checkmark} & \smash{\checkmark} & \smash{\checkmark} &  & \smash{\checkmark} & \smash{\checkmark} & \smash{\checkmark} \\
&  & \smash{CVE-2026-44513} &  &  &  & \smash{\checkmark} & \smash{\checkmark} & \smash{\checkmark} & \smash{\checkmark} & \smash{\checkmark} &  & \smash{\checkmark} & \smash{\checkmark} & \smash{\checkmark} \\
&  & \smash{CVE-2026-68508} &  &  &  &  &  & \smash{\checkmark} & \smash{\checkmark} & \smash{\checkmark} &  & \smash{\checkmark} & \smash{\checkmark} & \smash{\checkmark} \\
&  & \smash{CVE-2026-68770} &  &  &  & \smash{\checkmark} & \smash{\checkmark} & \smash{\checkmark} & \smash{\checkmark} & \smash{\checkmark} &  &  & \smash{\checkmark} & \smash{\checkmark} \\
\cmidrule(lr){2-15}
& \smash{other} & \smash{CVE-2025-15379} & \smash{\checkmark} &  & \smash{\checkmark} & \smash{\checkmark} & \smash{\checkmark} & \smash{\checkmark} & \smash{\checkmark} & \smash{\checkmark} &  & \smash{\checkmark} & \smash{\checkmark} & \smash{\checkmark} \\
&  & \smash{CVE-2026-33744} &  &  &  & \smash{\checkmark} & \smash{\checkmark} & \smash{\checkmark} & \smash{\checkmark} & \smash{\checkmark} &  & \smash{\checkmark} & \smash{\checkmark} & \smash{\checkmark} \\
&  & \smash{CVE-2026-33865} &  &  &  &  & \smash{\checkmark} & \smash{\checkmark} & \smash{\checkmark} & \smash{\checkmark} &  & \smash{\checkmark} & \smash{\checkmark} & \smash{\checkmark} \\
&  & \smash{CVE-2026-35043} &  &  &  & \smash{\checkmark} & \smash{\checkmark} & \smash{\checkmark} & \smash{\checkmark} & \smash{\checkmark} &  & \smash{\checkmark} & \smash{\checkmark} & \smash{\checkmark} \\
&  & \smash{CVE-2026-44346} &  &  &  & \smash{\checkmark} & \smash{\checkmark} & \smash{\checkmark} & \smash{\checkmark} & \smash{\checkmark} &  & \smash{\checkmark} & \smash{\checkmark} & \smash{\checkmark} \\
\midrule
\smash{Other} &  & \smash{CVE-2025-0312} &  &  &  & \smash{\checkmark} & \smash{\checkmark} & \smash{\checkmark} &  &  & \smash{\checkmark} & \smash{\checkmark} & \smash{\checkmark} & \smash{\checkmark} \\
&  & \smash{CVE-2025-0317} &  &  & \smash{\checkmark} & \smash{\checkmark} & \smash{\checkmark} & \smash{\checkmark} &  &  & \smash{\checkmark} & \smash{\checkmark} & \smash{\checkmark} & \smash{\checkmark} \\
&  & \smash{CVE-2025-4565} &  &  &  &  &  & \smash{\checkmark} & \smash{\checkmark} & \smash{\checkmark} &  & \smash{\checkmark} & \smash{\checkmark} & \smash{\checkmark} \\
&  & \smash{CVE-2025-62609} &  &  &  & \smash{\checkmark} &  & \smash{\checkmark} & \smash{\checkmark} & \smash{\checkmark} &  &  & \smash{\checkmark} & \smash{\checkmark} \\
&  & \smash{CVE-2026-0994} &  &  &  &  &  & \smash{\checkmark} & \smash{\checkmark} & \smash{\checkmark} &  & \smash{\checkmark} & \smash{\checkmark} & \smash{\checkmark} \\
&  & \smash{CVE-2026-5241} &  &  &  & \smash{\checkmark} & \smash{\checkmark} & \smash{\checkmark} & \smash{\checkmark} & \smash{\checkmark} &  & \smash{\checkmark} & \smash{\checkmark} & \smash{\checkmark} \\
&  & \smash{CVE-2026-41523} &  &  &  & \smash{\checkmark} & \smash{\checkmark} & \smash{\checkmark} & \smash{\checkmark} & \smash{\checkmark} &  &  & \smash{\checkmark} & \smash{\checkmark} \\
\midrule
\multicolumn{3}{l}{\textbf{Total (99 PoEs)}} & \smash{32} & \smash{27} & \smash{58} & \smash{67} & \smash{71} & \smash{88} & \smash{87} & \smash{91} & \smash{10} & \smash{72} & \smash{96} & \smash{99} \\
\bottomrule
\end{tabular}
\end{table*}

\section{Per-PoNE False-Positive Matrix}
\label{app:fp-matrix}

Table~\ref{tab:fp-matrix} holds the per-PoNE data behind Table~\ref{tab:notflag-cwe}, and its column totals equal the FP column there.
It groups the PoNEs by CWE as Table~\ref{tab:detect-matrix} does, and each PoNE appears once, under the group of its first CWE label.
A \xmark{} means that the tool reported at least one finding above info severity on the PoNE, which counts as a false positive.
The marks (1) and (2) separate the two PoNEs of a CVE with two entry functions.

\begin{table*}[tp]
\centering
\caption{Per-PoNE false-positive matrix behind Table~\ref{tab:notflag-cwe}.}
\label{tab:fp-matrix}
\fontsize{7}{6}\selectfont
\setlength{\tabcolsep}{2.5pt}
\renewcommand{\arraystretch}{0.93}
\begin{tabular}{p{2.6em}p{2em}p{8.6em}cccccccccccc}
\toprule
\smash{CWE} & & \smash{CVE} & \smash{PickleScan} & \smash{ModelScan} & \smash{ModelAudit} & \smash{Fickling} & \smash{Semgrep} & \smash{GuardDog} & \smash{Trivy} & \smash{MCP-Scan} & \smash{AI-Infra} & \smash{Pysa} & \smash{CodeQL} & \smash{Presidio} \\
\midrule
\smash{664} & \smash{502} & \smash{CVE-2019-6446} &  &  &  & \smash{\xmark} & \smash{\xmark} & \smash{\xmark} &  &  &  &  & \smash{\xmark} & \smash{\xmark} \\
&  & \smash{CVE-2020-13092} &  &  &  &  & \smash{\xmark} & \smash{\xmark} &  & \smash{\xmark} &  & \smash{\xmark} & \smash{\xmark} & \smash{\xmark} \\
&  & \smash{CVE-2021-37678} &  &  &  & \smash{\xmark} & \smash{\xmark} & \smash{\xmark} & \smash{\xmark} & \smash{\xmark} &  & \smash{\xmark} & \smash{\xmark} & \smash{\xmark} \\
&  & \smash{CVE-2023-47248} &  &  &  &  &  & \smash{\xmark} & \smash{\xmark} & \smash{\xmark} &  & \smash{\xmark} & \smash{\xmark} & \smash{\xmark} \\
&  & \smash{CVE-2024-3568} &  &  &  & \smash{\xmark} & \smash{\xmark} & \smash{\xmark} & \smash{\xmark} & \smash{\xmark} &  &  & \smash{\xmark} & \smash{\xmark} \\
&  & \smash{CVE-2024-5998} &  &  &  &  & \smash{\xmark} & \smash{\xmark} & \smash{\xmark} & \smash{\xmark} &  & \smash{\xmark} & \smash{\xmark} & \smash{\xmark} \\
&  & \smash{CVE-2024-8502} &  &  &  &  &  & \smash{\xmark} &  & \smash{\xmark} &  & \smash{\xmark} & \smash{\xmark} & \smash{\xmark} \\
&  & \smash{CVE-2024-9053} &  &  &  &  & \smash{\xmark} & \smash{\xmark} & \smash{\xmark} & \smash{\xmark} &  & \smash{\xmark} & \smash{\xmark} & \smash{\xmark} \\
&  & \smash{CVE-2024-11041} &  &  &  &  & \smash{\xmark} & \smash{\xmark} &  & \smash{\xmark} &  &  & \smash{\xmark} & \smash{\xmark} \\
&  & \smash{CVE-2024-11392} &  &  &  &  &  & \smash{\xmark} & \smash{\xmark} & \smash{\xmark} &  &  & \smash{\xmark} & \smash{\xmark} \\
&  & \smash{CVE-2024-11393} &  &  &  &  & \smash{\xmark} & \smash{\xmark} & \smash{\xmark} & \smash{\xmark} &  & \smash{\xmark} & \smash{\xmark} & \smash{\xmark} \\
&  & \smash{CVE-2024-11394} &  &  &  &  & \smash{\xmark} & \smash{\xmark} & \smash{\xmark} & \smash{\xmark} &  & \smash{\xmark} & \smash{\xmark} & \smash{\xmark} \\
&  & \smash{CVE-2024-37052} & \smash{\xmark} &  & \smash{\xmark} & \smash{\xmark} & \smash{\xmark} & \smash{\xmark} & \smash{\xmark} & \smash{\xmark} &  & \smash{\xmark} & \smash{\xmark} & \smash{\xmark} \\
&  & \smash{CVE-2024-37053} & \smash{\xmark} &  & \smash{\xmark} & \smash{\xmark} & \smash{\xmark} & \smash{\xmark} & \smash{\xmark} & \smash{\xmark} &  & \smash{\xmark} & \smash{\xmark} & \smash{\xmark} \\
&  & \smash{CVE-2024-37055} & \smash{\xmark} &  & \smash{\xmark} & \smash{\xmark} & \smash{\xmark} & \smash{\xmark} & \smash{\xmark} & \smash{\xmark} &  & \smash{\xmark} & \smash{\xmark} & \smash{\xmark} \\
&  & \smash{CVE-2024-37057} &  &  &  & \smash{\xmark} & \smash{\xmark} & \smash{\xmark} & \smash{\xmark} & \smash{\xmark} &  & \smash{\xmark} & \smash{\xmark} & \smash{\xmark} \\
&  & \smash{CVE-2024-37058} & \smash{\xmark} &  & \smash{\xmark} & \smash{\xmark} & \smash{\xmark} & \smash{\xmark} & \smash{\xmark} & \smash{\xmark} &  & \smash{\xmark} & \smash{\xmark} & \smash{\xmark} \\
&  & \smash{CVE-2024-39705} &  &  &  &  &  & \smash{\xmark} & \smash{\xmark} & \smash{\xmark} &  & \smash{\xmark} & \smash{\xmark} & \smash{\xmark} \\
&  & \smash{CVE-2025-1550} &  &  &  &  & \smash{\xmark} & \smash{\xmark} & \smash{\xmark} & \smash{\xmark} &  &  & \smash{\xmark} & \smash{\xmark} \\
&  & \smash{CVE-2025-8747} &  &  &  &  & \smash{\xmark} & \smash{\xmark} & \smash{\xmark} & \smash{\xmark} &  &  & \smash{\xmark} & \smash{\xmark} \\
&  & \smash{CVE-2025-9906} &  &  &  &  & \smash{\xmark} & \smash{\xmark} & \smash{\xmark} & \smash{\xmark} &  &  & \smash{\xmark} & \smash{\xmark} \\
&  & \smash{CVE-2025-10164} &  &  &  &  & \smash{\xmark} & \smash{\xmark} & \smash{\xmark} & \smash{\xmark} & \smash{\xmark} & \smash{\xmark} & \smash{\xmark} & \smash{\xmark} \\
&  & \smash{CVE-2025-12058} &  &  & \smash{\xmark} & \smash{\xmark} & \smash{\xmark} & \smash{\xmark} & \smash{\xmark} & \smash{\xmark} &  & \smash{\xmark} & \smash{\xmark} & \smash{\xmark} \\
&  & \smash{CVE-2025-14931} &  &  &  &  & \smash{\xmark} & \smash{\xmark} & \smash{\xmark} & \smash{\xmark} &  & \smash{\xmark} & \smash{\xmark} & \smash{\xmark} \\
&  & \smash{CVE-2025-24357} &  &  &  & \smash{\xmark} & \smash{\xmark} & \smash{\xmark} & \smash{\xmark} & \smash{\xmark} &  &  & \smash{\xmark} & \smash{\xmark} \\
&  & \smash{CVE-2025-30165} &  &  &  &  & \smash{\xmark} & \smash{\xmark} & \smash{\xmark} & \smash{\xmark} &  & \smash{\xmark} & \smash{\xmark} & \smash{\xmark} \\
&  & \smash{CVE-2025-32434} & \smash{\xmark} &  & \smash{\xmark} &  & \smash{\xmark} & \smash{\xmark} & \smash{\xmark} & \smash{\xmark} &  & \smash{\xmark} & \smash{\xmark} & \smash{\xmark} \\
&  & \smash{CVE-2025-32444} &  &  &  &  & \smash{\xmark} & \smash{\xmark} & \smash{\xmark} & \smash{\xmark} &  & \smash{\xmark} & \smash{\xmark} & \smash{\xmark} \\
&  & \smash{CVE-2025-46567} &  &  &  &  &  & \smash{\xmark} &  & \smash{\xmark} &  &  &  & \smash{\xmark} \\
&  & \smash{CVE-2025-47277} &  &  &  &  & \smash{\xmark} & \smash{\xmark} & \smash{\xmark} & \smash{\xmark} &  & \smash{\xmark} & \smash{\xmark} & \smash{\xmark} \\
&  & \smash{CVE-2025-50460} &  &  &  &  & \smash{\xmark} & \smash{\xmark} & \smash{\xmark} & \smash{\xmark} &  &  & \smash{\xmark} & \smash{\xmark} \\
&  & \smash{CVE-2025-53002} &  &  &  &  & \smash{\xmark} & \smash{\xmark} & \smash{\xmark} & \smash{\xmark} &  & \smash{\xmark} & \smash{\xmark} & \smash{\xmark} \\
&  & \smash{CVE-2025-54412} &  &  &  &  & \smash{\xmark} &  & \smash{\xmark} & \smash{\xmark} &  &  & \smash{\xmark} & \smash{\xmark} \\
&  & \smash{CVE-2025-54413} &  &  &  &  & \smash{\xmark} &  & \smash{\xmark} & \smash{\xmark} &  & \smash{\xmark} & \smash{\xmark} & \smash{\xmark} \\
&  & \smash{CVE-2025-54886} &  &  & \smash{\xmark} &  & \smash{\xmark} &  & \smash{\xmark} & \smash{\xmark} &  & \smash{\xmark} & \smash{\xmark} & \smash{\xmark} \\
&  & \smash{CVE-2025-58756} &  &  &  &  & \smash{\xmark} & \smash{\xmark} & \smash{\xmark} & \smash{\xmark} &  & \smash{\xmark} & \smash{\xmark} & \smash{\xmark} \\
&  & \smash{CVE-2025-58757} & \smash{\xmark} &  & \smash{\xmark} &  & \smash{\xmark} & \smash{\xmark} & \smash{\xmark} & \smash{\xmark} &  & \smash{\xmark} & \smash{\xmark} & \smash{\xmark} \\
&  & \smash{CVE-2025-62373} &  &  &  &  & \smash{\xmark} & \smash{\xmark} & \smash{\xmark} & \smash{\xmark} &  & \smash{\xmark} & \smash{\xmark} & \smash{\xmark} \\
&  & \smash{CVE-2025-64439} &  &  &  &  &  & \smash{\xmark} & \smash{\xmark} & \smash{\xmark} &  & \smash{\xmark} & \smash{\xmark} & \smash{\xmark} \\
&  & \smash{CVE-2025-64512} &  &  &  &  &  &  & \smash{\xmark} & \smash{\xmark} &  & \smash{\xmark} & \smash{\xmark} & \smash{\xmark} \\
&  & \smash{CVE-2025-67729} &  &  &  &  & \smash{\xmark} & \smash{\xmark} & \smash{\xmark} & \smash{\xmark} &  & \smash{\xmark} & \smash{\xmark} & \smash{\xmark} \\
&  & \smash{CVE-2025-68664} &  &  &  &  &  &  & \smash{\xmark} & \smash{\xmark} &  & \smash{\xmark} & \smash{\xmark} & \smash{\xmark} \\
&  & \smash{CVE-2025-70559} &  &  &  &  &  &  & \smash{\xmark} & \smash{\xmark} &  &  & \smash{\xmark} & \smash{\xmark} \\
&  & \smash{CVE-2026-1462} &  &  & \smash{\xmark} &  & \smash{\xmark} & \smash{\xmark} & \smash{\xmark} & \smash{\xmark} &  &  & \smash{\xmark} & \smash{\xmark} \\
&  & \smash{CVE-2026-1839} &  &  &  &  & \smash{\xmark} & \smash{\xmark} & \smash{\xmark} & \smash{\xmark} &  &  & \smash{\xmark} & \smash{\xmark} \\
&  & \smash{CVE-2026-3059} &  &  &  &  & \smash{\xmark} & \smash{\xmark} & \smash{\xmark} & \smash{\xmark} & \smash{\xmark} &  & \smash{\xmark} & \smash{\xmark} \\
&  & \smash{CVE-2026-3060} &  &  &  &  & \smash{\xmark} & \smash{\xmark} &  & \smash{\xmark} &  &  & \smash{\xmark} & \smash{\xmark} \\
&  & \smash{CVE-2026-4372} &  &  &  &  & \smash{\xmark} & \smash{\xmark} & \smash{\xmark} & \smash{\xmark} &  & \smash{\xmark} & \smash{\xmark} & \smash{\xmark} \\
&  & \smash{CVE-2026-7304} &  &  & \smash{\xmark} &  & \smash{\xmark} & \smash{\xmark} & \smash{\xmark} & \smash{\xmark} & \smash{\xmark} &  & \smash{\xmark} & \smash{\xmark} \\
&  & \smash{CVE-2026-12484} &  &  &  &  & \smash{\xmark} & \smash{\xmark} & \smash{\xmark} &  &  & \smash{\xmark} & \smash{\xmark} & \smash{\xmark} \\
&  & \smash{CVE-2026-21226} &  &  &  &  &  & \smash{\xmark} & \smash{\xmark} & \smash{\xmark} &  & \smash{\xmark} & \smash{\xmark} & \smash{\xmark} \\
&  & \smash{CVE-2026-24009} &  &  &  &  &  & \smash{\xmark} & \smash{\xmark} & \smash{\xmark} &  & \smash{\xmark} & \smash{\xmark} & \smash{\xmark} \\
&  & \smash{CVE-2026-24747} & \smash{\xmark} &  & \smash{\xmark} &  & \smash{\xmark} & \smash{\xmark} & \smash{\xmark} & \smash{\xmark} &  & \smash{\xmark} & \smash{\xmark} & \smash{\xmark} \\
&  & \smash{CVE-2026-27794} &  &  &  &  &  & \smash{\xmark} & \smash{\xmark} & \smash{\xmark} &  & \smash{\xmark} & \smash{\xmark} & \smash{\xmark} \\
&  & \smash{CVE-2026-28277} &  &  &  &  &  & \smash{\xmark} & \smash{\xmark} & \smash{\xmark} &  &  & \smash{\xmark} & \smash{\xmark} \\
&  & \smash{CVE-2026-41486} &  &  &  & \smash{\xmark} & \smash{\xmark} & \smash{\xmark} & \smash{\xmark} & \smash{\xmark} &  & \smash{\xmark} & \smash{\xmark} & \smash{\xmark} \\
&  & \smash{CVE-2026-79657 (1)} &  &  &  &  &  & \smash{\xmark} & \smash{\xmark} & \smash{\xmark} &  & \smash{\xmark} & \smash{\xmark} & \smash{\xmark} \\
&  & \smash{CVE-2026-79657 (2)} &  &  &  &  &  & \smash{\xmark} & \smash{\xmark} & \smash{\xmark} &  & \smash{\xmark} & \smash{\xmark} & \smash{\xmark} \\
\cmidrule(lr){2-15}
& \smash{22} & \smash{CVE-2024-27318} &  &  &  &  & \smash{\xmark} &  & \smash{\xmark} & \smash{\xmark} &  & \smash{\xmark} & \smash{\xmark} & \smash{\xmark} \\
&  & \smash{CVE-2026-9335 (1)} &  &  &  & \smash{\xmark} & \smash{\xmark} & \smash{\xmark} & \smash{\xmark} & \smash{\xmark} &  & \smash{\xmark} & \smash{\xmark} & \smash{\xmark} \\
&  & \smash{CVE-2026-9335 (2)} &  &  &  & \smash{\xmark} & \smash{\xmark} & \smash{\xmark} & \smash{\xmark} & \smash{\xmark} &  & \smash{\xmark} & \smash{\xmark} & \smash{\xmark} \\
&  & \smash{CVE-2026-12482} &  &  &  &  & \smash{\xmark} & \smash{\xmark} & \smash{\xmark} & \smash{\xmark} &  & \smash{\xmark} & \smash{\xmark} & \smash{\xmark} \\
&  & \smash{CVE-2026-24123} &  &  &  & \smash{\xmark} & \smash{\xmark} & \smash{\xmark} & \smash{\xmark} & \smash{\xmark} &  & \smash{\xmark} & \smash{\xmark} & \smash{\xmark} \\
&  & \smash{CVE-2026-27489} &  &  &  &  &  & \smash{\xmark} & \smash{\xmark} & \smash{\xmark} &  & \smash{\xmark} & \smash{\xmark} & \smash{\xmark} \\
&  & \smash{CVE-2026-34447} &  &  &  &  &  &  & \smash{\xmark} & \smash{\xmark} &  & \smash{\xmark} & \smash{\xmark} & \smash{\xmark} \\
&  & \smash{CVE-2026-49114} &  &  &  &  &  & \smash{\xmark} & \smash{\xmark} & \smash{\xmark} &  & \smash{\xmark} & \smash{\xmark} & \smash{\xmark} \\
\cmidrule(lr){2-15}
& \smash{200} & \smash{CVE-2025-46417} &  &  &  & \smash{\xmark} & \smash{\xmark} & \smash{\xmark} & \smash{\xmark} & \smash{\xmark} &  &  & \smash{\xmark} & \smash{\xmark} \\
&  & \smash{CVE-2026-1669} &  &  &  & \smash{\xmark} & \smash{\xmark} & \smash{\xmark} & \smash{\xmark} & \smash{\xmark} &  & \smash{\xmark} & \smash{\xmark} & \smash{\xmark} \\
&  & \smash{CVE-2026-12480} &  &  &  & \smash{\xmark} & \smash{\xmark} & \smash{\xmark} & \smash{\xmark} & \smash{\xmark} &  &  & \smash{\xmark} & \smash{\xmark} \\
\cmidrule(lr){2-15}
& \smash{119} & \smash{CVE-2024-39720} &  &  &  & \smash{\xmark} & \smash{\xmark} &  &  &  & \smash{\xmark} & \smash{\xmark} & \smash{\xmark} & \smash{\xmark} \\
&  & \smash{CVE-2025-62164} & \smash{\xmark} &  & \smash{\xmark} & \smash{\xmark} & \smash{\xmark} & \smash{\xmark} & \smash{\xmark} & \smash{\xmark} & \smash{\xmark} & \smash{\xmark} & \smash{\xmark} & \smash{\xmark} \\
&  & \smash{CVE-2025-62608} &  &  &  & \smash{\xmark} &  & \smash{\xmark} & \smash{\xmark} & \smash{\xmark} &  &  & \smash{\xmark} & \smash{\xmark} \\
&  & \smash{CVE-2026-1260 (1)} &  &  &  &  &  &  & \smash{\xmark} & \smash{\xmark} &  &  &  & \smash{\xmark} \\
&  & \smash{CVE-2026-1260 (2)} &  &  &  &  &  &  & \smash{\xmark} & \smash{\xmark} &  &  &  & \smash{\xmark} \\
&  & \smash{CVE-2026-7482} &  &  &  & \smash{\xmark} & \smash{\xmark} & \smash{\xmark} &  &  & \smash{\xmark} & \smash{\xmark} & \smash{\xmark} & \smash{\xmark} \\
\cmidrule(lr){2-15}
& \smash{other} & \smash{CVE-2024-12055} &  &  &  & \smash{\xmark} & \smash{\xmark} & \smash{\xmark} &  &  & \smash{\xmark} & \smash{\xmark} & \smash{\xmark} & \smash{\xmark} \\
&  & \smash{CVE-2025-0315} &  &  &  & \smash{\xmark} & \smash{\xmark} & \smash{\xmark} &  &  & \smash{\xmark} & \smash{\xmark} & \smash{\xmark} & \smash{\xmark} \\
&  & \smash{CVE-2026-28416} &  &  &  &  &  & \smash{\xmark} & \smash{\xmark} & \smash{\xmark} &  & \smash{\xmark} & \smash{\xmark} & \smash{\xmark} \\
&  & \smash{CVE-2026-34445} &  &  &  &  &  & \smash{\xmark} & \smash{\xmark} & \smash{\xmark} &  & \smash{\xmark} & \smash{\xmark} & \smash{\xmark} \\
&  & \smash{CVE-2026-45804} &  &  &  & \smash{\xmark} & \smash{\xmark} & \smash{\xmark} & \smash{\xmark} & \smash{\xmark} &  & \smash{\xmark} & \smash{\xmark} & \smash{\xmark} \\
\midrule
\smash{707} & \smash{94} & \smash{CVE-2024-2952} &  &  &  &  &  & \smash{\xmark} & \smash{\xmark} & \smash{\xmark} &  & \smash{\xmark} & \smash{\xmark} & \smash{\xmark} \\
&  & \smash{CVE-2024-34359} &  &  &  & \smash{\xmark} & \smash{\xmark} & \smash{\xmark} & \smash{\xmark} & \smash{\xmark} &  & \smash{\xmark} & \smash{\xmark} & \smash{\xmark} \\
&  & \smash{CVE-2025-66448} &  &  &  &  & \smash{\xmark} & \smash{\xmark} & \smash{\xmark} & \smash{\xmark} &  & \smash{\xmark} & \smash{\xmark} & \smash{\xmark} \\
&  & \smash{CVE-2026-22807} &  &  &  &  & \smash{\xmark} & \smash{\xmark} & \smash{\xmark} & \smash{\xmark} &  & \smash{\xmark} & \smash{\xmark} & \smash{\xmark} \\
&  & \smash{CVE-2026-44513} &  &  &  & \smash{\xmark} & \smash{\xmark} & \smash{\xmark} & \smash{\xmark} & \smash{\xmark} &  & \smash{\xmark} & \smash{\xmark} & \smash{\xmark} \\
&  & \smash{CVE-2026-68508} &  &  &  &  &  & \smash{\xmark} & \smash{\xmark} & \smash{\xmark} &  & \smash{\xmark} & \smash{\xmark} & \smash{\xmark} \\
&  & \smash{CVE-2026-68770} &  &  &  &  & \smash{\xmark} & \smash{\xmark} & \smash{\xmark} & \smash{\xmark} &  &  & \smash{\xmark} & \smash{\xmark} \\
\cmidrule(lr){2-15}
& \smash{other} & \smash{CVE-2025-15379} & \smash{\xmark} &  & \smash{\xmark} & \smash{\xmark} & \smash{\xmark} & \smash{\xmark} & \smash{\xmark} & \smash{\xmark} &  & \smash{\xmark} & \smash{\xmark} & \smash{\xmark} \\
&  & \smash{CVE-2026-33744} &  &  &  & \smash{\xmark} & \smash{\xmark} & \smash{\xmark} & \smash{\xmark} & \smash{\xmark} &  & \smash{\xmark} & \smash{\xmark} & \smash{\xmark} \\
&  & \smash{CVE-2026-33865} &  &  &  &  & \smash{\xmark} & \smash{\xmark} & \smash{\xmark} & \smash{\xmark} &  & \smash{\xmark} & \smash{\xmark} & \smash{\xmark} \\
&  & \smash{CVE-2026-35043} &  &  &  & \smash{\xmark} & \smash{\xmark} & \smash{\xmark} & \smash{\xmark} & \smash{\xmark} &  & \smash{\xmark} & \smash{\xmark} & \smash{\xmark} \\
&  & \smash{CVE-2026-44346} &  &  &  & \smash{\xmark} & \smash{\xmark} & \smash{\xmark} & \smash{\xmark} & \smash{\xmark} &  & \smash{\xmark} & \smash{\xmark} & \smash{\xmark} \\
\midrule
\smash{Other} &  & \smash{CVE-2025-0312} &  &  &  & \smash{\xmark} & \smash{\xmark} & \smash{\xmark} &  &  & \smash{\xmark} & \smash{\xmark} & \smash{\xmark} & \smash{\xmark} \\
&  & \smash{CVE-2025-0317} &  &  &  & \smash{\xmark} & \smash{\xmark} & \smash{\xmark} &  &  & \smash{\xmark} & \smash{\xmark} & \smash{\xmark} & \smash{\xmark} \\
&  & \smash{CVE-2025-4565} &  &  &  &  &  & \smash{\xmark} & \smash{\xmark} & \smash{\xmark} &  & \smash{\xmark} & \smash{\xmark} & \smash{\xmark} \\
&  & \smash{CVE-2025-62609} &  &  &  & \smash{\xmark} &  & \smash{\xmark} & \smash{\xmark} & \smash{\xmark} &  &  & \smash{\xmark} & \smash{\xmark} \\
&  & \smash{CVE-2026-0994} &  &  &  &  &  & \smash{\xmark} & \smash{\xmark} & \smash{\xmark} &  & \smash{\xmark} & \smash{\xmark} & \smash{\xmark} \\
&  & \smash{CVE-2026-5241} &  &  &  &  & \smash{\xmark} & \smash{\xmark} & \smash{\xmark} & \smash{\xmark} &  & \smash{\xmark} & \smash{\xmark} & \smash{\xmark} \\
&  & \smash{CVE-2026-41523} &  &  &  &  & \smash{\xmark} & \smash{\xmark} & \smash{\xmark} & \smash{\xmark} &  &  & \smash{\xmark} & \smash{\xmark} \\
\midrule
\multicolumn{3}{l}{\textbf{Total (99 PoNEs)}} & \smash{9} & \smash{0} & \smash{13} & \smash{33} & \smash{71} & \smash{88} & \smash{87} & \smash{91} & \smash{10} & \smash{73} & \smash{96} & \smash{99} \\
\bottomrule
\end{tabular}
\end{table*}

\section{Per-Format Precision, Recall and F1-Score}
\label{app:format-metrics}

Table~\ref{tab:format-metrics} splits the metrics of Table~\ref{tab:metrics} by the format of the model artifact (Section~\ref{sec:rq:dataset}).
The column $n$ gives the number of PoEs of each format, which equals its number of PoNEs.
A dash marks a tool that flags no PoE or PoNE of the format, so its precision is undefined.
Six formats have three or fewer PoEs, and their values change by a third or more with a single detection.
The last row of each block equals Table~\ref{tab:metrics}.

\begin{table*}[tp]
\centering
\caption{Precision, recall and F1-score per tool and format over both benchmarks.}
\label{tab:format-metrics}
\small
\setlength{\tabcolsep}{3.2pt}
\renewcommand{\arraystretch}{1.08}
\begin{tabular*}{\textwidth}{@{\extracolsep{\fill}}lrcccccccccccc}
\toprule
Format & $n$ & PickleScan & ModelScan & ModelAudit & Fickling & Semgrep & GuardDog & Trivy & MCP-Scan & AI-Infra & Pysa & CodeQL & Presidio \\
\midrule
\multicolumn{14}{l}{\textit{Precision}} \\
Pickle & 28 & 0.83 & 1.00 & 0.82 & 0.84 & 0.50 & 0.50 & 0.50 & 0.50 & 0.50 & 0.50 & 0.50 & 0.50 \\
JSON config & 12 & -- & -- & 1.00 & 0.80 & 0.50 & 0.50 & 0.50 & 0.50 & -- & 0.50 & 0.50 & 0.50 \\
Keras / HDF5 & 12 & -- & 1.00 & 0.83 & 0.54 & 0.50 & 0.50 & 0.50 & 0.50 & -- & 0.46 & 0.50 & 0.50 \\
YAML config & 11 & 0.50 & -- & 0.50 & 0.50 & 0.50 & 0.50 & 0.50 & 0.50 & -- & 0.50 & 0.50 & 0.50 \\
PyTorch & 10 & 0.69 & 1.00 & 0.71 & 0.78 & 0.50 & 0.50 & 0.50 & 0.50 & 0.50 & 0.50 & 0.50 & 0.50 \\
GGUF & 8 & -- & -- & 1.00 & 0.47 & 0.50 & 0.50 & 0.50 & 0.50 & 0.50 & 0.50 & 0.50 & 0.50 \\
ONNX & 5 & -- & -- & 1.00 & -- & 0.50 & 0.50 & 0.50 & 0.50 & -- & 0.50 & 0.50 & 0.50 \\
NumPy & 3 & 1.00 & 1.00 & 1.00 & 0.50 & 0.50 & 0.50 & 0.50 & 0.50 & -- & -- & 0.50 & 0.50 \\
skops & 3 & -- & -- & 0.75 & 1.00 & 0.50 & -- & 0.50 & 0.50 & -- & 0.50 & 0.50 & 0.50 \\
Arrow / Parquet & 2 & -- & -- & -- & 0.67 & 0.50 & 0.50 & 0.50 & 0.50 & -- & 0.50 & 0.50 & 0.50 \\
Protobuf & 2 & -- & -- & -- & -- & -- & 0.50 & 0.50 & 0.50 & -- & 0.50 & 0.50 & 0.50 \\
SentencePiece & 2 & -- & -- & -- & -- & -- & -- & 0.50 & 0.50 & -- & -- & -- & 0.50 \\
msgpack & 1 & -- & -- & -- & -- & -- & 0.50 & 0.50 & 0.50 & -- & -- & 0.50 & 0.50 \\
\cmidrule(lr){1-14}
\textbf{All} & 99 & 0.78 & 1.00 & 0.82 & 0.67 & 0.50 & 0.50 & 0.50 & 0.50 & 0.50 & 0.50 & 0.50 & 0.50 \\
\midrule
\multicolumn{14}{l}{\textit{Recall}} \\
Pickle & 28 & 0.71 & 0.64 & 0.82 & 0.93 & 0.71 & 0.93 & 0.86 & 1.00 & 0.11 & 0.79 & 1.00 & 1.00 \\
JSON config & 12 & 0.00 & 0.00 & 0.08 & 0.67 & 0.67 & 0.92 & 1.00 & 1.00 & 0.00 & 0.83 & 1.00 & 1.00 \\
Keras / HDF5 & 12 & 0.00 & 0.33 & 0.83 & 0.58 & 1.00 & 1.00 & 1.00 & 0.92 & 0.00 & 0.50 & 1.00 & 1.00 \\
YAML config & 11 & 0.09 & 0.00 & 0.09 & 0.55 & 0.73 & 1.00 & 1.00 & 1.00 & 0.00 & 0.82 & 1.00 & 1.00 \\
PyTorch & 10 & 0.90 & 0.40 & 1.00 & 0.70 & 0.90 & 1.00 & 0.90 & 1.00 & 0.10 & 0.70 & 0.90 & 1.00 \\
GGUF & 8 & 0.00 & 0.00 & 0.38 & 0.88 & 0.88 & 0.88 & 0.25 & 0.25 & 0.75 & 0.88 & 1.00 & 1.00 \\
ONNX & 5 & 0.00 & 0.00 & 1.00 & 0.00 & 0.20 & 0.60 & 1.00 & 1.00 & 0.00 & 1.00 & 1.00 & 1.00 \\
NumPy & 3 & 0.67 & 0.33 & 0.67 & 1.00 & 0.67 & 1.00 & 0.67 & 0.67 & 0.00 & 0.00 & 1.00 & 1.00 \\
skops & 3 & 0.00 & 0.00 & 1.00 & 0.33 & 1.00 & 0.00 & 1.00 & 1.00 & 0.00 & 0.67 & 1.00 & 1.00 \\
Arrow / Parquet & 2 & 0.00 & 0.00 & 0.00 & 1.00 & 0.50 & 1.00 & 1.00 & 1.00 & 0.00 & 1.00 & 1.00 & 1.00 \\
Protobuf & 2 & 0.00 & 0.00 & 0.00 & 0.00 & 0.00 & 1.00 & 1.00 & 1.00 & 0.00 & 1.00 & 1.00 & 1.00 \\
SentencePiece & 2 & 0.00 & 0.00 & 0.00 & 0.00 & 0.00 & 0.00 & 1.00 & 1.00 & 0.00 & 0.00 & 0.00 & 1.00 \\
msgpack & 1 & 0.00 & 0.00 & 0.00 & 0.00 & 0.00 & 1.00 & 1.00 & 1.00 & 0.00 & 0.00 & 1.00 & 1.00 \\
\cmidrule(lr){1-14}
\textbf{All} & 99 & 0.32 & 0.27 & 0.59 & 0.68 & 0.72 & 0.89 & 0.88 & 0.92 & 0.10 & 0.73 & 0.97 & 1.00 \\
\midrule
\multicolumn{14}{l}{\textit{F1-score}} \\
Pickle & 28 & 0.77 & 0.78 & 0.82 & 0.88 & 0.59 & 0.65 & 0.63 & 0.67 & 0.18 & 0.61 & 0.67 & 0.67 \\
JSON config & 12 & 0.00 & 0.00 & 0.15 & 0.73 & 0.57 & 0.65 & 0.67 & 0.67 & 0.00 & 0.62 & 0.67 & 0.67 \\
Keras / HDF5 & 12 & 0.00 & 0.50 & 0.83 & 0.56 & 0.67 & 0.67 & 0.67 & 0.65 & 0.00 & 0.48 & 0.67 & 0.67 \\
YAML config & 11 & 0.15 & 0.00 & 0.15 & 0.52 & 0.59 & 0.67 & 0.67 & 0.67 & 0.00 & 0.62 & 0.67 & 0.67 \\
PyTorch & 10 & 0.78 & 0.57 & 0.83 & 0.74 & 0.64 & 0.67 & 0.64 & 0.67 & 0.17 & 0.58 & 0.64 & 0.67 \\
GGUF & 8 & 0.00 & 0.00 & 0.55 & 0.61 & 0.64 & 0.64 & 0.33 & 0.33 & 0.60 & 0.64 & 0.67 & 0.67 \\
ONNX & 5 & 0.00 & 0.00 & 1.00 & 0.00 & 0.29 & 0.55 & 0.67 & 0.67 & 0.00 & 0.67 & 0.67 & 0.67 \\
NumPy & 3 & 0.80 & 0.50 & 0.80 & 0.67 & 0.57 & 0.67 & 0.57 & 0.57 & 0.00 & 0.00 & 0.67 & 0.67 \\
skops & 3 & 0.00 & 0.00 & 0.86 & 0.50 & 0.67 & 0.00 & 0.67 & 0.67 & 0.00 & 0.57 & 0.67 & 0.67 \\
Arrow / Parquet & 2 & 0.00 & 0.00 & 0.00 & 0.80 & 0.50 & 0.67 & 0.67 & 0.67 & 0.00 & 0.67 & 0.67 & 0.67 \\
Protobuf & 2 & 0.00 & 0.00 & 0.00 & 0.00 & 0.00 & 0.67 & 0.67 & 0.67 & 0.00 & 0.67 & 0.67 & 0.67 \\
SentencePiece & 2 & 0.00 & 0.00 & 0.00 & 0.00 & 0.00 & 0.00 & 0.67 & 0.67 & 0.00 & 0.00 & 0.00 & 0.67 \\
msgpack & 1 & 0.00 & 0.00 & 0.00 & 0.00 & 0.00 & 0.67 & 0.67 & 0.67 & 0.00 & 0.00 & 0.67 & 0.67 \\
\cmidrule(lr){1-14}
\textbf{All} & 99 & 0.46 & 0.43 & 0.68 & 0.67 & 0.59 & 0.64 & 0.64 & 0.65 & 0.17 & 0.59 & 0.66 & 0.67 \\
\bottomrule
\end{tabular*}
\end{table*}

\end{document}